\documentclass[acmsmall]{acmart}
\newtheorem{remark}{Remark}

\AtBeginDocument{%
  }

\setcopyright{cc}
\setcctype{by}
\acmDOI{10.1145/3871770}
\acmYear{2027}
\acmJournal{PACMPL}
\acmVolume{11}
\acmNumber{POPL}
\acmArticle{68}
\acmMonth{1}
\acmSubmissionID{popl27main-p647-p}
\received{2026-07-09}
\received[accepted]{2026-10-05}

\usepackage{dsfont}
\usepackage{tikz}
\usetikzlibrary{cd}
\usetikzlibrary{babel,calc}
\usetikzlibrary{positioning,arrows.meta,fit,backgrounds}
\usepackage{enumitem}
\usepackage{hyperref}
\usepackage{cleveref}
\usepackage{ebproof}
\usepackage{stackengine,scalerel}
\usepackage{xcolor}
\usepackage{graphicx}
\usepackage{array}    % m{} columns + \arraybackslash (combined car-model table)
\usepackage{booktabs} % \toprule/\midrule/\bottomrule

\usepackage{mathtools}
\usepackage{stmaryrd}
\usepackage{subcaption}

\newtheorem*{fact}{Fact}

\crefname{prop}{prop.}{props.}
\Crefname{prop}{Proposition}{Propositions} % Capitalized version for start of sentences

\crefname{remark}{remark}{remarks}
\Crefname{remark}{Remark}{Remarks} % Capitalized version for start of sentences

\crefname{appendix}{appendix}{appendices}
\Crefname{appendix}{Appendix}{Appendices} % Capitalized version for start of sentences

\crefformat{property}{#2#1#3}
\Crefformat{property}{#2#1#3}

\crefname{def}{definition}{definitions.}
\Crefname{def}{Definition}{Definitions} % Capitalized version for start of sentences

\crefformat{section}{#2\S#1#3}
\Crefformat{section}{#2\S#1#3}

\usepackage{listings}

\usepackage{tcolorbox}
\tcbuselibrary{listings} % Import listings support

\definecolor{codegreen}{rgb}{0,0.6,0}
\definecolor{codegray}{rgb}{0.5,0.5,0.5}
\definecolor{codepurple}{rgb}{0.58,0,0.82}
\definecolor{backcolour}{rgb}{0.95,0.95,0.92}

\lstdefinestyle{mystyle}{
    backgroundcolor=\color{backcolour},
    commentstyle=\color{codegreen}\textit,
    keywordstyle=\color{blue},
    numberstyle=\tiny\color{codegray},
    stringstyle=\color{codepurple},
    basicstyle=\ttfamily\footnotesize,
    breakatwhitespace=false,
    breaklines=false,
    captionpos=b,
    keepspaces=true,
    numbers=left,
    numbersep=5pt,
    showspaces=false,
    showstringspaces=false,
    showtabs=false,
    tabsize=2
}

\tcbset{
    mystyle/.style={
        listing only,
        breakable, % Allows box to span pages
        colback=CodeBack,
        colframe=CodeFrame,
        boxrule=0.5pt,
        sharp corners,
        listing options={
            backgroundcolor=\color{backcolour},   
            commentstyle=\color{codegreen}\textit,
            keywordstyle=\color{blue},
            numberstyle=\tiny\color{codegray},
            stringstyle=\color{codepurple},
            basicstyle=\ttfamily\footnotesize,
            breakatwhitespace=false,         
            breaklines=true,                 
            captionpos=b,                    
            keepspaces=true,                 
            numbers=left,                    
            numbersep=5pt,                  
            showspaces=false,                
            showstringspaces=false,
            showtabs=false,                  
            tabsize=2,
        }
    }
}

\newtcblisting{codelisting}[3][]{
    listing only,
    colback=backcolour,
    boxrule=0pt,
    boxsep=0pt,
    top=1mm,
    bottom=1mm,
    sharp corners,
    notitle,
    listing options={
        language=#2,
        morekeywords= {exo, endo},
        commentstyle=\color{codegreen}\textit,
        keywordstyle=\color{blue},
        numberstyle=\tiny\color{codegray},
        stringstyle=\color{codepurple},
        basicstyle=\ttfamily\tiny,
        breakatwhitespace=false,         
        breaklines=true,                 
        captionpos=b,                    
        keepspaces=true,                 
        numbers=left,                    
        numbersep=5pt,                  
        showspaces=false,                
        showstringspaces=false,
        showtabs=false,                  
        tabsize=2,
        aboveskip=0pt,  % Removes the space above the code
        belowskip=0pt,  % Removes the space below the code
        mathescape=#3,
        #1               % optional extra listings options (e.g. escapeinside for \cnew)
    }
}

\definecolor{codenew}{RGB}{255,228,130}
\newcommand{\cnew}[1]{{\setlength{\fboxsep}{0.6pt}\colorbox{codenew}{\ttfamily #1}}}
\newcommand{\cnewm}[1]{\textcolor{blue!65!black}{#1}}

\newcommand{\naturals}{\mathbb{N}}

\newcommand{\booleans}{\mathbb{B}}

\newcommand{\reals}{\mathbb{R}}

\newcommand{\true}{\mathsf{True}}
\newcommand{\false}{\mathsf{False}}

\newcommand{\catc}{\mathbf{C}}

\newcommand{\catd}{\mathbf{D}}

\newcommand{\eqdef}{\triangleq}
\newcommand{\id}{\mathbf{id}}

\newcommand{\Ob}{\mathbf{Ob} \ }

\newcommand{\yo}{\textbf{y}}

\newcommand{\ul}[1]{\underline{#1}}
\newcommand{\ulyo}{\ul{\yo}}

\newcommand{\LHS}{\mathsf{LHS}}
\newcommand{\RHS}{\mathsf{RHS}}

\newcommand{\Kl}[1]{\mathsf{Kl}({#1})}

\newcommand{\bind}{\mathbin{>\!\!\!>\mkern-6.7mu=}}

\newcommand{\MVal}{\mathsf{MVal}}
\newcommand{\Intervention}{\mathsf{Intv}}

\newcommand{\Prob}{\mathsf{Prob}}

\newcommand{\opscore}{\mathsf{score}}

\newcommand{\dbernoulli}{\mathbf{bernoulli}}

\newcommand{\opskip}{\mathsf{skip}}
\newcommand{\opsample}{\mathsf{sample}}

\newcommand{\opdistribute}{\mathsf{distribute}}
\newcommand{\opif}{\mathbf{if}}
\newcommand{\ifelse}[3]{\opif \ #1 \ \mathbf{then} \ #2 \ \mathbf{else} \ #3}

\newcommand{\returnSymb}{\mathbf{return}}
\newcommand{\return}[1]{\returnSymb \ #1}
\newcommand{\returnParam}[2]{\returnSymb_{#1} \ #2}

\newcommand{\letbind}[3]{\mathbf{let} \ #1 = #2 \ \mathbf{in} \ #3}
\newcommand{\opdo}{\mathsf{do}}

\newcommand{\coerce}[3]{\mathsf{coerce}_{#2}^{#1}[#3]}

\newcommand{\Values}{\mathsf{Values}}

\newcommand{\inj}{\mathbf{inj}}

\newcommand{\gradecatsymb}{\mathbb{G}}
\newcommand{\gradecat}[1]{\gradecatsymb_{#1}}

\DeclareMathOperator*{\dom}{dom}

\newcommand{\Maybe}[1]{\mathrm{Maybe}({#1})}
\newcommand{\sem}[1]{\llbracket{#1}\rrbracket}
\newcommand{\Just}[1]{\mathrm{Just}({#1})}
\newcommand{\Nothing}{\mathrm{Nothing}}

\usepackage{bm}
\renewcommand{\vec}{\bm}

\newcommand{\catname}[1]{\mathbf{#1}}

\newcommand{\Set}{\catname{Set}}

\newcommand{\op}{\mathrm{op}}

\newcommand{\FinSet}{\catname{FinSet}}
\newcommand{\Bij}{\catname{Bij}}

\newcommand{\vpure}{\mathbf{pure}}
\newcommand{\vapp}{\mathbin{\langle * \rangle}}

\newcommand{\inl}{\mathbf{inl}}
\newcommand{\inr}{\mathbf{inr}}

\newcommand{\Endo}{\mathcal{E}}
\newcommand{\sEndo}{\mathsf{Endo}}

\newcommand{\arrow}{\rightsquigarrow}

\newcommand{\dolet}{\mathbf{let}}
\newcommand{\doletexpr}[3]{\dolet \ #1 \leftarrow #2 \ \doin \ #3}
\newcommand{\doletexprParam}[4]{\dolet_{#1} \ #2 \leftarrow #3 \ \doin \ #4}
\newcommand{\doin}{\mathbf{in}}

\newcommand{\Meas}{\mathsf{Meas}}
\newcommand{\perWorld}{\mathsf{perWorld}}

\newcommand{\twin}{\mathsf{twin}}

\newcommand{\Functions}{\mathsf{Functions}}

\newcommand{\Constants}{\mathsf{Constants}}

\newcommand{\Lone}{L_1}
\newcommand{\Ltwo}{L_2}
\newcommand{\Lthree}{L_3}

\newcommand{\Sbs}{\catname{Sbs}}
\newcommand{\Qbs}{\catname{Qbs}}

\newcommand{\typingone}[4]{#1 \vdash_{1}^{#4} #2: #3}
\newcommand{\etypingone}[3]{\typingone{#1}{#2}{#3}{\mathbf{e}}}
\newcommand{\ttypingone}[3]{\typingone{#1}{#2}{#3}{\mathbf{t}}}
\newcommand{\qtypingone}[3]{\typingone{#1}{#2}{#3}{\mathbf{q}}}

\newcommand{\typingtwo}[5]{#1 \mid #2 \vdash_{2}^{#5} #3: #4}
\newcommand{\etypingtwo}[4]{\typingtwo{#1}{#2}{#3}{#4}{\mathbf{e}}}
\newcommand{\ttypingtwo}[4]{\typingtwo{#1}{#2}{#3}{#4}{\mathbf{t}}}

\newcommand{\etypingthree}[4]{#1 \mid #2 \vdash_{3}^{\mathbf{e}} #3: #4}
\newcommand{\ttypingthree}[6]{#1; #2 \mid #3; #4 \vdash_{3}^{\mathbf{t}} #5: #6}
\newcommand{\Gammaexo}{\Gamma_{\mathsf{exo}}}
\newcommand{\Gammaendo}{\Gamma_{\mathsf{endo}}}
\newcommand{\Deltaexo}{\Delta_{\mathsf{exo}}}
\newcommand{\Deltaendo}{\Delta_{\mathsf{endo}}}

\newcommand{\typingHO}[3]{#1 \vdash_{\mathsf{HO}} #2: #3}

\newcommand{\scoringquery}[4]{\letbind{#1}{#3}{\opscore(#2)};\ \return{#4}}

\newcommand{\xletbind}[3]{\mathbf{let \ exo} \ #1 = #2 \ \mathbf{in} \ #3}
\newcommand{\nletbind}[3]{\mathbf{let \ endo} \ #1 = #2 \ \mathbf{in} \ #3}

\newcommand{\opdefault}{\mathbf{default}}
\newcommand{\opcondition}{\mathsf{condition}}
\newcommand{\opapplyIntv}{\mathsf{applyIntv}}
\newcommand{\forget}{\mathbf{forget}}
\newcommand{\semSCM}[1]{\sem{#1}_{\mathsf{SCM}}}

\newcommand{\IntvConstrName}{\mathbf{IntvC}}
\newcommand{\semone}[1]{\sem{#1}_{\Lone}}
\newcommand{\semtwo}[1]{\sem{#1}_{\Ltwo}}
\newcommand{\semthree}[1]{\sem{#1}_{\Lthree}}
\newcommand{\semho}[1]{\sem{#1}_{\LHO}}
\newcommand{\liftedEndo}{\widehat{\Endo}}
\newcommand{\sliftedEndo}{\sEndo}

\newcommand{\liftEndo}{\mathsf{endo}}
\newcommand{\catp}{\mathbf{P}}

\newcommand{\intvLabel}{\mathsf{intvLabel}}
\newcommand{\ulBij}{\underline{\Bij}}

\newcommand{\LHO}{L_{\mathsf{HO}}}
\newcommand{\LthreeHOcompile}[1]{\llparenthesis #1 \rrparenthesis}
\newcommand{\IntvMonadSymb}{\mathcal{I}}
\newcommand{\IntvMonad}[2]{\IntvMonadSymb_{#1}\left(#2\right)}
\newcommand{\Twinned}{\mathcal{T}}
\newcommand{\sTwinned}{\mathsf{Twinned}}
\newcommand{\sIntvMonadSymb}{\mathsf{IntvT}}
\newcommand{\sIntvMonad}[2]{\sIntvMonadSymb_{#1}\left(#2\right)}
\newcommand{\opnewEndo}{\mathsf{newEndo}}
\newcommand{\unzip}{\mathsf{unzip}}
\newcommand{\zip}{\mathsf{zip}}

\DeclarePairedDelimiterX{\parensbar}[1]
{(\!\delimsize\vert}
{\delimsize\vert\!)}
{#1}
\newcommand{\compileSCM}[1]{\ensuremath{\parensbar{#1}}}
\newcommand{\scmIntervene}[2]{\ensuremath \mathsf{do}_{#1, #2}}
\newcommand{\scmTwin}[1]{\ensuremath \mathsf{twin}_{#1}}
\newcommand{\IntClass}{\ensuremath{\mathsf{Intv}}}
\newcommand{\DefaultClass}{\ensuremath{\mathsf{Default}}}

\newcommand{\commentcolor}{\textcolor{codegreen}}
\newcommand{\highlightcolor}{\textcolor{blue}}
\newcommand{\SCM}{\mathcal{M}}

\begin{document}


\title{From Structural Causal Models to Higher Order Causal Probabilistic Programming}
\subtitle{Contextual Equivalences, Graded Monads, and Functor Categories}

\author{Theo Wang}
\correspondingauthor
\authornote{These authors contributed equally to this research.}
\orcid{0000-0002-6907-2657}
\affiliation{%
  \institution{University of Oxford}
  \city{Oxford}
  \country{United Kingdom}
}
\email{theo.wang@spc.ox.ac.uk}

\author{Dario Stein}
\orcid{0009-0002-1445-4508}
\authornotemark[2]
\affiliation{%
  \institution{Heriot-Watt University}
  \city{Edinburgh}
  \country{United Kingdom}
}
\email{dario-stein@outlook.com}

\author{Michael Lee}
\orcid{0009-0004-3018-4389}
\affiliation{%
  \institution{University of Cambridge}
  \city{Cambridge}
  \country{United Kingdom}
}
\email{michael.lee@cl.cam.ac.uk}

\author{Eli Bingham}
\orcid{0000-0002-6288-3000}
\affiliation{%
  \institution{Basis}
  \city{New York}
  \country{USA}
}
\email{eli@basis.ai}

\author{John Feser}
\orcid{0000-0001-8577-1784}
\affiliation{%
  \institution{Basis}
  \city{New York}
  \country{USA}
}
\email{jack@basis.ai}

\author{Ohad Kammar}
\orcid{0000-0002-2071-0929}
\affiliation{%
  \institution{University of Edinburgh}
  \city{Edinburgh}
  \country{United Kingdom}
}
\email{ohad.kammar@ed.ac.uk}

\author{Sam Staton}
\orcid{0000-0002-0141-8922}
\affiliation{%
  \institution{University of Oxford}
  \city{Oxford}
  \country{United Kingdom}
}
\email{sam.staton@cs.ox.ac.uk}

\author{Jeremy Yallop}
\orcid{0009-0002-1650-6340}
\affiliation{%
  \institution{University of Cambridge}
  \city{Cambridge}
  \country{United Kingdom}
}
\email{jeremy.yallop@cl.cam.ac.uk}

\begin{abstract}
Causal Inference is the statistical discipline that seeks to give quantitative answers to questions beyond Bayesian conditioning (rung 1), about causal relationships (rung 2, `does smoking cause cancer?') and counterfactuals (rung 3, `had I not smoked, what is the probability that I would not have got cancer?'). Pearl answers such questions by syntactic surgeries on structural causal models (SCMs), which refine Bayesian networks with explicit deterministic mechanisms and exogenous noise. Causal probabilistic programming seeks to make these surgery operations first-class on expressive probabilistic programs, but existing systems often rely on non-standard evaluation strategies, lack denotational and equational foundations, and only informally relate to Pearl's original definitions.

\looseness=-1 In this paper, we give a novel semantic account of causal modelling that generalises to higher order. In analogy to Pearl's three rungs of causality, we develop a hierarchy of three first-order probabilistic programming languages, and describe causal operations as program transformations between them. We also develop an equivalent denotational description where interventions are tracked using grading, and counterfactuals using vectorisation. Our semantic framework conservatively generalises structural causal models: each structural causal model can be compiled into a program, preserving causal operations. Moreover, thanks to the denotational semantics, our framework naturally extends to a higher-order causal language, where a rich class of higher-order and cross-world interventions becomes expressible as ordinary functional programming abstractions.
\end{abstract}



% \keywords{Do, Not, Us, This, Code, Put, the, Correct, Terms, for,



\maketitle

\section{Introduction}\label{section:intro}

This paper sits at the intersection of two generalisations of Bayesian statistical models.
The first, \emph{probabilistic programming}, gives a compositional syntax for statistical modelling: generalising probabilistic graphical models, it lets one specify complex statistical models as programs and perform Bayesian inference on them compositionally~\cite{vandemeent2021introductionprobabilisticprogramming,lazyppl,monadbayes2}, often using features beyond standard measure theory such as higher order functions (e.g.~\cite{Heunen_2017}).
The second, \emph{causal inference}, is the statistical toolkit for inferring \emph{causal} relationships, as opposed to mere correlations, with applications across the empirical sciences (e.g.~\cite{pearl2009causality,Pearl2018_book_of_why}) and, increasingly, machine learning~\cite{kaddour2022causal,scholkopf2022causality}. % \jy{dropped "frameworks \cite{pywhy}" here, since we only had one, and left the two "surveys" citations in place}.
Its standard formulation, due to Pearl~\cite{pearl2009causality,Pearl2018_book_of_why}, considers a class of probabilistic models called \emph{structural causal models} (SCMs) and focuses on their internal dataflow, or \emph{causal} structures.
This intensional information is then used to answer what a bare distribution cannot \cite{pearl2009causality, bareinboim:etal20}: \emph{interventional} queries (what would happen if a variable were forced to a value), and \emph{counterfactual} queries (how a particular run of the model would behave in an alternative world, given observations about its actual behaviour).
Pearl's framework (\cref{subsection:primer}) resolves both kinds of question by syntactic transformations of the model, \emph{intervention} and \emph{twinning} respectively, where twinning duplicates the model into parallel worlds.

The emerging field of \emph{causal probabilistic programming}~\cite{perov2020multiverse,chirho,tavares2021language,lafi-wang} aims to combine these generalisations, giving principled and compositional causal inference on expressive probabilistic programs, where intervention and twinning are treated as primitives. The challenge is that syntactic program transformation of causal operations does not readily generalise to higher order, or more expressive types of interventions. This difficulty is seen in existing causal PPLs, which implement interventions and counterfactuals on more expressive classes of probabilistic programs using non-standard evaluation techniques such as lazy evaluation + dynamic binding ~\cite{tavares2021language}, or subtle combinations of advanced host language features such as vectorisation and effect handlers~\cite{chirho}, or trace inspection and reexecution~\cite{perov2020multiverse}. These languages also lack denotational and equational foundations, and their relation to the original definitions of intervention and twinning on SCMs is not always clear. We discuss their limitations in more detail in \cref{section:related}.

This paper addresses these limitations by building semantic causal programming foundations that naturally generalise to expressive, higher-order languages. Our methodology has two steps:
\begin{enumerate}
    \item We first develop an operational-semantic foundation of causal models by treating the causal operations as program transformations (\cref{section:hierarchylanguages}), obtaining notions of contextual equivalence (\cref{section:scms}) that generalise standard causal model equivalences~\cite{Bongers_2021}.
    \item We then create an equivalent denotational view that leads naturally to expressive functional programming abstractions for a higher order causal PPL (\cref{section:densem,section:higherorder}).
\end{enumerate}
This construction is parametric over the underlying probabilistic language: it works uniformly in three different standard models of probabilistic programming (\cref{subsubsection:l1densem}): $\Set$ (discrete), $\Sbs$ (continuous, first order) and $\Qbs$ (continuous, higher order). 
% A notable property of our development is that it works for any category $\catc$ with enough structure like a probability monad $\Prob$\jy{"enough structure like a probability monad $\Prob$" is very vague}; in practice this makes it possible to implement the resulting abstractions as a causal layer on top of any probabilistic programming language.
%% This section is a detailed overview of our contributions.

% Our goal is to both provide semantic foundations to causal programming and generalise to an expressive language. Our methodology is simple. We stay close to SCMs and develop a hierarchy of first-order probabilistic programming languages so that causal operations can be formulated naturally as program transformations between them (\cref{section:hierarchylanguages}). This operational description will already lead to interesting results, because it induces contextual equivalences that generalise causal model equivalences defined in \cite{Bongers_2021} (\cref{section:scms}). Then, instead of generalising the operational description, we use it to gather insights to develop an equivalent denotational view (\cref{section:densem}), which naturally generalises to an expressive higher order causal probabilistic programming language (\cref{section:higherorder}), capable of complex intervention types (\Cref{fig:intvkinds}). 

\subsection{Motivation: Pearl's Rungs of Causality as Program Transformations}\label{subsection:primer}
Our starting point is the observation that SCMs correspond to a class of straightline probabilistic programs. The reformulation is as natural as the passage from Bayesian networks to probabilistic programs --- perhaps more so, because Pearl already presents the resolution of causal queries as syntactic surgeries on a model. We consider a running example where a car starts exactly when its tank is full \emph{and} its battery works, shown in \Cref{fig:carmodel} as a probabilistic program and corresponding graphical model. Pearl organises causal questions about the world into three `rungs' \cite{pearl2009causality,Pearl2018_book_of_why}: 

\begin{figure}[t]
\centering
\setlength{\tabcolsep}{3pt}\renewcommand{\arraystretch}{1.2}
\begin{tabular}{@{}m{2.3cm} >{\centering\arraybackslash}m{4.8cm} m{5.7cm}@{}}
\toprule
\textbf{Query} & \textbf{Graphical model} & \textbf{Program}\\
\midrule
\textbf{Rung 1}\par{\small Observation}\par\smallskip{\footnotesize answer $\tfrac57\!\approx\!0.71$}
&
\begin{tikzpicture}[>=stealth,baseline]
\node (f) at (0,1.0) {\textsf{fuel}};
\node (b) at (3,1.0) {\textsf{battery}};
\node (s) at (1.5,0) {\textsf{carStarts}};
\draw[->] (f)--(s);\draw[->] (b)--(s);
\end{tikzpicture}
&
\begin{codelisting}{haskell}{false}
let fuel    = bernoulli 0.8 in
let battery = bernoulli 0.9 in
let carStarts = fuel && battery in
return (fuel, battery, carStarts)
\end{codelisting}
\\ \midrule
\textbf{Rung 2}\par{\small Intervention}\par\smallskip{\footnotesize answer $0.90$}
&
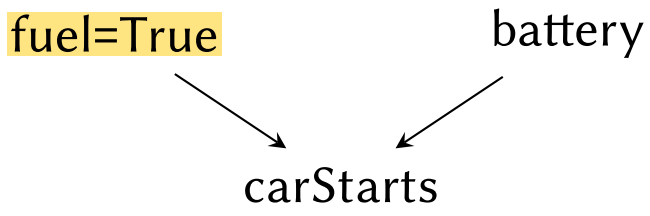
\begin{tikzpicture}[>=stealth,baseline]
\node (f) at (0,1.0) {\cnew{\textsf{fuel}=$\true$}};
\node (b) at (3,1.0) {\textsf{battery}};
\node (s) at (1.5,0) {\textsf{carStarts}};
\draw[->] (f)--(s);\draw[->] (b)--(s);
\end{tikzpicture}
&
\begin{codelisting}[escapeinside={(*}{*)}]{haskell}{false}
(*\cnew{let fuel    = True in}*)
let battery = bernoulli 0.9 in
let carStarts = fuel && battery in
return (fuel, battery, carStarts)
\end{codelisting}
\\ \midrule
\textbf{Rung 3}\par{\small Counterfactual}\par\smallskip{\footnotesize answer $\tfrac{9}{14}\!\approx\!0.64$}
&
\resizebox{\linewidth}{!}
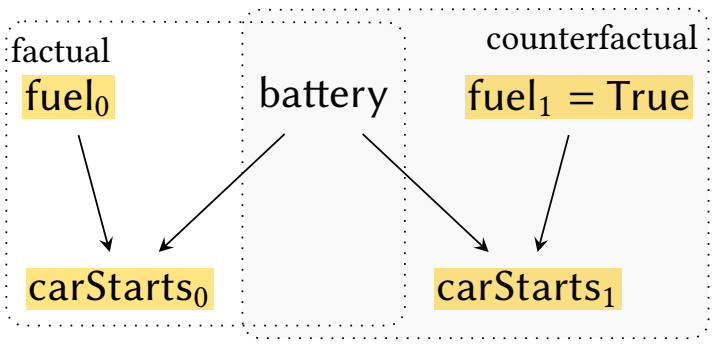
{%
\begin{tikzpicture}[>=stealth]
\node (f0) at (0,1.5) {\cnew{$\mathsf{fuel}_0$}};
\node (b) at (2,1.5) {\textsf{battery}};
\node (s0) at (0.4,0) {\cnew{\textsf{carStarts}$_0$}};
\node (s1) at (3.6,0) {\cnew{\textsf{carStarts}$_1$}};
\node (f1) at (4,1.5) {\cnew{$\mathsf{fuel}_1=\true$}};
\draw[->] (f0)--(s0);
\draw[->] (b)--(s0);
\draw[->] (b)--(s1);
\draw[->] (f1)--(s1);
\draw[dotted,rounded corners]
    ($(f0.north west) + (0,0.3)$)
 -- node[below,very near start] { \footnotesize $~$factual }
    ($(b.north east) + (0,0.3)$)
 -- (b.north east|-s0.south east)
 -- (f0.north west|-s0.south west)
 -- cycle;

\draw[dotted,rounded corners,fill=gray,fill opacity=0.05,text opacity=1]
    ($(f1.north east) + (0,0.4)$)
 -- node[below,near start] { \footnotesize counterfactual }
    ($(b.north west) + (0,0.4)$)
 -- ($(b.north west|-s1.south west) + (0,-0.1)$)
 -- ($(f1.north east|-s1.south east) + (0,-0.1)$)
 -- cycle;

\end{tikzpicture}}
&
\begin{codelisting}[escapeinside={(*}{*)}]{haskell}{false}
(*\cnew{let fuel\_0 = bernoulli 0.8 in}*)
(*\cnew{let fuel\_1 = True in}*)
let battery = bernoulli 0.9 in
let carStarts_0 = (*\cnew{fuel\_0}*) && battery in
let carStarts_1 = (*\cnew{fuel\_1}*) && battery in
return ((*\cnew{carStarts\_0, carStarts\_1}*))
\end{codelisting}
\\ \bottomrule
\end{tabular}
\caption{The car model across Pearl's three rungs, with
changes at each rung \cnew{highlighted}. Rung~1 conditions the base model; rung~2 rewrites \textsf{fuel}'s
definition ($\opdo$); rung~3 \emph{twins} the model into a factual world~0 and counterfactual world~1 sharing the \emph{exogenous} (common) draws \textsf{fuel} and \textsf{battery}, and forces $\mathsf{fuel}=\true$ in world~1 (so only world~0 keeps the shared \textsf{fuel} draw).}
\label{fig:carmodel}
\end{figure}

\paragraph{Rung 1: Observation --- given that the car didn't start, is the
tank likely empty?}  Answering the rung 1 query corresponds exactly to Bayesian conditioning in probabilistic programming. In case of the car model, it suffices to run it, condition on $\mathsf{carStarts} = \false$ and return the fuel value. Bayesian inference then produces the answer: $\Pr(\neg\textsf{fuel}\mid\neg\textsf{carStarts})=\tfrac{0.2}{0.28}=\tfrac57\approx0.71$.

\paragraph{Rung 2: Intervention --- if we fill the tank, will the car start?} The query asks what happens if we fill the tank in advance. This amounts to editing the program to force $\mathsf{fuel}$ to be $\true$  (rung-2 of \Cref{fig:carmodel}), i.e.~performing an intervention $\opdo(\mathsf{fuel} = \true)$. The query answer follows from the program: $\Pr(\mathsf{carStarts} \mid \opdo(\mathsf{fuel}= \true)) = 0.9$. Intervention differs from observation in that it is sensitive to the causal structure (i.e.~the dataflow) of the program. For example, intervening on $\mathsf{carStarts}$ does not affect $\mathsf{fuel}$; in contrast, conditioning $\mathsf{carStarts} = \true$ would change the probability of $\mathsf{fuel}$ to $1$. 

\paragraph{Rung 3: Counterfactuals --- given that the car didn't start, would it have, had we filled the tank?} Our counterfactual query cannot be answered by simple intervention; it does not ask about cars in general, but about a specific car observed not to start. Answering this query requires the \emph{twinning} transformation~\cite{Balke1994}: run two copies --- a factual world~0 and a counterfactual world~1 --- that share the same `underlying circumstances' (here: \texttt{fuel} and \texttt{battery} draws), and  replace \texttt{fuel} with $\true$ in world~1. The rung-3 row of \Cref{fig:carmodel} draws the program \emph{after} this replacement, so the shared \texttt{fuel} draw survives only in world~0 (as $\mathsf{fuel}_0$), while \texttt{battery} stays shared. The query conditions on the factual world~0 not starting and reads world~1. Since $\mathsf{fuel}_1=\true$ makes $\mathsf{carStarts}_1=\mathsf{battery}$, while $\mathsf{carStarts}_0=\mathsf{fuel}\wedge\mathsf{battery}$, it evaluates to
$\Pr(\textsf{carStarts}_1\mid\neg\textsf{carStarts}_0)=\Pr(\textsf{battery}\mid\neg(\textsf{fuel}\wedge\textsf{battery}))=\tfrac{9}{14}\approx0.64$.
Whether each draw is shared across worlds (\emph{exogenous}) or redrawn per world (\emph{endogenous}) affects the answer. Redrawing \texttt{battery} severs world~1 from the observation and collapses the counterfactual to the rung-2 value~$0.9$ (\Cref{fig:L3counterexample}). Standard SCM twin networks share their exogenous draws by construction and cannot express this per-world resampling, which our languages support. We make the generalisation precise in \cref{subsection:relationtoscms}.

\subsection{Contribution 1: Semantic Foundations of Causal Programming}
Our first contribution is to develop a semantic foundation of causal models by taking the analogy with probabilistic programs seriously. In \cref{section:hierarchylanguages}, we reconstruct Pearl's rungs of causality as a hierarchy of simple first order probabilistic programming languages $\Lone, \Ltwo, \Lthree$.  Each language exposes more intension than the previous one using syntactic annotations, and causal inference is performed using program transformations that consume these syntactic annotations: $\Lone$ is a standard first order PPL; $\Ltwo$ exposes typed holes named \emph{intervention labels}, canonically of type $\Maybe{A}$, allowing substituting to optionally perform an intervention; $\Lthree$ annotates each let binding with $\mathbf{exo}$ or $\mathbf{endo}$, so that twinning can be formulated as a vectorisation transform. The same idea underlies the intervention-as-program-transformation view of Witty~\cite{witty2021sbi,witty2023bayesian}, the logical account by Ibeling and Icard~\cite{ibeling2020hierarchy}, and the string-diagrammatic accounts of Jacobs et al.~\cite{jacobs2019causal} and Lorenz and Tull~\cite{lorenz2023causalmodelsstringdiagrams}. 

What is new is the observation that this simple setting yields a semantic characterisation of Pearl's rungs of causality (\cref{section:scms}). We develop a unified account of contextual equivalences that recovers the full spectrum of causal model equivalences by varying the class of admissible contexts, e.g.~Rung 3 ($\Lthree$) programs are Rung 3 equivalent ($\equiv_3$) if they behave the same under all twinnings and interventions; Rung 2 equivalent ($\equiv_3^{\mathsf{intv}}$) if under all interventions; Rung 1 equivalent ($\equiv_3^{\mathsf{obs}}$) if they induce the same distribution under no intervention. The subscript $3$ marks that we compare $\Lthree$ programs throughout; the superscript marks the rung of context tested against ($\mathsf{obs}$, $\mathsf{intv}$, or none for full rung-3 twinning). These equivalences form a strict inclusion hierarchy $\equiv_3 \subsetneq \equiv_3^{\mathsf{intv}} \subsetneq \equiv_3^{\mathsf{obs}}$, an analogue of the causal hierarchy's non-collapse \cite{bareinboim:etal20}, i.e.~programs indistinguishable at a lower rung may still differ at a higher one.

In \cref{subsection:relationtoscms} we connect the framework to the theory of SCMs, showing that $\Lthree$ extends SCMs conservatively: each SCM can be compiled into $\Lthree$, preserving the semantics of intervention and twinning (\cref{thm:scmcompilationcorrectness}). Through this compilation, we show that the hierarchy of SCM equivalences developed by Bongers et al.~\cite{Bongers_2021} is naturally subsumed by our program equivalences (\cref{thm:hierarchyBongers}).

\subsection{Contribution 2: Typed Abstractions and Denotational Semantics for Expressive Causal Probabilistic Programming}
Our second contribution is the development of $\LHO$, a semantically-founded, expressive, and typed language for higher-order causal probabilistic programming. $\LHO$ has a similar programming model to ChiRho \cite{chirho,lafi-wang}: it is expressive as a programming language (higher order, with control flow) and as a causal calculus (rich, higher order interventions, see \Cref{fig:intvkinds}); we illustrate it with examples such as mediation analysis, which decomposes a causal effect into a direct path and a path through an intermediate variable (\Cref{fig:mediationanalysis}). However, unlike ChiRho, it extends the first-order languages in a semantic-preserving way (\cref{thm:L3LHOsemanticpreservation}). 

\paragraph{Rung 2} To manage interventions, we track intervention labels using \emph{grading} \cite{orchard2020unifying,katsumata2014_graded_strong_monad,dorsch2019graded,fujii2016towards,sarkis2025string}, similarly to the $\mathbf{ImP}$ construction in \cite{liell2025compositional} or intervention points in \cite{lafi-wang}. We define a graded reader monad $\IntvMonad{[\tau_1...\tau_n]}{X} \eqdef \prod_i\tau_i \to \Meas(X)$ graded by lists of intervention types $[\tau_1...\tau_n]$, where $\Meas$ is the unnormalised probability monad. A causal model of type $\IntvMonad{[\tau_1...\tau_n]}{X}$ is an intervenable probabilistic program with $n$ typed intervenable holes, each of type $\tau_i$, and a $\opdo$ intervention on the $i$th hole is simply partial application.

\paragraph{Rung 3} To manage counterfactuals, we first note that we will consider \emph{$n$-world twinning}, which creates $n$ copies of the original model, because general counterfactual reasoning may require more than 2 copies. We now ask: what is the type of a model under twinning? The twinned version of the car model where only \texttt{fuel} is intervenable and \texttt{carStarts} is returned has type $\IntvMonad{[(\Maybe{\booleans})^n]}{\booleans^n}$: an intervenable computation with $n$ intervention labels (one \texttt{fuel} intervention label per world), and returning $n$ copies of \texttt{carStarts}. The trick is to make each causal model carry its behaviour under twinning, for any world count $n$. In other words the \emph{twinnable} car model is a world-polymorphic vectorised computation of type $\forall n. \IntvMonad{[(\Maybe{\booleans})^n]}{\booleans^n}$, where $\forall$ denotes System-F-style polymorphism \cite{reynolds74_system_f,Girard1972InterpretationFE}. Endogenous variables like \texttt{carStarts} become $n$-dimensional vectors, where $n$ is the number of worlds, and compose together using the applicative interface \cite{gibbons2016naperian}. Twinning is then a simple type application. The corresponding technical setting is the functor category $[\Bij, \catc]$, where $\catc$ is the semantic model of the underlying PPL, e.g.~$\catc = \Qbs$ if it is continuous and higher order. Each type $A$ is informally an $n$-indexed family of $\catc$-objects $\sem{A}(n)$, and each function $A \to B$ is interpreted as an $n$-indexed family of morphisms $\sem{A}(n) \to \sem{B}(n)$, i.e.~its behaviour under $n$-world twinning. This use is similar to names in nominal sets \cite{pitts2013nominalsets}.

% At the type level, every type now depends on an additional type parameter $n$. 

% this means introducing an abstract world type $W$ and making every type $A$ implicitly a System-F-style polymorphic type $\forall W. A$ \cite{reynolds74_system_f,Girard1972InterpretationFE}. 

% At the term level, 

% world-indexed vector type $\Endo(X) = W \to X$; 

% we parameterise every type $A$ 

% PL: Polymorphism. Semantically functor category. Related to names. 

% consider the type of a twinned program: from $\IntvMonad{[\booleans]}{X}$

We derive $\LHO$ by denotational and functional programming techniques. In \cref{section:densem}, we develop a denotational semantics for our hierarchy of languages, which we show equivalent to the operational description (\cref{thm:L2adequacyfullabs,thm:L3adequacyfullabs}). We then turn the categorical abstractions we develop into functional programming abstractions (\cref{section:higherorder}).

\subsection{Summary of Contributions}
Our contributions can be summarised as follows: %\jy{the weak distributive observation of \cref{section:interaction-with-rung-1} could go here, too}
\begin{itemize}
    \item A hierarchy of first-order probabilistic languages $\Lone$, $\Ltwo$, $\Lthree$ reconstructing Pearl's three rungs operationally, with intervention as substitution and twinning as a vectorisation program transformation (\cref{section:hierarchylanguages}).
    \item A unified account of contextual equivalences that recovers the full spectrum of causal model equivalences by varying the class of admissible contexts (\cref{section:scms}).
    \item An SCM embedding (\cref{section:scms}) into $\Lthree$ under which our contextual equivalences recover --- and generalise --- the observational, interventional, and counterfactual equivalences developed by Bongers et al.~\cite{Bongers_2021}; their counterfactual equivalence arises as the two-world special case.
    \item A denotational semantics, implementing interventions using grading and twinning using world-polymorphic vectorisation, fully abstract with respect to the contextual equivalences under suitable conditions on the underlying model (\cref{section:densem}).
    \item A higher-order extension of $\Lthree$, $\LHO$, constructed from the first-order denotational semantics whenever the underlying probabilistic language is itself higher order. We show that $\Lthree$ compiles into $\LHO$ in a semantic-preserving way, and illustrate $\LHO$'s extra expressiveness with examples using higher-order and cross-world interventions (an intervention in one world that reads a value from another), such as mediation analysis (\cref{section:higherorder}).
    \item A definitional implementation of $\LHO$ as a standard Haskell library, witnessing that the whole denotational account is directly executable (\cref{subsection:discussion-and-implementation}).
\end{itemize}
Furthermore, our construction is parametric throughout in the underlying probabilistic language: the same causal layers can be built on any suitable probabilistic language, modelled semantically as a category with a probability monad and enough structure.

\paragraph{Scope} Throughout, we study causal inference with a fully specified model. The causal mechanisms and their priors are given, and we answer queries by Bayesian inference. We therefore side-step causal \emph{identifiability} (e.g.~the do-calculus \cite{pearl2009causality}) and causal \emph{discovery} (see \Cref{section:related}). 

\section{A Hierarchy of Causal Languages}\label{section:hierarchylanguages}

This section makes the ad hoc program surgeries in \cref{subsection:primer} formal. We construct Pearl's three rungs of causality using first-order languages $\Lone,\Ltwo, \Lthree$, each exposing just enough extra structure to make its query a principled program transformation: do-intervention becomes substitution into a typed hole, and twinning becomes a vectorisation transform. We exemplify this development with the car example, one feature per rung. Throughout we keep the three languages as simple as possible, staying close to structural causal models, in part to arrive at the right denotational semantics (\cref{section:densem}). In \cref{section:higherorder}, we generalise that semantics substantially, recovering a full higher-order causal language.

\subsection{Rung 1: Standard Bayesian Probabilistic Programming}\label{subsec:rung1}
Rung 1 is our starting point: it needs no causal machinery. An observational question is ordinary conditioning  (in \cref{section:intro} it found the tank empty with probability $\tfrac57\approx0.71$). As such, we define the rung 1 language $\Lone$ as a first-order probabilistic programming language, in the image of the FOPPL of~\cite{vandemeent2021introductionprobabilisticprogramming}, so that an $\Lone$ program reads as a Bayesian network in straight-line form. Then, the rung-1 row of the car model example (\Cref{fig:carmodel}) is an $\Lone$ program, and answering the observation query in \cref{subsection:primer} simply consists of running the model, conditioning on \texttt{carStarts}, and returning \texttt{fuel}. 
% For example, we reproduce the car model in $\Lone$ in \Cref{fig:rung1carmodel}. To answer an observational query like the one in \cref{section:intro} ($\Pr(\mathsf{fuel} \mid \neg \mathsf{carStarts})$), we simply , as in \cref{subfig:rung1query}. 

% \begin{figure}[t]
%   \begin{minipage}{.45\textwidth}
% \begin{codelisting}{haskell}{true}
% $\mathsf{carModel}_1 \eqdef$ 
%   let fuel    = bernoulli 0.8 in
%   let battery = bernoulli 0.9 in
%   let carStarts = fuel && battery in
%   return (fuel, battery, carStarts)
% \end{codelisting}
% \subcaption{Rung 1 Car Model}
% \label{subfig:rung1car}
% \end{minipage}\hfill
% \begin{minipage}{.45\textwidth}
% \begin{codelisting}{haskell}{true}
% let joint = $\mathsf{carModel}_1$ in
%   condition($\pi_2$ joint == False)
%   return $\pi_0$ joint
% -- Answer: $\frac{2}{7} \approx 0.29$
% \end{codelisting}
% \subcaption{Rung 1 Query}
% \label{subfig:rung1query}
% \end{minipage}
% \caption{Rung 1 car model and query $\Pr(\mathsf{fuel} \mid \neg \mathsf{carStarts})$}
% \label{fig:rung1carmodel}
% \end{figure}
% Read the \texttt{let}s as a causal graph: each binding is a node, and the variables in its body are
% its incoming edges, so \texttt{carStarts} depends on \texttt{fuel} and \texttt{battery}. This dataflow is the
% program's \emph{causal} structure --- the tank's state is generated before, and feeds into, the car starting.
% The observational answer is the conditioning computation of \cref{section:intro} (the $\tfrac57$ above); we make the conditioning construct it uses precise next.

\subsubsection{Syntax and Type System.}\label{subsubsection:l1syntax} 
\begin{figure}
\centering
{\footnotesize$\displaystyle
\begin{array}{@{}l@{\;\;}r@{\;}l@{\quad}l@{}}
\text{Types} & A,B &::= 1 \mid \booleans \mid \reals \mid A\times B \mid \Maybe{A} & (\Lone, \Ltwo, \Lthree) \\
\text{Values} & v &::= c \mid (v,v') \mid \Just{v} \mid \Nothing & (\Lone, \Ltwo, \Lthree) \\
\text{Queries} & q &::= \scoringquery{x}{e}{t}{e'} &(\Lone, \Ltwo, \Lthree)\\[2pt]
\text{Expressions} & e &::= c \mid f(e_1\dots e_n) \mid x \mid (e_1,e_2) \mid \pi_i(e) \mid \Just{e} \mid \Nothing & (\Lone, \Ltwo, \Lthree)\\
 & &\cnewm{{}\mid \ell} & \cnewm{(\Ltwo, \Lthree \text{: intervention label})}\\[2pt]
\text{Terms} & t &::= \return{e} \mid \letbind{x}{e}{t} & (\Lone,\Ltwo)\\
 & t &::= \return{e} \mid \cnewm{\xletbind{x}{e}{t}} \mid \cnewm{\nletbind{x}{e}{t}} & \cnewm{(\Lthree\text{: exo/endo})}\\[2pt]
\text{Intv.\ types} & \tau &::= \cnewm{1 \mid \Maybe{A} \mid \tau\times\tau'} & \cnewm{(\Ltwo,\Lthree)}\\
\text{Intv. contexts} & \Delta &::= \cnewm{\cdot \mid \Delta,\ell{:}\tau} & \cnewm{(\Ltwo,\Lthree)}
\end{array}$}
\caption{Syntax of $\Lone, \Ltwo$ and $\Lthree$. Types, values, and queries are shared by all three.
The annotation on the right marks the languages that are applicable. $\Ltwo$ adds the intervention label $\ell$ with the
intervention types and contexts; $\Lthree$ refines \texttt{let} into exogenous/endogenous forms.}
\label{fig:syntax}
\end{figure}

\begin{figure}
  \begin{align*}
    &\begin{prooftree}\infer0{\etypingone{\Gamma, x{:}A, \Gamma'}{x}{A}}\end{prooftree}
    && \begin{prooftree}\hypo{c \in \Constants(A)}\infer1{\etypingone{\Gamma}{c}{A}}\end{prooftree}
    && \begin{prooftree}\hypo{f \in \Functions(A_1\dots A_k, A)}\hypo{(\etypingone{\Gamma}{e_i}{A_i})_{i=1}^k}
        \infer2{\etypingone{\Gamma}{f(e_1\dots e_k)}{A}}\end{prooftree}
  \end{align*}
  % \begin{align*}
  %   &\begin{prooftree}\hypo{(\etypingone{\Gamma}{e_i}{A_i})_{i=1,2}}\infer1{\etypingone{\Gamma}{(e_1, e_2)}{A_1\times A_2}}\end{prooftree}
  %   && \begin{prooftree}\hypo{\etypingone{\Gamma}{e}{A_1\times A_2}}\infer1{\etypingone{\Gamma}{\pi_i(e)}{A_i}}\end{prooftree}
  %   && \begin{prooftree}\hypo{\etypingone{\Gamma}{e}{A}}\infer1{\etypingone{\Gamma}{\Just{e}}{\Maybe{A}}}\end{prooftree}
  %   && \begin{prooftree}\infer0{\etypingone{\Gamma}{\Nothing}{\Maybe{A}}}\end{prooftree}
  % \end{align*}
  \begin{align*}
    &\begin{prooftree}\hypo{\etypingone{\Gamma}{e}{A}}\infer1{\ttypingone{\Gamma}{\return{e}}{A}}\end{prooftree}
    && \begin{prooftree}\hypo{\etypingone{\Gamma}{e}{A}}\hypo{\ttypingone{\Gamma, x{:}A}{t}{B}}
        \infer2{\ttypingone{\Gamma}{\letbind{x}{e}{t}}{B}}\end{prooftree}
    &&     &\begin{prooftree}\hypo{\ttypingone{\Gamma}{t}{A}}
      \hypo{\etypingone{\Gamma, x{:}A}{e}{\reals}}
      \hypo{\etypingone{\Gamma, x{:}A}{e'}{B}}
        \infer3{\qtypingone{\Gamma}{\scoringquery{x}{e}{t}{e'}}{B}}\end{prooftree}
  \end{align*}
  \caption{Type system of $\Lone$ (selected rules).}
  \label{fig:L1typing}
\end{figure}

We now make this formal. The syntax of all three languages is collected in \Cref{fig:syntax}%\jy{I find the figure difficult to understand, e.g.~why are pair values unannotated, but projections marked $L_1$ (but not $L_1,L_2$)?  Perhaps better to list all the languages in which each construct occurs (so types would be $L_1,L_2,L_3$, for example)}
; the $\Lone$ fragment is its types $A$, expressions $e$, terms $t$, values $v$, and queries $q$. The definition of $\Lone$ is parameterised over a collection of (possibly probabilistic) function symbols $f\in\Functions(A_1\dots A_k,A)$, which we leave implicit throughout. Constants $c\in\Constants(A)$ on the other hand are fixed, with $\Constants(\reals)=\reals$, $\Constants(\booleans)=\booleans$, $\Constants(1) = \{\opskip\}$, and $\varnothing$ otherwise. 
% Function symbols $f\in\Functions(A_1\dots A_k,A)$ are a collection of typed and possibly probabilistic functions. 
% making $\Lone$'s definition parameterised over it.

We make two deliberate restrictions to simplify the setting and keep our languages close to graphical models. First, all branching is \emph{soft}: we keep a soft conditional $\opif\in\Functions(\booleans\times A\times A,A)$ and, for interventions, a soft selection $\opapplyIntv\in\Functions(\Maybe{A}\times A,A)$ (\cref{subsec:rung2}), but omit general data-dependent control flow.  In particular, there is no binding \texttt{case}-eliminator. 
% Both $\opif$ and $\opapplyIntv$ select among \emph{already-evaluated} values, so they introduce no binders. 
This keeps the language simple and avoids interaction between branching and twinning (\cref{subsec:rung3}). Second, all \texttt{let} bindings are at top level, with no nesting, so a program is a straight-line sequence of bindings in close correspondence with a Bayesian network and, later, a structural causal model (\cref{subsection:relationtoscms}); this is
also what makes the program transformations below convenient to state. These restrictions still suffice for the car model above. The typing judgements, $\etypingone{\Gamma}{e}{A}$ for expressions and $\ttypingone{\Gamma}{t}{A}$ for terms, with $\Gamma=x_1{:}A_1,\dots,x_n{:}A_n$ an ordinary context, are in \Cref{fig:L1typing}. The values $v$ form a subgrammar of expressions; we write $\Values(A)$ for the values of type $A$.

We keep Bayesian conditioning as a small separate layer of \emph{queried models} that wraps a term once, at the outermost level: $q = \scoringquery{x}{e}{t}{e'}$. That is: run $t$, bind its result to $x$, score by the real-valued \emph{expression} $e$, and return $e'$. Hard conditioning is encoded in the standard way (e.g.~\cite{dippl}), $\opcondition(e)\eqdef\opscore(\opif(e,1,0))$ for a Boolean expression $e$, written in the same shape. %:$\letbind{x}{t}{\opcondition(e)};\ \return{e'}$. 
For example we can write the car query as $\letbind{x}{\mathsf{carModel}}{\opcondition(\pi_{2}(x) = \false)};\ \return{\pi_0(x)}$. Queries are typed by $\qtypingone{\Gamma}{q}{A}$ (\Cref{fig:L1typing}). Scoring by a single expression applied at the end is a non-standard choice and less expressive than the pervasive conditioning of standard PPLs. We make it because the question of conditioning is orthogonal to the causal structure we study. Denotationally this is justified by the submonad $\Prob\hookrightarrow\Meas$: two score-free programs are denotationally equal in $\Kl{\Prob}$ iff they are denotationally equal under scoring, in $\Kl{\Meas}$. Pervasive conditioning is recovered in the higher-order language of \cref{section:higherorder}.

% \subsubsection{Why rung 1 stops here.} As \cref{section:intro} showed, conditioning cannot separate seeing from
% doing: observing a start forces $\Pr(\textsf{fuel}\mid\textsf{carStarts})=1$, while \emph{forcing} a start must
% leave $\Pr(\textsf{fuel})=0.8$. The distribution does not even record the direction of the arrows --- by
% disintegration (re-factoring a joint law into a different chain of conditionals) the same law over the pair
% $(\textsf{fuel},\textsf{carStarts})$ can be refactored to generate \textsf{fuel} from \textsf{carStarts}. To
% intervene we must expose the dataflow itself --- the move to rung 2 (\cref{subsec:rung2}). \todo{missing forward reference to section 3}

\subsubsection{Denotational Semantics.} \label{subsubsection:l1densem} 
We are interested in three semantic models of $\Lone$: $\Set$ (the category of sets and functions), $\Sbs$ (the category of standard Borel spaces and measurable functions) and $\Qbs$ (the category of quasi-Borel spaces \cite{Heunen_2017}). We unify the presentation by working abstractly in what we call an \emph{$\Lone$-model}, that is a category $\catc$ with the following structure:
\begin{itemize}
  \item Finite products and coproducts, with products distributing over coproducts, so $\Maybe{X}=X+1$ and
  $\booleans=1+1$ where $1$ is the terminal object of $\catc$. More generally, for any finite set $A$ we write $\ul{A} \eqdef \coprod_A 1$, so that $\booleans = \ul{2}$. 
  \item An object $\sem{\reals}$ interpreting $\reals$, with $\reals$ embedding into the points $\catc(1,\sem{\reals})$
  \item A commutative affine monad $\Prob$, which we call the \emph{normalised} probability monad. For $\Set$ this is the finitely-supported distribution monad; for $\Sbs$ and $\Qbs$ this is the standard probability monad. 
  \item A commutative monad $\Meas$, which we call the \emph{unnormalised} probability monad, such that $\Prob$
  is a submonad of $\Meas$, witnessed by $\opsample:\Prob\to\Meas$, and together with a scoring map
  $\opscore:\sem{\reals}\to\Meas(1)$. For all three models there are different possible choices; the difference is subtle and orthogonal to our concerns. One uniform choice we can make is $\Meas(X) \eqdef \Prob(X \times \reals_{\geq 0})$. If we do so, we can define $\opscore$ in all three models as $\opscore(r) = \eta^\Prob (*, \max(r, 0))$, where $\eta^\Prob$ is the unit of the $\Prob$ monad.
  \item An interpretation $\sem{f} \in \catc(\prod_i \sem{A_i}, \Prob(\sem{A}))$ for each $f \in \Functions((A_i)_i, A)$.  % Recall from \cref{subsubsection:l1syntax} that we left function symbols unspecified; this is because if we fix a semantic domain $\catc$, we can in principle add any map $\catc(\prod_i \sem{A_i}, \Prob(\sem{A}))$ as a function symbol in $\Functions((A_i)_i, A)$. Here, we are stating that all the function symbols we consider, such as $\opif$ or $\opapplyIntv$, do have a canonical interpretation in $\catc$. \todo{what's a better way of doing this?}
\end{itemize}
Each type $A$ is naturally interpreted as an object $\sem{A} \in \Ob(\catc)$; values $v \in \Values(A)$ are interpreted as points $\sem{v} : 1 \to \sem{A}$; expressions and terms denote normalised kernels $\sem{e},\sem{t}:\sem{\Gamma}\to\Prob(\sem{A})$; and queries denote
unnormalised (weighted) ones $\sem{q}:\sem{\Gamma}\to\Meas(\sem{A})$, as defined inductively in \Cref{fig:L1densem}. Because both $\Prob$ and $\Meas$ are commutative monads, their Kleisli categories admit a symmetric monoidal structure \cite{kock72}; i.e. for $T \in \{ \Prob, \Meas \}$, we have a well-defined monoidal product $f \times g : A \times C \to T(B \times D)$ of any two Kleisli maps $f: A \to T(B)$ and $g: C \to T(D)$, and a symmetry isomorphism $\sigma_{A, B}: A \times B \to T(B \times A)$.

\begin{figure}
\begin{align*}
\sem{\return{e}} &=\sem{e} \in \Kl{\Prob}(\sem{\Gamma}, \sem{A})\\
\sem{\letbind{x}{e}{t}}&= \sem{t} \circ (\id \times \sem{e})\circ \mathsf{copy}^2_{\sem{\Gamma}}\in \Kl{\Prob}(\sem{\Gamma}, \sem{B}) \\
\left\llbracket 
\begin{multlined}
  \letbind{x}{t}{\opscore(e)};\\ \return{e'}
\end{multlined}
\right\rrbracket % \sem{\scoringquery{x}{e}{t}{e'}} 
&\eqdef \left(\begin{multlined}
  (\lambda_{\sem{B}}\circ (\opscore \circ \opsample\sem{e}) \times \opsample\sem{e'}) \circ (\id \times \sigma_{\sem{\Gamma},\sem{A}} \\ \times \id) \circ (\id \times \id \times (\mathsf{copy}^2_{\sem{A}} \circ \opsample\sem{t}))\circ \mathsf{copy}^3_{\sem{\Gamma}}
\end{multlined}\right)\\ & 
\in \Kl{\Meas}(\sem{\Gamma}, \sem{B})
% \sem{\Gamma}\xrightarrow{\langle\id,\sem{e}\rangle}\sem{\Gamma}\times\Prob(\sem{A})
% \xrightarrow{\sem{t}^\dagger}\Prob(\sem{B}),
\end{align*}
  \caption{Denotational Semantics for $\Lone$: selected rules}
  \label{fig:L1densem}
\end{figure}

% \begin{align*}
% \sem{\return{e}}&=\sem{e}\\
% \sem{\letbind{x}{e}{t}}&= \gamma: \sem{\Gamma} \vdash x \leftarrow \sem{e}(\gamma); \sem{t}(\gamma, x)
% % \sem{\Gamma}\xrightarrow{\langle\id,\sem{e}\rangle}\sem{\Gamma}\times\Prob(\sem{A})
% % \xrightarrow{\sem{t}^\dagger}\Prob(\sem{B}),
% \end{align*}
% where $(-)^\dagger:\catc(\Gamma\times X,T(Y))\to\catc(\Gamma\times T(X),T(Y))$ is the strong-monad lifting for
% $T=\Prob,\Meas$. Scoring is interpreted in $\Meas$:
% \[ \todo{fix defn}
% \sem{\scoringquery{x}{e}{t}{e'}}=\sem{\Gamma}\xrightarrow{\langle\id,\,\opsample\circ\sem{t}\rangle}
% \sem{\Gamma}\times\Meas(\sem{A})\xrightarrow{f^\dagger}\Meas(\sem{A}),
% \]
% with $f:\sem{\Gamma}\times\sem{A}\to\Meas(\sem{A})$ the composite (coherence isomorphisms omitted)
% \begin{align*}
% \sem{\Gamma}\times\sem{A}
% &\xrightarrow{\langle\id,\,\opsample\circ\sem{e}\rangle}\sem{\Gamma}\times\sem{A}\times\Meas(\sem{\reals})\\
% &\xrightarrow{\langle\pi_{\sem{A}},\,\opscore\rangle}\sem{A}\times\Meas(1)\xrightarrow{\mathrm{str}}\Meas(\sem{A}).
% \end{align*}
% We use three $\Lone$-models: the discrete model $\Set$, with $\Prob$ the finitely-supported distribution monad and $\Meas=\Prob((-)\times\posreals)$; the first-order continuous model $\Sbs$ of standard Borel spaces, with $\Prob$ the Giry monad and the same $\Meas$; and the higher-order continuous model $\Qbs$ of quasi-Borel spaces~\cite{Heunen_2017}, with $\Prob,\Meas$ as in~\cite{lazyppl,Heunen_2017}. (\todo{subtlety on choice of Meas}) 

Additionally, we say that an $\Lone$ model is \emph{concrete} if it satisfies the following two properties. Our example categories $\Set$, $\Sbs$ and $\Qbs$ are all concrete; in \cref{section:densem}, we will also consider non-concrete models of the form $[\Bij, \catc]$, where $\catc$ is concrete. 
\begin{enumerate}[label=(C\arabic*)]
  \item \label[property]{L1modelproperty1} The map $\sem{\cdot}: \Values(A) \to \catc(1, \sem{A})$ is a bijection for any $\Lone$-type $A$. This holds in our example categories in particular because coproducts are given by disjoint unions on the underlying sets. 
  \item \label[property]{L1modelproperty2} For any $\Lone$-type $A$ and $\catc$-morphisms $f, f': \sem{A} \to X$, if for all $v \in \Values(A)$ we have $f \circ \sem{v} = f' \circ \sem{v}$, then $f = f'$. This is a separation property for values.
\end{enumerate}
% \todo{should I add this?} In particular, when $\catc$ is concrete, the assignment $A \mapsto \ul{A}$ is a full, faithful and cartesian functor $\FinSet \to \catc$, so we may reason about such objects set-theoretically (\todo{add reference}). 

% \todo{better justification} Keeping scoring as a single outer query is justified by the submonad $\Prob\hookrightarrow\Meas$: the score-free fragment already carries the causal structure of the program, and because $\opsample$ is faithful, two score-free terms agree under all scorings iff they agree without scoring. Scoring is therefore \emph{orthogonal} to causal structure -- the question of scoring is independent of that of causal models -- and we reason with the score-free $\Prob$ fragment from here on.

\subsection{Rung 2: Interventions as Holes and Substitution}\label{subsec:rung2}
% \subsubsection{Idea} 
We showed in \Cref{subsection:primer} that interventions can be seen as a local program edit, similarly to \cite{witty2019synthesis}. In $\Ltwo$, we enable such edits by exposing hooks in the dataflow as typed free variables $\ell$ that we call \emph{intervention labels}, and perform the program edits by substitution. Our innovation is to associate each $\ell$ with an \emph{intervention type} $\tau$, a special type that comes with a syntactic `do-nothing' intervention. For example, \Cref{fig:rung2carmodel} implements the car model example. The model code (\Cref{subfig:rung2car}) adds an intervention label $\ell$ of type $\Maybe{\booleans}$ on \texttt{fuel}, with default value $\Nothing$. 
%intuitively, $\Nothing$ is thought of as no intervention, and $\Just{\true}$ means setting \texttt{fuel} to true. 
The label is used via the function symbol $\opapplyIntv \in \Functions(\Maybe{\booleans}\times \booleans, \booleans)$, with $\opapplyIntv(\Just{v},e)=v$ and $\opapplyIntv(\Nothing,e)=e$. %% : it uses the intervention value when the label is set, and otherwise leaves $e$ untouched.
It is then clear that substituting $\Just{\true}$ for $\ell$ yields a program semantically equal to the intervened one (\Cref{subfig:rung2query}).

\begin{figure}
\begin{minipage}{.47\textwidth}
  \begin{codelisting}[escapeinside={(*}{*)}]{haskell}{true}
  $\mathsf{carModel}_2 \eqdef $ 
  (let fuel    = bernoulli 0.8 in
  (*\cnew{\highlightcolor{let} fuel\_intv = applyIntv $\ell$ fuel \highlightcolor{in}}*)
  let battery = bernoulli 0.9 in
  let carStarts = (*\cnew{fuel\_intv}*) && battery in
  return carStarts)
  \end{codelisting}
\subcaption{Rung 2 Car Model (Changes wrt Rung 1 are highlighted)}
\label{subfig:rung2car}
\end{minipage}\hfill
\begin{minipage}{.47\textwidth}
  \begin{codelisting}[escapeinside={(*}{*)}]{haskell}{true}
  $\opdo(\ell \mapsto \Just{\true})\{\mathsf{carModel}_2\} \equiv_1 $
  let fuel    = bernoulli 0.8 in
  (*\cnew{\highlightcolor{let} fuel\_intv = True \highlightcolor{in}}*)
  let battery = bernoulli 0.9 in
  let carStarts = fuel_intv && battery in
  return carStarts
  \end{codelisting}
\subcaption{Rung 2 car model after query (where $\equiv_1$ is rung 1 denotational equality)}
\label{subfig:rung2query}
\end{minipage}
\caption{Rung 2 Car Model}
\label{fig:rung2carmodel}
\end{figure}

\subsubsection{Syntax and Type System.} Formally, $\Ltwo$ extends $\Lone$'s expressions with intervention labels $\ell$ and
tracks open labels in a context $\Delta$ (\Cref{fig:syntax}). Labels are tracked \emph{linearly} (each
label in $\Delta$ occurs exactly once) so that $\Delta$ records the open intervention sites exactly. The linear tracking is a convenience and is not essential to the development. The judgements become
$\etypingtwo{\Gamma}{\Delta}{e}{A}$ and $\ttypingtwo{\Gamma}{\Delta}{t}{A}$ (\Cref{fig:L2typing}). Erasing
every label to its default sends a $\Ltwo$ term to its factual $\Lone$ reading $\forget_2(t)$.

\subsubsection{Intervention Types.} 
Each label carries a type and a static default, similarly to Haskell's $\mathsf{Data.Default}$ class~\cite{haskellDatadefault}. The default is the value that means ``do nothing'', the intervention that leaves the program unchanged; it need not coincide with the variable's factual value. 

While the language does not fix how a label should be consumed, there is usually one fixed way of consuming a label that matches the causality literature. For example, a Pearl style perfect intervention \cite{pearl2009causality} corresponds to a $\Maybe{\cdot}$-typed label, with default $\Nothing$, consumed by $\opapplyIntv$ (see \Cref{fig:rung2carmodel}). If we were to fix every label to be $\mathsf{Maybe}$-typed with $\opapplyIntv$ as its consumer, we would recover \cite{lafi-wang}'s notion of an \emph{intervention point}~\cite{chirho}. Here, we instead let the programmer choose how to apply an intervention. This is useful later when we generalise to higher order interventions (\cref{subsection:higherorderintv}), where different intervention idioms could share the same intervention type. Formally, 
intervention types form a grammar $\tau$ (\Cref{fig:syntax}), each with an underlying type
$\tau{\downarrow} = \tau$ and a do-nothing default $\opdefault(\tau) \in\Values(\tau{\downarrow})$:
\begin{align*}
  \opdefault(1)=\opskip, && \opdefault(\Maybe{A})=\Nothing,
&&\opdefault(\tau\times\tau')=(\opdefault(\tau),\opdefault(\tau')).
\end{align*}
% \begin{lemma}
% For every $\tau$, $\tau{\downarrow}$ is a type and $\opdefault(\tau)\in\Values(\tau{\downarrow})$.
% \end{lemma}
Note that the only non-trivial intervention type is the $\Maybe{\cdot}$ type; we also include the product and unit types as bundled and trivial interventions respectively.
% We include only $\Maybe{\cdot}$ as a non-trivial intervention type. Richer intervention types --- dependent, stochastic, or mechanism-changing
% interventions, each with its own consumer for which the default means ``do nothing'' --- are added in
% \cref{subsection:higherorderintv}, where the higher-order language makes them pay off.

\begin{figure}
  % \textbf{New rules}
  \begin{align*}
    &\begin{prooftree}\infer0{\etypingtwo{\Gamma}{\ell{:}\tau}{\ell}{\tau{\downarrow}}}\end{prooftree}
    && \begin{prooftree}\hypo{\etypingtwo{\Gamma}{\sigma(\Delta)}{e}{A}}
        \infer1[\text{($\sigma$ perm.)}]{\etypingtwo{\Gamma}{\Delta}{e}{A}}\end{prooftree}
    && \begin{prooftree}\hypo{\ttypingtwo{\Gamma}{\sigma(\Delta)}{t}{A}}
        \infer1[\text{($\sigma$ perm.)}]{\ttypingtwo{\Gamma}{\Delta}{t}{A}}\end{prooftree}
  \end{align*}
  % \textbf{Adapted rules}
  \begin{align*}
    &\begin{prooftree}\infer0{\etypingtwo{\Gamma, x{:}A, \Gamma'}{\cdot}{x}{A}}\end{prooftree}
    && \begin{prooftree}\hypo{\etypingtwo{\Gamma}{\Delta}{e}{A}}\infer1{\ttypingtwo{\Gamma}{\Delta}{\return{e}}{A}}\end{prooftree}
    && \begin{prooftree}\hypo{\etypingtwo{\Gamma}{\Delta}{e}{A}}\hypo{\ttypingtwo{\Gamma, x{:}A}{\Delta'}{t}{B}}
        \infer2{\ttypingtwo{\Gamma}{\Delta,\Delta'}{\letbind{x}{e}{t}}{B}}\end{prooftree}
  \end{align*}
  \caption{Type system of $\Ltwo$ (selected rules). Top row is new rules; bottom row is adapted rules from $\Lone$.}
  \label{fig:L2typing}
\end{figure}

\subsubsection{\emph{Do}-Intervention as Substitution.} For any
$\ttypingtwo{\Gamma}{(\ell_i{:}\tau_i)_{i=1}^k}{t}{A}$, a subset $I\subseteq[1\dots k]$, and values
$u_i\in\Values(\tau_i{\downarrow})$ ($i\in I$), a closing \emph{do}-intervention is the simultaneous
substitution
\[
\opdo(\{\ell_i\mapsto u_i\}_{i\in I})\{t\}\eqdef t\,\bigl[\,(u_i/\ell_i)_{i\in I},\ (\opdefault(\tau_j)/\ell_j)_{j\notin I}\,\bigr].
\]
\begin{lemma}[Do preserves typing]
If $\ttypingtwo{\Gamma}{(\ell_i{:}\tau_i)_{i=1}^k}{t}{A}$, $I\subseteq[1\dots k]$ and
$u_i\in\Values(\tau_i{\downarrow})$ for $i\in I$, then
$\ttypingone{\Gamma}{\opdo(\{\ell_i\mapsto u_i\}_{i\in I})\{t\}}{A}$.
\end{lemma}
\noindent For example, $\opdo(\varnothing)\{t\}=\forget_2(t)$ is the erasure, and
$\opdo(\ell\mapsto\Just{\true})$ on the car gives \Cref{subfig:rung2query}. 

% A \emph{do}-intervention can only replace a hole by a \emph{value} --- this is Pearl's notion of a
% \emph{perfect intervention}. The restriction is deliberate: it keeps us within a classical causal-modelling
% workflow rather than a fully higher-order, programmable notion of intervention, in the interest of staying as
% simple as possible. It already suffices to develop the denotational semantics of \cref{section:densem}, and
% the more general interventions --- stochastic, mechanism-changing, world-dependent --- come essentially for
% free once this apparatus is internalised in the higher-order language of \cref{section:higherorder}.

\subsection{Rung 3: Counterfactuals as Vectorisation}\label{subsec:rung3}
% \subsubsection{Idea} 
We showed in \Cref{subsection:primer} that the core step for computing a counterfactual query is \emph{twinning} the model into a factual world and a counterfactual world, sharing certain draws (here \texttt{fuel} and \texttt{battery}). When doing so, whether a draw should be \emph{shared} across worlds or \emph{resampled} independently is a modelling decision. In causality terms, shared (\emph{exogenous}) draws are the common circumstances; resampled (\emph{endogenous}) draws are noise assumed independent per world. In $\Lthree$, we expose the choice as exogenous/endogenous \texttt{let}-annotations. 

\begin{figure}
\begin{minipage}{.47\textwidth}
\begin{codelisting}[escapeinside={(*}{*)}]{haskell}{true}
$\mathsf{carModel}_3 \eqdef$
let (*\cnew{\highlightcolor{exo}}*)  fuel    = bernoulli 0.8 in
let (*\cnew{\highlightcolor{endo}}*) fuel_intv = applyIntv $\ell$ fuel in

let (*\cnew{\highlightcolor{exo}}*)  battery = bernoulli 0.9 in
let (*\cnew{\highlightcolor{endo}}*) carStarts = fuel_intv && battery in

return carStarts
\end{codelisting}
\subcaption{Rung 3 Car Model (Changes are highlighted)}
\label{subfig:rung3car}
\end{minipage}\hfill
\begin{minipage}{.47\textwidth}
  \begin{codelisting}[escapeinside={(*}{*)}]{haskell}{true}
$\twin_2\{\mathsf{carModel}_3\}\eqdef$
let fuel = bernoulli 0.8 in
(*\cnew{\highlightcolor{let} fuel\_intv\_0 = applyIntv $\ell^{(0)}$ fuel \highlightcolor{in}}*)
(*\cnew{\highlightcolor{let} fuel\_intv\_1 = applyIntv $\ell^{(1)}$ fuel \highlightcolor{in}}*)
let battery = bernoulli 0.9 in 
(*\cnew{\highlightcolor{let} carStarts\_0 = fuel\_intv\_0 \&\& battery \highlightcolor{in}}*)
(*\cnew{\highlightcolor{let} carStarts\_1 = fuel\_intv\_1 \&\& battery \highlightcolor{in}}*)
return ((*\cnew{carStarts\_0, carStarts\_1}*))
\end{codelisting}
\subcaption{Rung 3 car model after query}
\label{subfig:rung3query}
\end{minipage}
\caption{Rung 3 Car Model}
\label{fig:rung3carmodel}
\end{figure}

We give the car model example in \Cref{fig:rung3carmodel}. Here, \texttt{fuel} and \texttt{battery} are exogenous: they encode the fuel and battery status of the same car across the two worlds. The intervenable variable \texttt{fuel\_intv} and the outcome \texttt{carStarts} are endogenous: they will be different in the two worlds. The same distinction applies to the intervention labels: here, the $\ell$ label will be endogenous, meaning that under twinning, there will be two distinct labels $\ell^{(0)}, \ell^{(1)}$ corresponding to each world. Then, twinning can simply be given as a vectorisation transformation like \cite{becker26genjax} guided by those annotations. For the car model, this gives exactly \Cref{subfig:rung3query}. Performing intervention $\opdo(\{\ell^{(1)}\mapsto \Just{\true}\})$ and conditioning $\opcondition(\mathsf{carStarts}_0 = \false)$ will then give the answer to the query in \cref{section:intro}.

\subsubsection{Syntax and Type System.} $\Lthree$ refines $\Ltwo$'s \texttt{let} into exogenous and endogenous
forms (\Cref{fig:syntax}) and splits the context into shared and per-world zones. The term judgement
$\ttypingthree{\Gammaexo}{\Gammaendo}{\Deltaexo}{\Deltaendo}{t}{A}$ carries exogenous variables/labels
$\Gammaexo,\Deltaexo$ (shared across worlds) and endogenous $\Gammaendo,\Deltaendo$ (one instance per world). Expression typing $\etypingthree{\Gamma}{\Delta}{e}{A}$ is as in $\Ltwo$. Terms follow level restrictions as in staged metaprogramming~\cite{davies2017_bta,kovacs2022_2ltt,lee2026_scope_extrusion}: an exogenous
binding may depend only on exogenous variables (so it is safely shared), while an
endogenous binding may depend on both (\Cref{fig:L3typing}). The return is endogenous. Erasing the annotations
gives the $\Ltwo$ reading $\forget_3(t)$.

\begin{figure}[t]
  \begin{align*}
    &\begin{prooftree}\hypo{\etypingthree{\Gammaexo, \Gammaendo}{\Deltaendo}{e}{A}}
        \infer1{\ttypingthree{\Gammaexo}{\Gammaendo}{\cdot}{\Deltaendo}{\return{e}}{A}}\end{prooftree}
    && \begin{prooftree}\hypo{\etypingthree{\Gammaexo}{\Deltaexo}{e}{A}}
        \hypo{\ttypingthree{\Gammaexo, x{:}A}{\Gammaendo}{\Deltaexo'}{\Deltaendo'}{t}{B}}
        \infer2{\ttypingthree{\Gammaexo}{\Gammaendo}{\Deltaexo,\Deltaexo'}{\Deltaendo'}{\xletbind{x}{e}{t}}{B}}\end{prooftree}
  \end{align*}
  \[
    \begin{prooftree}\hypo{\etypingthree{\Gammaexo, \Gammaendo}{\Deltaendo}{e}{A}}
        \hypo{\ttypingthree{\Gammaexo}{\Gammaendo, x{:}A}{\Deltaexo'}{\Deltaendo'}{t}{B}}
        \infer2{\ttypingthree{\Gammaexo}{\Gammaendo}{\Deltaexo'}{\Deltaendo,\Deltaendo'}{\nletbind{x}{e}{t}}{B}}\end{prooftree}
  \]
  \caption{Type system of $\Lthree$ (select rules).}
  \label{fig:L3typing}
\end{figure}

\subsubsection{Twinning as a Program Transformation.} $n$-world twinning turns a $\Lthree$ program into an
intervenable $\Ltwo$ program that returns the joint over $n$ worlds, running exogenous bindings once (shared)
and endogenous ones $n$ times. Writing $[(x_i{:}A_i)_i]^n=(x_i^{(j)}: A_i)_{i,j}$ and
$[(\ell_i{:}\tau_i)_i]^n=(\ell_i^{(j)}{:}\tau_i)_{i,j}$ with all $x_i^{(j)},\ell_i^{(j)}$ fresh, we want the
rule
\[
\begin{prooftree}
  \hypo{\ttypingthree{\Gammaexo}{\Gammaendo}{\Deltaexo}{\Deltaendo}{t}{A}}\hypo{n\in\naturals}
  \infer2[\text{(twin)}]{\ttypingtwo{\Gammaexo,\Gammaendo^n}{\Deltaexo,\Deltaendo^n}{\twin_n\{t\}}{A^n}}
\end{prooftree}
\]
to be admissible. With $\rho_i:\dom(\Gammaexo,\Gammaendo)\to\dom(\Gammaexo,\Gammaendo^{(i)})$ and
$\rho_i':\dom(\Deltaexo,\Deltaendo)\to\dom(\Deltaexo,\Deltaendo^{(i)})$ the evident renamings, $\twin_n$ is
defined inductively:
\begin{align*}
\twin_n\{\xletbind{x}{e}{t}\} &= \letbind{x}{e}{\twin_n\{t\}},\\[-0.5ex]
\twin_n\{\nletbind{x}{e}{t}\} &= \letbind{x^{(0)}}{e[\rho_0,\rho_0']}{\dots\letbind{x^{(n-1)}}{e[\rho_{n-1},\rho_{n-1}']}{\twin_n\{t\}}},\\[-0.5ex]
\twin_n\{\return{e}\} &= \return{(e[\rho_0,\rho_0'],\dots,e[\rho_{n-1},\rho_{n-1}'])}.
\end{align*}
\begin{lemma}[Twinning preserves typing]
The \emph{(twin)} rule is admissible.
\end{lemma}
\noindent Finally, $\twin_1\{t\}$ coincides, up to renaming, with its erasure $\forget_3(t)$. 

% \subsubsection{Putting it together.} The by-hand pipeline of \cref{section:intro} is now a sequence of language
% constructs: annotate the model, apply $\twin_2$, then $\opdo(\ell^{(1)}\mapsto\Just{\true})$ on world~1, then
% $\opcondition$ on $\textsf{carStarts}_0=\false$, then infer --- recovering its $\tfrac{9}{14}\approx0.64$. One
% model, grown by two features, answers all three rungs: the tank is empty given no start with probability
% $\tfrac57\approx0.71$ (observe); the car starts if we fill the tank with probability $0.90$ (intervene); and
% it would have started, had we filled it, with probability $\tfrac{9}{14}\approx0.64$ (counterfactual).

\section{Contextual Equivalences and Structural Causal Models}\label{section:scms}
\subsection{From Pearl's Hierarchy to Contextual Equivalences}
\label{subsection:pearlhierarchy-ctxequiv}
The three rungs of causality that Pearl posits are known to be mathematically separate from each other (\cite{pearl2009causality, bareinboim:etal20}); our hierarchy of languages shares the property, in the sense that two unequal $\Ltwo$ programs could erase ($\forget_2$) to equivalent $\Lone$ programs, and two unequal $\Lthree$ programs could erase ($\forget_3$) to equivalent $\Ltwo$ programs. This property implies that the extra intension we exposed at each layer is meaningful. 

\begin{figure}[t]
  \centering
  \begin{minipage}[t]{0.46\textwidth}
\begin{codelisting}{haskell}{true}
let fuel = bernoulli 0.8 in
let fuel_intv = applyIntv $\ell$ fuel in
let carStarts = fuel_intv in
return carStarts
\end{codelisting}
    \subcaption{Mini car model}
    \label{fig:minicar}
  \end{minipage}\hfill
  \begin{minipage}[t]{0.46\textwidth}
\begin{codelisting}{haskell}{true}
let carStarts = bernoulli 0.8 in
let fuel = carStarts in
let fuel_intv = applyIntv $\ell$ fuel in
return carStarts
\end{codelisting}
    \subcaption{Mini car model, causally reversed}
    \label{fig:minicar-reversed}
  \end{minipage}
  \caption{Two programs that are observationally equivalent but
  distinguished by an intervention, witnessing
  $\equiv_2 \subsetneq \equiv_2^{\mathsf{obs}}$ (and, annotated fully
  endogenously, $\equiv_3^{\mathsf{intv}} \subsetneq
  \equiv_3^{\mathsf{obs}}$).}
  \label{fig:L2counterexample}
\end{figure}

At rung 2, a minimal example of this property is \Cref{fig:L2counterexample}, two mini-car models with the same variables \texttt{fuel} (intervenable) and \texttt{carStarts} (not intervenable), and the causal order reversed. Their erasure clearly gives the same distribution of \texttt{carStarts}, making them equivalent at rung 1, but they are also clearly distinguished by the rung 2 query $\opdo(\ell \mapsto \Just{\true})$. Rung 2 is thus sensitive to causal ordering, to which rung 1 is oblivious. 

\begin{figure}[t]
    \begin{minipage}[t]{0.8\textwidth}
\begin{codelisting}{haskell}{true}
let exo fuel = bernoulli 0.8 in
let endo fuel_intv = applyIntv $\ell$ fuel in
let endo battery = bernoulli 0.9 in -- only different line
let endo carStarts = fuel_intv && battery in
return carStarts
\end{codelisting}
  \end{minipage}
  \caption{A program interventionally equivalent
  ($\equiv_3^{\mathsf{intv}}$) but two-world inequivalent
  ($\nequiv_3^{2\text{-}\mathrm{world}}$) to the car model
  (\cref{subsec:rung3}).}
  \label{fig:L3counterexample}
\end{figure}

At rung 3, an example of this property is \Cref{fig:L3counterexample}: the exact same program as \Cref{fig:rung3carmodel}, except \texttt{battery} is made endogenous. If we erase the exo/endo annotations, the two $\Ltwo$ programs are syntactically the same, so no rung 2 query can distinguish them. However, as rung 3 programs, their twinning behaviour differs: battery will be resampled as opposed to shared across the worlds. For example, the counterfactual query in \cref{subsection:primer} will give $\Pr(\mathsf{carStarts}_1 \mid \neg \mathsf{carStarts_0}) = 0.9$, as opposed to $\frac{9}{14} \approx 0.64$ for the exogenous battery model. 
\begin{remark}
  Pearl shows that even without endogenous randomness (that our Rung 3 example relies on) we can still design two models equivalent under rung 2 queries but distinguished at rung 3 \cite{Balke1994,pearl2009causality}. 
\end{remark}
Implicitly, the definition of $\Ltwo$ and $\Lthree$ program equivalence that we have used is the \emph{contextual} one: two $\Ltwo$ programs are distinguished ($\nequiv_2$) if performing some intervention results in inequivalent $\Lone$ programs; two $\Lthree$ programs are distinguished ($\nequiv_3$) if performing twinning (for some $n$) results in inequivalent $\Ltwo$ programs. We have also implicitly compared these contextual equivalences to \emph{forgetful equivalences}, i.e.~equivalences after erasure: the mini-car models in \Cref{fig:L2counterexample} are equivalent under the action of $\forget_2$ -- `observationally'/rung 1 equivalent $\equiv_2^{\mathsf{obs}}$ -- but not equivalent under $\equiv_2$; likewise, the car models of \Cref{fig:rung3carmodel,fig:L3counterexample} are equivalent under the action of $\forget_3$ -- `interventionally'/rung 2 equivalent $\equiv_3^{\mathsf{intv}}$ -- but not equivalent under $\equiv_3$. Conversely, we note that both $\forget_2$ and $\forget_3$ are in fact equivalent to valid rung 2 and rung 3 contexts (resp.~$\opdo(\opdefault)$ and $\twin_1$). Two consequences: first, we obtain $\equiv_3 \subsetneq \equiv_3^{\mathsf{intv}}$ and $\equiv_2 \subsetneq \equiv_2^{\mathsf{obs}}$. Second, we can unify full contextual equivalences and forgetful ones in a formal framework, by considering equivalences under a chosen \emph{class} of contexts.

\subsection{Contextual Equivalences, Formally}\label{subsection:ctxequiv}
% old alias kept so no external reference dangles:
\label{subsubsection:ctxequivL3}
We proceed to formally define our framework. We write $\equiv_1$ to mean denotational equality for $\Lone$ programs. For an intervention context $\Delta$, the valid closing interventions are
\[
\Intervention([\ell_i : \tau_i]_{i=1}^k) \eqdef
\bigl\{ \{\ell_i \mapsto u_i\}_{i \in I} \bigm| I \subseteq [1 \dots k]
\wedge \forall i \in I.\ u_i \in \Values(\tau_i{\downarrow}) \bigr\}.
\]
A \emph{class of interventions} $Q$ assigns to each $\Delta$ a subset
$Q(\Delta) \subseteq \Intervention(\Delta)$, closed under restriction to
subcontexts. The precise condition is that for any context $\Delta = [\ell_i: \tau_i]_{i=1}^k$, if $\{\ell_i \mapsto u_i\}_{i \in I} \in Q(\Delta)$ is a valid intervention, then for any $J \subseteq [1\dots k]$ and any subcontext $\Delta'$ of $\Delta$ formed by a permutation of $[\ell_j: \tau_j]_{j\in J}$, the restricted intervention $\{\ell_i \mapsto u_i\}_{i \in I \cap J}$ is in $Q(\Delta')$. 
We write $\IntClass$ for the maximal class $\Delta \mapsto \Intervention(\Delta)$, and $\DefaultClass$ for the default intervention class $\Delta \mapsto \{\opdefault(\Delta)\}$, where $\opdefault$ is taken element-wise. 

% Each class of interventions $Q$ determines an $\Ltwo$ program equivalence, denoted by $\equiv_2^Q$, where two programs are equivalent if they have the same $\Lone$ behaviour under interventions $q \in Q$. Likewise, each class of interventions $Q$ and set of world counts $N \subseteq \naturals$ determine an $\Lthree$ equivalence $\equiv_3^{Q, N}$: two programs are equivalent if they are equivalent under $\equiv_2^Q$ under $n$-world twinning, for all $n \in N$. 
\begin{definition}[Causal equivalences]\label[def]{def:equivspectrum}
Let $Q$ be a class of interventions and $N \subseteq \naturals$ a set of
world counts. Define
\begin{align*}
\ttypingtwo{\Gamma}{\Delta}{t \equiv_2^{Q} t'}{A}
  &\iff \forall q \in Q(\Delta).\
    \opdo(q)\{t\} \equiv_1 \opdo(q)\{t'\},\\
\ttypingthree{\Gammaexo}{\Gammaendo}{\Deltaexo}{\Deltaendo}{t
  \equiv_3^{Q,N} t'}{A}
  &\iff \forall n \in N.\
    \twin_n\{t\} \equiv_2^{Q} \twin_n\{t'\}.
\end{align*}
\end{definition}
\begin{proposition}[Congruence and contextuality]\label[prop]{prop:congruence}
For every class $Q$ and every $N$, the relations $\equiv_2^{Q}$ and
$\equiv_3^{Q,N}$ are congruences: $t \equiv t'$ implies $C[t] \equiv
C[t']$ for every context $C$ of the respective language. Consequently
$\equiv_2$ and $\equiv_3$ coincide with contextual equivalence in the
usual sense: programs are related iff all their closing transformations,
in all program contexts, are $\equiv_1$-equal.
\end{proposition}
\Cref{def:equivspectrum} defines a family of `causal' equivalences for each of $\Ltwo$ and $\Lthree$ by varying the class of interventions and world counts. \Cref{prop:congruence} establishes that our causal equivalences are in fact \emph{contextual} equivalences: $\equiv_2^Q$ is equivalence under all contexts of the form $C_1[\opdo(q)\{C_2[-]\}]$ where $q \in Q$, $C_1$ and $C_2$ are respectively $\Lone$ and $\Ltwo$ contexts; $\equiv_3^{Q, N}$ is equivalence under all contexts of the form $C_1[\opdo(q)\{C_2[\twin_n\{C_3[-]\}]\}]$, where $q \in Q$, $n \in N$, and $C_1, C_2, C_3$ are respectively $\Lone$, $\Ltwo$ and $\Lthree$ contexts. Note that while it is common in the literature for contextual equivalences to be defined relative to an operational semantics, our contextual equivalences are relative to a \emph{denotational} observable ($\Lone$ equivalence), following \cite{MILNER19771}'s tradition.

% Note that similarly to \cite{MILNER19771}, our contextual equivalences are defined on top of a \emph{denotational} observable ($\Lone$ equivalence) and not an operational one, as is common in the literature. 
Remarkably, the intuitive notions of program equivalence in \Cref{subsection:pearlhierarchy-ctxequiv} can be formalised as special cases of our framework: full contextual equivalences are defined as $\equiv_2 \eqdef \equiv_2^{\IntClass}$ and $\equiv_3 \eqdef \equiv_3^{\IntClass, \naturals}$, and forgetful equivalences are given by $\equiv_2^{\mathsf{obs}} \eqdef \equiv_2^{\DefaultClass}$, $\equiv_3^{\mathsf{obs}} \eqdef \equiv_3^{\DefaultClass, \{1\}}$ (`observational equivalence' for $\Lthree$ programs), and $\equiv_3^{\mathsf{intv}} \eqdef \equiv_3^{\IntClass, \{1\}}$. 

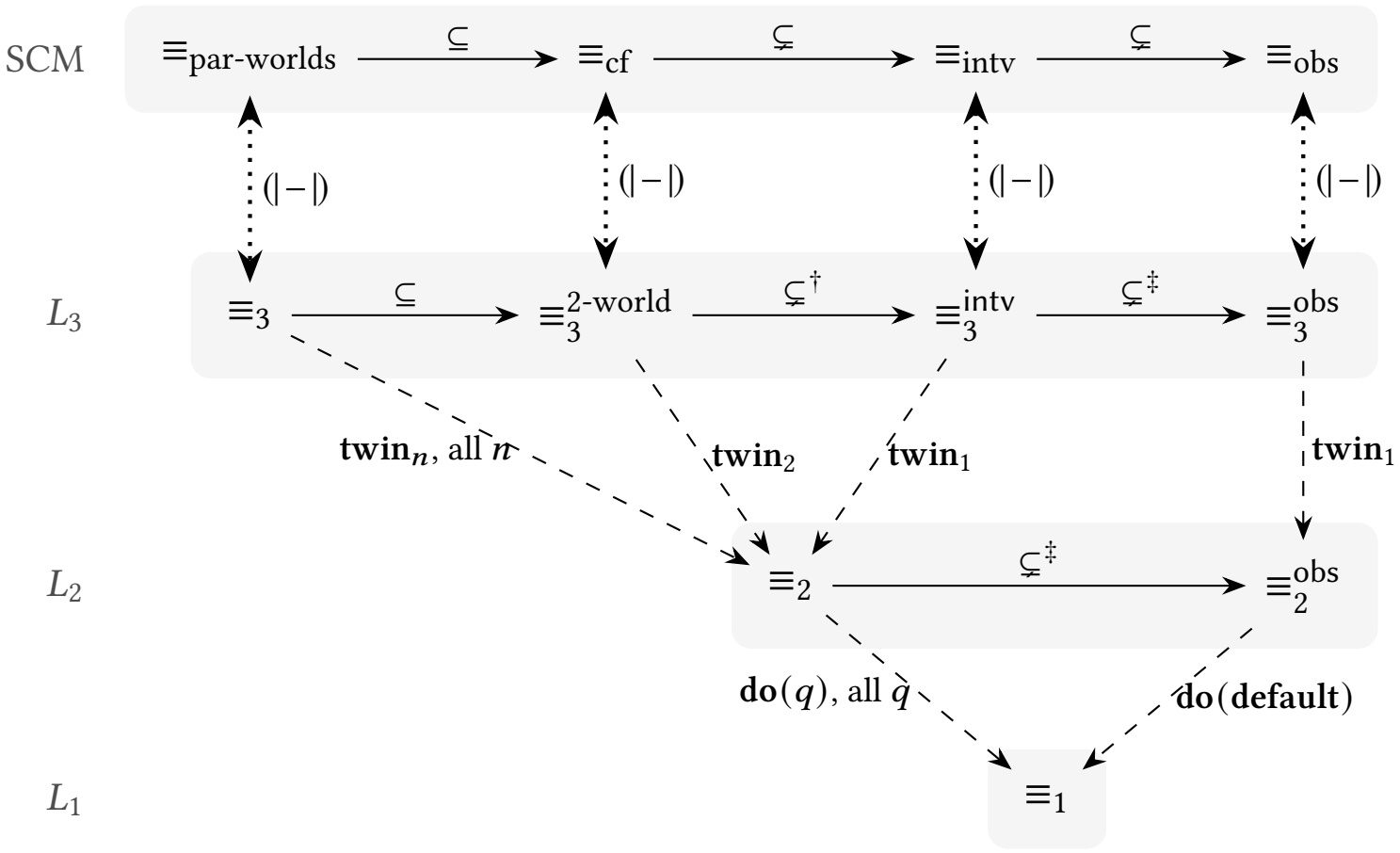
\begin{figure}
  \centering
  \begin{tikzpicture}[
      >=Stealth,
      eq/.style={inner sep=2pt, font=\small},
      incl/.style={->, shorten <=1.5pt, shorten >=1.5pt},
      def/.style={->, dashed, shorten <=1.5pt, shorten >=1.5pt},
      corr/.style={<->, dotted, thick, shorten <=1.5pt, shorten >=1.5pt},
      lab/.style={font=\scriptsize, midway, inner sep=1.5pt},
      layer/.style={rounded corners, fill=gray!8, inner sep=5pt},
      layername/.style={font=\footnotesize\scshape, text=gray!60!black}
    ]
    % ----- SCM layer (Bongers et al.) -----
    \node[eq] (pw)    at (0,1.8)   {$\equiv_{\mathrm{par\text{-}worlds}}$};
    \node[eq] (cfS)   at (2.5,1.8) {$\equiv_{\mathrm{cf}}$};
    \node[eq] (intvS) at (5.1,1.8) {$\equiv_{\mathrm{intv}}$};
    \node[eq] (obsS)  at (7.4,1.8) {$\equiv_{\mathrm{obs}}$};
    % ----- L3 layer -----
    \node[eq] (e3)    at (0,0)   {$\equiv_3$};
    \node[eq] (e2w)   at (2.5,0) {$\equiv_3^{2\text{-}\mathrm{world}}$};
    \node[eq] (eintv) at (5.1,0) {$\equiv_3^{\mathsf{intv}}$};
    \node[eq] (eobs)  at (7.4,0) {$\equiv_3^{\mathsf{obs}}$};
    % ----- L2 layer -----
    \node[eq] (E2)    at (3.8,-1.9) {$\equiv_2$};
    \node[eq] (E2obs) at (7.4,-1.9) {$\equiv_2^{\mathsf{obs}}$};
    % ----- L1 layer -----
    \node[eq] (E1)    at (5.6,-3.4) {$\equiv_1$};
    % ----- within-layer inclusions -----
    \draw[incl] (pw) -- (cfS)     node[lab, above] {$\subseteq$};
    \draw[incl] (cfS) -- (intvS)  node[lab, above] {$\subsetneq$};
    \draw[incl] (intvS) -- (obsS) node[lab, above] {$\subsetneq$};
    \draw[incl] (e3) -- (e2w)
      node[lab, above] {$\subseteq$} node[lab, below] {};
    \draw[incl] (e2w) -- (eintv)  node[lab, above] {$\subsetneq^{\dagger}$};
    \draw[incl] (eintv) -- (eobs) node[lab, above] {$\subsetneq^{\ddagger}$};
    \draw[incl] (E2) -- (E2obs)   node[lab, above] {$\subsetneq^{\ddagger}$};
    % ----- SCM <-> L3 compilation correspondence -----
    \draw[corr] (pw)    -- (e3)    node[lab, right] {$\compileSCM{-}$};
    \draw[corr] (cfS)   -- (e2w)   node[lab, right] {$\compileSCM{-}$};
    \draw[corr] (intvS) -- (eintv) node[lab, right] {$\compileSCM{-}$};
    \draw[corr] (obsS)  -- (eobs)  node[lab, right] {$\compileSCM{-}$};
    % ----- between-layer defining reductions -----
    \draw[def] (e3)    to node[lab, left]  {$\mathbf{twin}_n$, all $n$} (E2);
    \draw[def] (e2w)   to node[lab, right] {$\mathbf{twin}_2$} (E2);
    \draw[def] (eintv) to node[lab, right] {$\mathbf{twin}_1$} (E2);
    \draw[def] (eobs)  to node[lab, right] {$\mathbf{twin}_1$} (E2obs);
    \draw[def] (E2)    to node[lab, left]  {$\mathbf{do}(q)$, all $q$} (E1);
    \draw[def] (E2obs) to node[lab, right] {$\mathbf{do}(\opdefault)$} (E1);
    % ----- layer boxes -----
    \begin{scope}[on background layer]
      \node[layer, fit=(pw)(obsS)]  (box0) {};
      \node[layer, fit=(e3)(eobs)]  (box3) {};
      \node[layer, fit=(E2)(E2obs)] (box2) {};
      \node[layer, fit=(E1)]        (box1) {};
    \end{scope}
    \node[layername, anchor=east, xshift=-1.5mm] at (box0.west |- box0) {SCM};
    \node[layername, anchor=east, xshift=-1.5mm] at (box0.west |- box3) {$\Lthree$};
    \node[layername, anchor=east, xshift=-1.5mm] at (box0.west |- box2) {$\Ltwo$};
    \node[layername, anchor=east, xshift=-1.5mm] at (box0.west |- box1) {$\Lone$};
  \end{tikzpicture}
  \caption{The layered spectrum of equivalences: inclusions within a layer, finest left
  ($\dagger$: \Cref{fig:L3counterexample}; $\ddagger$: \Cref{fig:L2counterexample}). Dashed arrows:
  the defining reductions (\cref{def:equivspectrum}). Dotted arrows: the
  SCM correspondence (\cref{thm:hierarchyBongers}).}
  \label{fig:equivalencediagram}
\end{figure}

Our framework also allows us to define new equivalences, like $\equiv_3^{2\text{-}\mathrm{world}} \eqdef \equiv_3^{\IntClass, \{2\}}$, which is equivalence under 2-world-twinning (as opposed to all twinnings). Clearly, $\equiv_3 \subseteq \equiv_3^{2\text{-}\mathrm{world}} \subsetneq \equiv_3^{\mathsf{intv}}$, where the second inclusion holds because marginalising a 2-world model recovers the 1-world model. We conjecture the first inclusion to be strict; determining whether this is the case is left to future work. We summarise their relationships in \Cref{fig:equivalencediagram}.  

% to saying that for all $q \in Q$, $\Lone$-context $C_1$ and $\Ltwo$-context $C_2$, $$C_1[\opdo(q)\{C_2[t]\}] \equiv_1 C_1[\opdo(q)\{C_2[t']\}]$$ Likewise, $t \equiv_3^{Q, N} t'$ is equivalent to saying that for all $q \in Q$, $n \in N$, $\Lone$-context $C_1$, $\Ltwo$-context $C_2$, and $\Lthree$-context $C_3$, $$C_1[\opdo(q)\{C_2[\twin_n\{C_3[t]\}]\}] \equiv_1 C_1[\opdo(q)\{C_2[\twin_n\{C_3[t']\}]\}].$$ 

% Our framework defines a family of equivalences for each of $\Ltwo$ and $\Lthree$, amongst which the full contextual equivalences $\equiv_2 \eqdef \equiv_2^{\IntClass}$ and $\equiv_3 \eqdef \equiv_3^{\IntClass, \naturals}$, and forgetful equivalences $\equiv_2^{\mathsf{obs}} \eqdef \equiv_2^{\DefaultClass}$, $\equiv_3^{\mathsf{obs}} \eqdef \equiv_3^{\DefaultClass, \{1\}}$ (`observational equivalence' for $\Lthree$ programs), and $\equiv_3^{\mathsf{intv}} \eqdef \equiv_3^{\IntClass, \{1\}}$. Our framework also allows us to define new equivalences, like $\equiv_3^{\mathrm{2-world}} \eqdef \equiv_3^{\IntClass, \{2\}}$, which is equivalence under 2-world-twinning (as opposed to all twinnings). Clearly, $\equiv_3 \subseteq \equiv_3^{\mathrm{2-world}} \subsetneq \equiv_3^{\mathsf{intv}}$, where the second inclusion holds because marginalising a 2-world model recovers the 1-world model. Determining whether the first inclusion is strict is left to future work. We summarise their relationships in \Cref{fig:equivalencediagram}.  

% \begin{proof}
% By induction on contexts; the closure condition on $Q$ is what makes the
% \textbf{let} case go through. % Details in \cref{appendix:equivalences}.
% \end{proof}

% \begin{proposition}[Strictness]\label[prop]{prop:strictness}
% $\equiv_2 \subsetneq \equiv_2^{\mathsf{obs}}$, and
% $\equiv_3^{2\text{-}\mathrm{world}} \subsetneq \equiv_3^{\mathsf{intv}}
% \subsetneq \equiv_3^{\mathsf{obs}}$.
% \end{proposition}
% \begin{proof}
% For the first and the last: the two programs of
% \Cref{fig:L2counterexample} induce the same distribution but differ under
% the intervention $\ell \mapsto \Just{\true}$. For the middle:
% \Cref{fig:L3counterexample} differs from the car model of
% \cref{subsec:rung3} only in making \texttt{battery} endogenous; unary
% twinning ignores the annotations, so the two programs are
% $\equiv_3^{\mathsf{intv}}$-equal, but under $\twin_2$ the counterfactual
% query of \cref{section:intro} distinguishes them: a shared battery gives
% $\tfrac{9}{14} \approx 0.64$, a resampled one $0.90$. 
% % Detailed computations in \cref{appendix:equivalences}.
% \end{proof}

% \noindent Pearl gives two SCMs agreeing at rung 2 yet differing at rung 3
% even without endogenous randomness~\cite{Balke1994}, so strictness is not
% an artefact of our extra generality. 

\subsection{Relation to Structural Causal Models}\label{subsection:relationtoscms}

We now connect the hierarchy to structural causal models (SCMs), the standard objects of causal inference, in two steps: SCMs compile into $\Lthree$, commuting with intervention and twinning. Along this compilation our spectrum recovers the SCM equivalences of Bongers et al.~\cite{Bongers_2021}, as summarised by the top part of \Cref{fig:equivalencediagram}.

The classical formulation of causal inference is done in terms of SCMs, also known as structural equation models. We slightly generalise the standard definition given in \cite{Bongers_2021} by defining SCMs in an arbitrary $\Lone$-model category $\catc$. 
\begin{definition}[Structural Causal Model on $\catc$]
    An SCM is a tuple $\mathcal{M} = \langle \mathbf{U}, \mathbf{V}, \vec{X}, \vec{Y}, \vec{f}, \mathbb{P}_{\vec{X}} \rangle$  where $\mathbf{U}$ and $\mathbf{V}$ are disjoint finite sets of \emph{exogenous} and \emph{endogenous} variables; $\vec{X}, \vec{Y}$ specify the domains $X_u, Y_v \in \Ob(\catc)$ for each variable $u \in \mathbf{U}$, $v \in \mathbf{V}$;  $\mathbb{P}_{\vec{X}} : 1 \to \Prob(\prod_u X_u)$ is a distribution over the exogenous variables; and $\vec{f}$ gives, for each endogenous $v \in \mathbf{V}$, a \emph{structural equation} of the form $v = f_v(U_v, V_v)$, where $U_v \subseteq \mathbf{U}$, $V_v \subseteq \mathbf{V}\setminus\{v\}$ are the parent variables and $f_v : \prod_{u \in U_v} X_u \times \prod_{v' \in V_v} Y_{v'} \to Y_v$ is the function applied to them. We formally represent such equations by tuples $(U_v, V_v, f_v)$. 
    % \begin{itemize}
    %   \item $\mathbf{U}$ is a finite set of exogenous variables, and $\vec{X}$ specifies for each exogenous variable $u \in \mathbf{U}$, its domain space $X_u \in \Ob(\catc)$;
    %   \item $\mathbf{V}$ is a finite set of endogenous variables, disjoint from $\mathbf{U}$, and $\vec{Y}$ specifies for each endogenous variable $v \in \mathbf{V}$, its domain space $Y_v \in \Ob(\catc)$. 
    %   \item An distribution over exogenous variables $\mathbb{P}_{\vec{X}} : 1 \to \Prob(\prod_u X_u)$ is a distribution over the exogenous variables.
    %   \item 
    % \end{itemize}
% \begin{itemize}
%     \item 
%     \item 
%     \item 
%     \item 
% \end{itemize}
% \begin{enumerate}
%     \item $\mathbf{U}$ is a finite set of exogenous variables.
%     \item $\mathbf{V}$ is a finite set of endogenous variables, disjoint from $\mathbf{U}$.
%     \item $\vec{X}$: for each exogenous variable $u \in \mathbf{U}$, its domain space $X_u \in \Ob(\catc)$
%     \item $\vec{Y}$: for each endogenous variable $v \in \mathbf{V}$, its domain space $Y_v \in \Ob(\catc)$. 
%     \item $\vec{f}:$ for each $v \in \mathbf{V}$, a tuple $(U_v \subseteq \mathbf{U}, V_v \subseteq \mathbf{V} \backslash \{v\}, f_v: \prod_{u \in U_v} X_u \times \prod_{v' \in V_v} Y_{v'} \to Y_v)$. Intuitively these correspond to structural equations of the form $v = f_v(U_v, V_v)$.
%     \item $\mathbb{P}_{\vec{X}} : 1 \to \Prob(\prod_u X_u)$: a distribution over the exogenous variables.
% \end{enumerate}
\end{definition}
% Intuitively, a structural causal model over variables $\mathbf{U}, \mathbf{V}$ consists of a probability distribution over the exogenous variables $\mathbf{U}$, and for each endogenous variable $v \in \mathbf{V}$, a `structural equation' of the form
As is often the case, we will consider \emph{acyclic} SCMs: ones where the dependency graph on $\mathbf{U} \cup \mathbf{V}$ induced by the structural equations of $\mathcal{M}$ is acyclic. In such cases, they can be seen as forms of Bayesian networks and induce a unique distribution over the variables (see e.g.~\cite[prop. 6.3]{peters_janzing_schoelkopf_2017_book}), which we write as $\semSCM{\mathcal{M}}$. For instance, the car model (\Cref{fig:carmodel}) is an acyclic SCM given by exogenous variables $\mathbf{U} = \{\textsf{fuel}, \textsf{battery}\}$ and endogenous variables $\mathbf{V} = \{\textsf{fuel\_intv}, \textsf{carStarts}\}$, all with domain $\booleans$; an exogenous distribution $\mathbb{P} = \mathrm{Bernoulli}(0.8) \otimes \mathrm{Bernoulli}(0.9)$; and equations 
\begin{align*}
  & \textsf{fuel\_intv} = \textsf{fuel} \\
  & \textsf{carStarts} = \textsf{fuel\_intv} \ \&\& \ \textsf{battery}
\end{align*}
There are clear similarities with the $\Lthree$ implementation of the car model (\Cref{fig:rung3carmodel}): SCM equations are similar to let-bindings and SCM variables are split into exogenous and endogenous just like $\Lthree$'s let-bindings. Also, similarly to \Cref{fig:rung3carmodel}, we had to introduce an auxiliary endogenous variable \textsf{fuel\_intv}; this is necessary to allow for performing different interventions on different counterfactual copies of the \textsf{fuel} variable. These similarities will motivate our compilation scheme. 

The causal operations can also be defined similarly to the program transformations on $\Ltwo$ and $\Lthree$ (\cref{section:hierarchylanguages}). Formal definitions are in \cref{appendix:scms}.
\begin{itemize}
  \item Intervening on a variable amounts to replacing its corresponding equation. More precisely, a \emph{perfect intervention} $\scmIntervene{I}{\vec{y}}$ on variables $I\subseteq \mathbf{V}$ with values $\vec{y}: 1 \to \prod_{i \in I}Y_i$ replaces the equation $(U_v, V_v, f_v)$ of each $v \in I$ by the constant $(\varnothing, \varnothing, \pi_v \circ \vec{y})$. 
  \item Twinning is implemented by duplicating all the endogenous variables and their equations and keeping the exogenous variables intact. More precisely, the \emph{$n$-world twinning} $\scmTwin{n}$ (the parallel-worlds construction~\cite{JMLR:v9:shpitser08a,shpitser2012counterfactualstested}) replaces $\mathbf{V}$ by $n \times \mathbf{V}$, duplicating each endogenous equation once per world while sharing the exogenous variables $\mathbf{U}$ and $\mathbb{P}_{\vec{X}}$. 
\end{itemize}

We now make the correspondence between SCMs and $\Lthree$ programs formal, by giving a compilation scheme from SCMs to $\Lthree$. We say $\mathcal{M}=\langle \mathbf{U}, \mathbf{V}, \vec{X}, \vec{Y}, \vec{f}, \mathbb{P}_{\vec{X}} \rangle$ is \emph{representable} if each $X_u$ and $Y_v$ is an
$\Lthree$ type, each $f_v$ corresponds to a function symbol, and
$\mathbb{P}_{\vec{X}}$ to a function symbol in $\Functions(1, \prod_u
X_u)$. We can compile each acyclic and representable SCM $\mathcal{M}$ to an $\Lthree$ program $\compileSCM{\mathcal{M}}$, with one intervention label per endogenous variable. 
\[
\begin{array}{l}
    \xletbind{x}{\mathbb{P}_{\vec{X}}}\\
    \mathbf{let} \ \mathbf{exo} \ (x_u = \pi_u(x))_{u \in \mathbf{U}} \ \mathbf{in}\\
    \mathbf{let} \ \mathbf{endo} \ (y_v = \opapplyIntv(\ell_v, f_v(\vec{x}_{U_v}, \vec{y}_{V_v})))_{v \in \mathbf{V}} \ \mathbf{in}\\
    \return{(y_v)_{v \in \mathbf{V}}}
\end{array}
\]
Acyclicity is essential for the compilation to be well-defined: the endogenous let bindings have to be in a chosen topological ordering. Compilation correctness will not depend on this choice. 

We can also compile the causal operations on SCMs. Compiling twinning is straightforward: $\compileSCM{\scmTwin{n}} \eqdef \twin_n$. As for interventions, 
we say an intervention $\scmIntervene{I}{\vec{y}}$ is representable if each $\vec{y}_v$ is representable by a value. For each such intervention, compilation can be naturally defined as $\compileSCM{\scmIntervene{I}{\vec{y}}} \eqdef \opdo(\{\ell_v
\mapsto \Just{\vec{y}_v}\}_{v \in I})$. 

\begin{theorem}[Compilation Correctness]\label{thm:scmcompilationcorrectness}
For every representable acyclic SCM $\mathcal{M}$, twinning index $n \in
\naturals$, and representable intervention $(I \subseteq n \times
\mathbf{V}, \vec{y})$ on the twinned model,
\[
\semSCM{\scmIntervene{I}{\vec{y}}(\scmTwin{n}(\mathcal{M}))}
= \semone{\compileSCM{\scmIntervene{I}{\vec{y}}}\{\compileSCM{\scmTwin{n}}
  \{\compileSCM{\mathcal{M}}\}\}}.
\]
\end{theorem}
\begin{proof}
By unfolding definitions and performing the syntactic transformations on
both sides. %\cref{appendix:scms}.
\end{proof}

Note that $\Lthree$ is a generalisation of SCMs: endogenous
assignments may be stochastic, exogenous variables may carry intervention
labels, and programs choose \emph{how} labels are consumed rather than
fixing $\opapplyIntv$. Characterising the exact $\Lthree$ fragment
corresponding to SCMs is subtle for that last reason, and we leave it to
future work.

Finally, our hierarchy of program equivalences (\cref{subsection:ctxequiv}) closely corresponds to Bongers et al.~\cite{Bongers_2021}'s equivalences of SCMs. Bongers et al.\ define $\mathcal{M}
\equiv_{\mathrm{obs}} \mathcal{M}'$ iff the models share endogenous
variables and induce the same distribution on those endogenous variables; $\equiv_{\mathrm{intv}}$ iff
they are observationally equivalent under all interventions; and
$\equiv_{\mathrm{cf}}$ iff they are interventionally equivalent under
two-world twinning. Completing their pattern upwards, say $\mathcal{M}
\equiv_{\mathrm{par\text{-}worlds}} \mathcal{M}'$ iff they are
interventionally equivalent under $n$-world twinning for all $n$. These
four equivalences form the top layer of \Cref{fig:equivalencediagram}, and
the compilation carries each to its program-level counterpart:

\begin{theorem}[SCM Correspondence]\label{thm:hierarchyBongers}
Let $\mathcal{M}, \mathcal{M}'$ be representable acyclic SCMs over an
$\Lone$-model $\catc$. The dotted correspondences of
\Cref{fig:equivalencediagram} hold:
\[
\mathcal{M} \equiv_{x} \mathcal{M}' \iff
\compileSCM{\mathcal{M}} \equiv_{3}^{x} \compileSCM{\mathcal{M}'}
\qquad \text{for } x \in \{\mathrm{obs},\ \mathrm{intv},\
2\text{-}\mathrm{world},\ \mathrm{par\text{-}worlds}\},
\]
reading $\equiv_{\mathrm{cf}}$ for $2$-world and $\equiv_3$ for
par-worlds on the respective sides. The forward directions hold
unconditionally; the converses when $\catc$ is concrete.% satisfies
% \cref{L1modelproperty1}.
\end{theorem}
\begin{proof}
Follows from \cref{thm:scmcompilationcorrectness} and
concreteness of $\catc$ \cref{L1modelproperty1}, using the fact that $\scmTwin{1}(\mathcal{M})$ and
$\mathcal{M}$ agree up to renaming. % Details in \cref{appendix:scms}.
\end{proof}

\section{Denotational Semantics}
\label{section:densem}
% In defining contextual equivalences of the interventional and counterfactual languages, one may wonder whether there could be a corresponding denotational picture. The answer is positive, and this section develops it by building on top of $\Lone$'s denotational semantics. 

This section presents the denotational picture corresponding to the contextual equivalences of $\Ltwo$ and $\Lthree$: the denotational semantics we present is fully abstract with respect to $\equiv_2$ and $\equiv_3$ (\cref{thm:L2adequacyfullabs,thm:L3adequacyfullabs}). %The full picture is summarised in \Cref{fig:semanticsglance}. 
Throughout, we let $\catc$ be an $\Lone$-model (\cref{subsubsection:l1densem}): $\Set$, $\Sbs$, or $\Qbs$. Later in \cref{section:higherorder} we show that by assuming that $\catc$ is additionally cartesian closed, the abstractions we develop in this section naturally give an expressive, higher-order causal probabilistic programming language.

\subsection{Interventional Semantics Using a Graded Reader Effect}
\label{subsection:interventionalDenSemConstruction}
\subsubsection{Overview}\label{subsubsection:L2demsemoverview}
Firstly, intervention labels are a \emph{reader effect}, as the following example illustrates. Consider giving semantics to the rung 2 car model $\ttypingtwo{\cdot}{\ell: \Maybe{\booleans}}{\mathsf{carModel}_2}{\booleans}$ (\Cref{fig:rung2carmodel}) in the discrete $\Lone$-model $\catc=\Set$. By definition of $\equiv_2$, we know that the semantics of $\mathsf{carModel}_2$ should be completely determined by its behaviour in $\Lone$ under all closing interventions, here under all interventions $\Maybe{\booleans}$ on \texttt{fuel}. Naturally, we define $\sem{\mathsf{carModel}_2} : \Maybe{\booleans} \to \Prob(\booleans)$:
\[
\Nothing \mapsto \mathrm{Bernoulli}(0.8 \times 0.9), \qquad
\Just{\true} \mapsto \mathrm{Bernoulli}(0.9), \qquad
\Just{\false} \mapsto \delta_{\false},
\]
its three behaviours under no intervention, forced full tank, and forced
empty tank at $\ell$. Performing an intervention, say $\Just{\true}$, is just function application: $\sem{\mathsf{carModel}_2}(\Just{\true}) = \sem{\opdo(\ell \mapsto \Just{\true})\{\mathsf{carModel}_2\}}$.

Generally speaking, in specifying an arbitrary $\Ltwo$ term $\ttypingtwo{\Gamma}{\Delta}{t}{A}$, we are specifying its behaviour under all closing substitutions for labels in $\Delta$. Equivalently, we are specifying its behaviour under all \emph{environments} $\delta \in \sem{\Delta \downarrow}$ (where $\downarrow$ applies element-wise on $\Delta$) \cite{levy1999explicitsubstitution,curien1991environments}:
\[
\sem{t} : \sem{\Gamma} \times \sem{\Delta \downarrow} \to \Prob(\sem{A})
\]
Under this formulation, a label $\ell$ is exactly a reader effect, reading from the $\ell$th entry in the environment $\delta$; and intervening on a label $\ell: \tau$ is simply partially applying $\sem{t}$ to some value $v : 1 \to \sem{\tau\downarrow}$ at the $\ell$th entry of $\delta$. 
% $\Ltwo$ adds intervention labels $\ell$ to $\Lone$, and two $\Ltwo$ terms are $\Ltwo$-equivalent exactly when their $\Lone$ semantics agree under every closing substitution of values for those labels. Knowing that closing substitutions closely correspond to environments \cite{levy1999explicitsubstitution,curien1991environments}, it is natural to think of $\Ltwo$ labels as instead \emph{reading} from an environment of intervention values, and $\opdo$ interventions as providing a particular environment. 

\looseness=-1 Secondly, the reader effect is tracked by \emph{grading}. In the type system, the labels are tracked linearly in a context $\Delta$ that composes by concatenation as terms are sequenced -- the \texttt{let} rule (\Cref{fig:L2typing}) splits $\Delta,\Delta'$ across its premises. This is exactly the discipline of \emph{grading}, the standard treatment of resource tracking in effect systems~\cite{kammar2012algebraic,katsumata2014_graded_strong_monad,katsumata2022flexible,mycroft2015effect}. Semantically, this means that a term $\ttypingtwo{\Gamma}{\Delta}{t}{A}$ should therefore be interpreted as a $\Delta$-\emph{graded} morphism, so that a let binding $\letbind{x}{e}{t}$ is interpreted as $\sem{\letbind{x}{e}{t}}: \sem{\Gamma} \times (\sem{\Delta\downarrow} \times \sem{\Delta'\downarrow}) \to \Prob(\sem{B})$, the \emph{graded} composition of $\sem{e}: \sem{\Gamma} \times \sem{\Delta \downarrow} \to \Prob(\sem{A})$ and $\sem{t}: \sem{\Gamma} \times \sem{A} \times \sem{\Delta'\downarrow} \to \Prob(\sem{B})$ which splits the intervention context $\sem{\Delta \downarrow} \times \sem{\Delta'\downarrow}$ in two, %$\sem{(\Delta, \Delta') \downarrow}$
runs $\sem{e}$ using the first, then runs $\sem{t}$ on the second.

We now construct the formal setting in two steps: first the grade category $\gradecat{\catc}$, then we build our semantic domain as a $\gradecat{\catc}$-\emph{graded} category $\IntvConstrName(\catc)$. 

\subsubsection{Intervention Types as a Monoidal Category} The graded discipline involves defining a symmetric monoidal category $(\gradecat{\catc}, \otimes, 1)$, which should be thought of as the resource tracking monoid along with coercion maps $\Delta' \to \Delta$ between grades. The objects of $\gradecat{\catc}$ are the semantic equivalent of intervention types, namely pairs $(A, v)$ of an object $A \in \catc$ and a point $v: 1 \to A$. For each such $(A,v)$, we define $\Pi(A, v) = A$ as its underlying $\catc$-object, and $\opdefault_{(A, v)} = v$. The unit grade $(1, !_1)$ denotes the absence of intervention labels; and two grades are concatenated through the monoidal product $(A, v) \otimes (B, u) \eqdef (A \times B, \langle v, u\rangle)$. This way each syntactic intervention type has an interpretation as $\gradecat{\catc}$-object:
\[
\sem{\tau} \eqdef (\sem{\tau\downarrow},\ \sem{\opdefault(\tau)}),
\qquad
\sem{\Delta} \eqdef \textstyle\bigotimes_i \sem{\tau_i}
\ \text{ for } \Delta = [\ell_i : \tau_i]_i,
\]
so that $\Pi(\sem{\tau}) = \sem{\tau \downarrow}$ and $\opdefault_{\sem{\tau}} = \sem{\opdefault(\tau)}$. Finally, for regrading morphisms $\gradecat{\catc}(\Delta,\Delta')$, we allow all default-preserving stochastic maps $\Pi(\Delta) \to \Prob(\Pi(\Delta'))$, making $\Pi: \gradecat{\catc} \to \Kl{\Prob}$ a functor. In particular, we allow permutations of the intervention context $\Delta$ for interpreting the context permutation rules in \Cref{fig:L2typing}. The reason for the generality is made clear later in \cref{section:higherorder}, where we use regradings as a notion of subeffecting (see e.g.~\cite{orchard2020unifying}), to restrict certain general intervention types to more specific ones. 

% , known as \emph{regrading maps}, that transforms $\Delta$-graded computations to $\Delta'$-graded computations. We define $\gradecat$ to track intervention types: elements of $\gradecat$ are types-with-defaults $(A, v)$, where $A \in \catc$ and $v: 1 \to A$. The unit $(1, !_1)$ denotes the absence of intervention labels; and two intervention types are concatenated through the monoidal product $(A, v) \otimes (B, u) \eqdef (A \times B, \langle v, u\rangle)$. This way we can interpret syntactic intervention types as $\gradecat$ elements:
% \[
% \sem{\tau} \eqdef (\sem{\tau\downarrow},\ \sem{\opdefault(\tau)}),
% \qquad
% \sem{\Delta} \eqdef \textstyle\bigotimes_i \sem{\tau_i}
% \ \text{ for } \Delta = [\ell_i : \tau_i]_i,
% \]
% and we write $\Pi\sem{\Delta}$ for the underlying carrier
% $\prod_i \sem{\tau_i\downarrow}$ and $\opdefault_{\sem{\Delta}} : 1 \to
% \Pi\sem{\Delta}$ for the tuple of defaults. Finally, regradings $\Delta \to \Delta'$ are defined as default-preserving stochastic map $\Pi(\Delta) \to \Prob(\Pi(\Delta'))$. The only regradings this section needs are the permutations of the label context. In the literature, regrading maps are often used for subeffecting (see e.g.~\cite{orchard2020unifying} the grading category is a preorder); we see in \cref{section:higherorder} that the general stochastic maps will be used to convert between intervention types (\cref{remark:regradingconvertintvtypes}). 

\subsubsection{A Graded Category of Intervenable Computations} We now construct a $\gradecat{\catc}$-graded category $\IntvConstrName(\catc)$, which, informally, should be thought of as a category, except each morphism tracks the intervention labels it uses in a \emph{grade} $\Delta \in \gradecat{\catc}$. Formally, a \emph{$\gradecat{\catc}$-graded category} $\catd$ is a collection of objects and a collection of $\Delta$-graded morphisms $\catd_\Delta(X, Y)$ for each $X, Y \in \catd$ and $\Delta \in \gradecat{\catc}$ (agreeing with an ordinary category at the unit grade $1$), together with a composition that \emph{multiplies} grades,
\[
\circ : \catd_{\Delta'}(Y, Z) \times \catd_{\Delta}(X, Y)
\to \catd_{\Delta \otimes \Delta'}(X, Z),
\]
a unit $\id \in \catd_1(X, X)$ to the composition, and, for every regrading $\sigma : \Delta' \to \Delta$, an action
$\sigma^* : \catd_{\Delta}(X, Y) \to \catd_{\Delta'}(X, Y)$. This data is subject to coherence laws (associativity and unitality up to the structure of $\gradecat{\catc}$, naturality of regrading). Our graded computations can also be composed in parallel by means of a tensor operation which is multiplicative in the grades
\[ \otimes : \catd_{\Delta}(X,Y) \times \catd_{\Delta'}(X',Y') \to \catd_{\Delta \otimes \Delta'}(X \otimes X', Y \otimes Y') \]
making $\catd$ a \emph{locally graded symmetric monoidal category} (definition deferred to \cref{appendix:graded}). Our construction is the following, reminiscent of the $\mathbf{ImP}$ construction of \cite{liell2025compositional}. 

\begin{definition}[The graded interventional construction]
\label[def]{def:InC}
The $\gradecat{\catc}$-graded category $\IntvConstrName(\catc)$ of
intervenable probabilistic computations has the objects of
$\catc$, and $\Delta$-graded morphisms
\[
\IntvConstrName(\catc)_{\Delta}(X, Y) \eqdef
\catc\bigl(X \times \Pi(\Delta),\ \Prob(Y)\bigr)
\]
i.e. probabilistic computation in $\catc$ reading from an environment $\Delta$ of interventions. At the empty grade (i.e. with no intervention labels) $\IntvConstrName(\catc)_1$ is the Kleisli category of $\Prob$. Composition runs each computation on its own segment of the intervention environment: for $f \in
\IntvConstrName(\catc)_{\Delta}(X, Y)$ and $g \in
\IntvConstrName(\catc)_{\Delta'}(Y, Z)$, the composite, graded by the
concatenation $\Delta \otimes \Delta'$, is
\[
g \circ f \ \eqdef\
X \times \Pi(\Delta) \times \Pi(\Delta')
\xrightarrow{\ f \times \Pi(\Delta')\ } Y \times \Pi(\Delta')
\xrightarrow{\ g\ } Z
\qquad \text{(composition in $\Kl{\Prob}$)}.
\]
A regrading $\alpha \in \gradecat{\catc}(\Delta', \Delta)$ acts by
precomposition, $\alpha^*(f) \eqdef f \circ (X \times \Pi(\alpha))$ in
$\Kl{\Prob}$; and there is a monoidal product, likewise graded by
concatenation (\cref{appendix:graded}).
\end{definition}

\subsubsection{Denotational Semantics of $\Ltwo$} A term $\ttypingtwo{\Gamma}{\Delta}{t}{A}$ denotes a graded morphism
\[
\sem{t} \in \IntvConstrName(\catc)_{\sem{\Delta}}(\sem{\Gamma}, \sem{A}),
\quad \text{i.e.}\quad
\sem{t} : \sem{\Gamma} \times \Pi\sem{\Delta} \to \Prob\sem{A},
\]
defined by induction in \Cref{fig:L2densem}. We display the clauses in
monadic metalanguage \cite{moggi1991monadicmetalanguage} for the commutative monad $\Prob$ and thread the intervention environment through explicitly (see \cref{appendix:graded} for a definition using the data of the graded category). Each clause denotes a composite of Kleisli maps, sequencing is Kleisli composition, and the simultaneous use of independent sub-computations is licensed by commutativity~\cite{kock72}. %Since $\catc$ need not be cartesian closed, the metalanguage is notation for morphisms, not internal lambda terms. 
As \cref{subsubsection:L2demsemoverview} predicted, the interpretation of $\ell: \tau$ is reading from the intervention environment; the \texttt{let} clause is the graded composition of \cref{def:InC}; and the exchange clause is a permutation regrading. 

\begin{figure}
    \centering
    \small
    \begin{align*}
        \sem{x}(\gamma, ()) &\eqdef \eta(\gamma(x))\\
        \sem{\ell}(\gamma, \delta) &\eqdef \eta(\delta)
          && (\ell : \tau,\ \delta \in \Pi\sem{\tau})\\
        \sem{\Gamma \mid \Delta \vdash e}(\gamma, \vec{\delta}) &\eqdef
          \sem{\Gamma \mid \sigma(\Delta) \vdash e}(\gamma, \sigma\cdot\vec{\delta})
          && (\sigma \text{ a permutation})\\
        \sem{\return{e}}(\gamma, \vec{\delta}) &\eqdef \sem{e}(\gamma, \vec{\delta})\\
        \sem{\letbind{x}{e}{t}}(\gamma, (\vec{\delta}, \vec{\delta}\,')) &\eqdef
          v \leftarrow \sem{e}(\gamma, \vec{\delta});\
          \sem{t}((\gamma, v), \vec{\delta}\,')
    \end{align*}
    \caption{Denotational semantics of $\Ltwo$ (selected rules). In the
    permutation clause, $\sigma\cdot\vec{\delta}$ reindexes the tuple so each
    label reads its own value. Point-free form:
    \Cref{fig:L2densemPointfree}.}
    \label{fig:L2densem}
\end{figure}

% \begin{remark}
% A judgement may have several typing derivations, differing in where the
% permutation rule is applied; all of them denote the same morphism, since
% permutation regradings are concrete product isomorphisms and compose
% strictly. \todo{Fact-check: state and prove coherence of derivations in
% the appendix, or confirm it is folklore-safe to assert.}
% \end{remark}

% \begin{example}
% The rung-2 car model of \Cref{fig:rung2carmodel}
% denotes the kernel $\sem{\mathsf{carModel}_2} : \Maybe{\sem{\booleans}}
% \to \Prob(\sem{\booleans})$ given by
% \[
% \Nothing \mapsto \mathrm{Bernoulli}(0.8 \times 0.9), \qquad
% \Just{\true} \mapsto \mathrm{Bernoulli}(0.9), \qquad
% \Just{\false} \mapsto \delta_{\false},
% \]
% its three behaviours under no intervention, forced full tank, and forced
% empty tank -- the three closing interventions supplied by the
% do-transformation below.
% \end{example}

\subsubsection{Semantic Do and Full Abstraction} A closing intervention
$q = \{\ell_i \mapsto u_i\}_{i \in I} \in \Intervention(\Delta)$ denotes
the point $\sem{q} \eqdef \langle s_i \rangle_i : 1 \to \Pi\sem{\Delta}$
with $s_i = \sem{u_i}$ for $i \in I$ and $s_i = \opdefault_{\sem{\tau_i}}$
otherwise. The semantic do-transformation is application to this point:
\[
\opdo(\sem{q}, \sem{t}) \ \eqdef\
\sem{\Gamma} \cong \sem{\Gamma} \times 1
\xrightarrow{\id \times \sem{q}} \sem{\Gamma} \times \Pi\sem{\Delta}
\xrightarrow{\sem{t}} \Prob\sem{A}.
\]

\begin{proposition}[Semantic correctness of do]
    \label[prop]{prop:docorrectness}
    For any $\ttypingtwo{\Gamma}{\Delta}{t}{A}$ and
    $q \in \Intervention(\Delta)$,
    \[
        \sem{\opdo(q)\{t\}} = \opdo(\sem{q}, \sem{t}).
    \]
\end{proposition}
% \begin{proof}
%     By induction. \todo{fact check.}
% \end{proof}

\begin{theorem}[$\Ltwo$ Full Abstraction]
    \label{thm:L2adequacyfullabs}
    For any $\ttypingtwo{\Gamma}{\Delta}{t, t'}{A}$, $\sem{t} = \sem{t'}
    \implies t \equiv_2 t'$. The converse holds when $\catc$ is concrete. % satisfies
    % \cref{L1modelproperty2}.
\end{theorem}
% Note that similarly to \cite{MILNER19771}, our full abstraction result is relative to a contextual equivalence $\equiv_2$ defined on top of a denotational semantics (\cref{subsection:ctxequiv}). 

% \begin{remark}[From graded category to graded monad]
% \label[remark]{remark:InCpackaging}
% The construction of \cref{def:InC} is not a spectator: in
% \cref{section:higherorder}, the graded monad interpreting $\LHO$'s
% computation types is precisely $\IntvConstrName(-)$ internalised by
% cartesian closure (and widened from $\Prob$ to $\Meas$ to internalise
% conditioning) -- the grading is unchanged, it merely moves from the
% meta-level hom to the type level.
% \end{remark}

\subsection{Counterfactual Semantics Using World-Indexed Vectors}
\label{subsection:counterfactualConstrDenSem}
\subsubsection{Overview} \label{subsubsection:L3densemoverview} 
Consider giving semantics for the car model in $\Lthree$, $\ttypingthree{\cdot}{\cdot}{\cdot}{\ell: \Maybe{\booleans}}{\mathsf{carModel}_3}{\booleans}$ (\Cref{fig:rung3carmodel}) in the discrete model $\catc = \Set$. Under $\equiv_3$, its semantics is fully characterised by the behaviour of its $n$-world twinnings, for every $n$. Our semantics takes this as a definition: We define $\sem{\mathsf{carModel}_3}$ to be the family of its twinned semantics: $\sem{\mathsf{carModel}_3} \in \prod_{n \in \naturals}(\Maybe{\booleans}^n \to \Prob(\booleans^n))$. Both the endogenous label and the return value become $n$-ary vectors, and the index type $n \eqdef \{0...n-1\}$ of such vectors becomes the \emph{world index} type. For instance, at $n = 2$, we can write using the monadic metalanguage \cite{moggi1991monadicmetalanguage} of $\Prob$:
\[
\begin{aligned}
\sem{\mathsf{carModel}_3}_2(v^{(0)}, v^{(1)}) ={}&
f \leftarrow \mathrm{Bernoulli}(0.8);\
b \leftarrow \mathrm{Bernoulli}(0.9);\\
&\eta\bigl(\opapplyIntv(v^{(0)}, f) \wedge b,\
\opapplyIntv(v^{(1)}, f) \wedge b\bigr),
\end{aligned}
\]
where there is one shared tank and battery feeding both worlds' outcomes. Then, for $k=0, 1$, the corresponding value of $\mathsf{carStarts}_k$ at the $k$th world is simply the $k$th component of the resulting vector. 
For general $n$ we will have $\sem{\mathsf{carModel}_3}_n = \sem{\twin_n(\mathsf{carModel}_3)}$, so semantically, $n$-world twinning will simply correspond to taking the $n$th component. 

Generalising this intuition to arbitrary terms $\ttypingthree{\Gammaexo}{\Gammaendo}{\Deltaexo}{\Deltaendo}{t}{A}$, we define its semantics to be a world-count-indexed family $$\sem{t}_n: \sem{\Gammaexo} \times \sem{\Gammaendo}^n \times \sem{\Deltaexo \downarrow} \times \sem{\Deltaendo\downarrow}^n \to \Prob(\sem{A}^n)$$ where endogenous variables and labels become world-indexed vectors. Thus, we interpret $\Lthree$ programs as world-count-polymorphic computations, reminiscent of nominal techniques \cite{gabbay2002nominalsets} or System-F-style polymorphism \cite{Girard1972InterpretationFE,reynolds74_system_f}. Furthermore, we enforce that the family of computations is equivariant under bijective world re-indexing ($\alpha$-renaming of worlds). In this section, we formally develop the semantics in the functor category $[\Bij, \catc]$ over the original $\Lone$-model $\catc$. 

% In particular, $\sem{\mathsf{carModel}}_2$ 

% Our semantics takes this as a definition: an $\Lthree$ program denotes the family of its twinned semantics (the third row of \Cref{fig:semanticsglance}) and twinning is projection at a world count. This section makes this precise. %We additionally enforce that the family be stable under bijective renamings of worlds, in the style of nominal semantics \todo{cite Gabbay and Pitts}. 

\subsubsection{The World-Indexed Setting}
\label{subsubsection:worldindexedsetting}
Let $\Bij$ be the category whose objects are natural numbers (world
counts) and whose morphisms are bijections $n \to n$. Because $\Bij$ has
no morphisms between distinct world counts, it records only the relabelling of worlds, never their addition or removal. The semantic domain of $\Lthree$ is the functor category $\catp \eqdef [\Bij, \catc]$: a world-indexed family with renaming action. This is reminiscent of presheaf models of polymorphism and names -- an $\Lthree$ program is \emph{world-polymorphic}, in the way a System-F program is
type-polymorphic \cite{reynolds74_system_f,Girard1972InterpretationFE} and a nominal computation is equivariant \cite{gabbay2002nominalsets, pitts2013nominalsets}. $\catp$ inherits all the structure needed to interpret rung 1:
\begin{lemma}\label[lemma]{lemma:PL3isL1model}
    $\catp$ is an $\Lone$-model, with all structure lifted pointwise. In particular, we have a lifted probability monad $\Prob(X)(n) \eqdef \Prob(X(n))$. However, $\catp$ is not concrete. (See \cref{appendix:worldindexed}.)
\end{lemma}
% \begin{proof}
    
% \end{proof}
\noindent In particular, \cref{def:InC} instantiates over $\catp$,
with the grade category rebuilt over $\catp$ (all objects-with-defaults, \cref{subsubsection:catintvtypes}). All types that we are considering are world-independent, so each $\sem{A}$ is the constant functor at its $\Ltwo$ interpretation, and expressions, which cannot mention the exo/endo distinction, denote world-independent graded morphisms in $\IntvConstrName(\catp)$: $(\semthree{e})_n = \semtwo{e}$. % \todo{What is meant by L3-types?}

\subsubsection{The World-Index Object and Endogenous Values as World-Indexed Vectors} In the functor category $\catp$, we can introduce an \emph{object of world indices} $W \in \catp$, defined as $W(n) \eqdef \ul{n} =  \coprod_{i \in n} 1$: for each world count $n$, $W(n)$ is exactly the corresponding world-index type. Endogenous data of type $X$ can now be modelled as world-dependent vectors $X^W$. Formally, we have a functor $\Endo : \catp \to \catp$ defined by exponentiation $\Endo(X) \eqdef W \to X$. Note that while function spaces need not generally exist in $\catp$, the particular function space $W \to X$ does exist and is given explicitly by $(W \to X)(n) = X(n)^n$ (see \cref{appendix:worldindexed}). In other words, under $n$-world twinning, an endogenous value of type $X$ is interpreted as a vector of $X$-values of length $n$. 

% It is modelled by the functor
% \[
% \Endo : \catp \to \catp, \qquad \Endo(X)(n) = (X(n))^n = W \to X,
% \]
% the world-indexed vector type: under $n$-world twinning an endogenous
% value of type $X$ is one value of type $X$ per world. 

$\Endo$ comes with the world-polymorphic copy map $\vpure : X \to \Endo(X)$ (an exogenous value, shared by all worlds) and preserves finite products, $\zip : \Endo(X) \times \Endo(Y)
\cong \Endo(X \times Y) : \unzip$ -- the interface of applicative
functors \cite{mcbride2008applicative}. % it is in fact a strong (reader). % which \cref{section:higherorder} exploits. 
It also lifts to intervention types by $\liftedEndo(A, v) \eqdef (\Endo(A), \vpure_A \circ v)$: an endogenous label is one label per world, defaulting to do-nothing everywhere. 

%($\liftedEndo$ acts componentwise on intervention contexts,
% $\liftedEndo[\tau_i]_i \eqdef [\liftedEndo(\tau_i)]_i$; it reappears in
% $\LHO$'s intervention-type grammar and in
% \cref{thm:L3LHOsemanticpreservation}, and its interaction with the graded
% structure is in \cref{appendix:worldindexed}.)

\subsubsection{Aside: Exogenous versus Endogenous, Semantically}
\label{section:interaction-with-rung-1}
The interactions between $\Endo$ and $\Prob$ give a clear semantic picture of the difference between exogenous and endogenous let bindings. There is a natural transformation $\opdistribute_X: \Endo(\Prob(X)) \to \Prob(\Endo(X))$ whose component at $n$ independently samples each of the $n$ input
distributions, well-defined because $\Prob$ is commutative. It is a
\emph{weak} distributive law in the sense of Garner \cite{Garner_2019}, where $\Endo$ is taken as a strong monad:
the following diagram does \emph{not} commute. The bottom path samples once and shares the result across worlds; it corresponds to an exogenous binding subsequently used endogenously. The top path samples once per world, corresponding to the behaviour of an endogenous binding. % Every clause of the $\Lthree$ semantics below is an instance of choosing a path through this diagram.

% \[\begin{tikzcd}
% 	{\Endo(\Prob(X))} & {\Prob(\Endo(X))} \\
% 	{\Prob(X)}
% 	\arrow["{\opdistribute_X}", from=1-1, to=1-2]
% 	\arrow["{\vpure_{\Prob(X)}}", from=2-1, to=1-1]
% 	\arrow["{\Prob(\vpure_X)}"', from=2-1, to=1-2]
% \end{tikzcd}\]

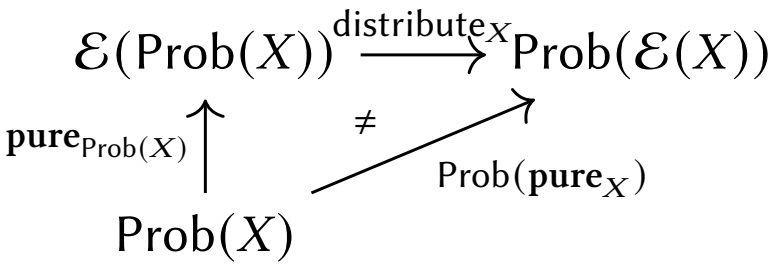
\[\begin{tikzcd}
	{\Endo(\Prob(X))} & {\Prob(\Endo(X))} \\
	{\Prob(X)}
	\arrow["{\opdistribute_X}", from=1-1, to=1-2]
	\arrow["{\vpure_{\Prob(X)}}", from=2-1, to=1-1]
	\arrow[""{name=0, anchor=center, inner sep=0}, "{\Prob(\vpure_X)}"', from=2-1, to=1-2]
	\arrow["\neq"{description}, draw=none, from=1-1, to=0]
\end{tikzcd}\]

\begin{remark}[Intervening without twinning]
    \label[remark]{remark:interventionsOnP}
    $\IntvConstrName(\catp)$ comes with its own meta-level
    $\opdo$, by the same construction as over $\catc$; but a closing
    intervention at this level is a global point $1 \to
    \Pi(\Delta)$, hence invariant under all world permutations -- for an
    endogenous label this forces the same intervention in every
    world. This is why per-world interventions can only be performed after passing down to $\Ltwo$.
    % require the
    % monomorphisation of \cref{prop:monomorphisation}, which is exactly
    % what \cref{section:higherorder} packages as a monad.
\end{remark}

\subsubsection{Denotational Semantics of $\Lthree$}
The interventional layer is carried along by the graded construction
$\IntvConstrName(\catp)$ already used for expressions
(\cref{subsubsection:worldindexedsetting}), with grades now including the
endogenous liftings $\liftedEndo\sem{\tau}$. A term
$\ttypingthree{\Gammaexo}{\Gammaendo}{\Deltaexo}{\Deltaendo}{t}{A}$
denotes a graded morphism of $\IntvConstrName(\catp)$,
\[
\sem{t} \in \IntvConstrName(\catp)_{\sem{\Deltaexo} \otimes
\liftedEndo(\sem{\Deltaendo})}\bigl(\sem{\Gammaexo} \times
\Endo(\sem{\Gammaendo}),\ \Endo(\sem{A})\bigr):
\]
grades and environments split into a shared exogenous zone and an
$\Endo$-wrapped endogenous zone, matching the two-zone judgement.
Unfolding at world count $n$ (all $\Lthree$ types being constant
presheaves), the component is
\[
\sem{t}_n \in \catc\left(\semtwo{\Gammaexo} \times \semtwo{\Gammaendo}^n
\times \Pi\semtwo{\Deltaexo} \times (\Pi\semtwo{\Deltaendo})^n,\
\Prob(\semtwo{A}^n)\right),
\]
which is precisely the $\Ltwo$ semantics of the $n$-world twinning of $t$, and naturality in $\Bij$ is world-polymorphism. The componentwise definitions are in \Cref{fig:L3densem}, where in the endogenous-let definition, we display the input vector of
pairs as its unzipped equivalent $(\vec{\delta},
\vec{\delta}')$. %\todo{are the two primes correct?} nope
Exogenous bindings run once and are shared; endogenous bindings and $\returnSymb$ run once per world, independently, on that world's endogenous environment and labels.
The componentwise definitions assemble into graded morphisms of
$\IntvConstrName(\catp)$: see \Cref{fig:L3densemPointfree} in \cref{appendix:worldindexed}.

\begin{figure}
    \centering
    \small
    \begin{align*}
        \sem{\return{e}}_n(\gamma, \vec{\gamma}, \vec{\delta}) &\eqdef
          \vec{v} \leftarrow \textstyle \prod_{i < n}
            \semtwo{e}((\gamma, \vec{\gamma}_i), \vec{\delta}_i);\
          \eta(\vec{v})\\
        \sem{\xletbind{x}{e}{t}}_n(\gamma, \vec{\gamma},
          (\delta, \delta'), \vec{\delta}) &\eqdef
          v \leftarrow \semtwo{e}(\gamma, \delta);\
          \sem{t}_n((\gamma, v), \vec{\gamma}, \delta', \vec{\delta})\\
        \sem{\nletbind{x}{e}{t}}_n(\gamma, \vec{\gamma}, \delta,
          (\vec{\delta}, \vec{\delta}\,')) &\eqdef
          \vec{v} \leftarrow \textstyle\prod_{i < n}
            \semtwo{e}((\gamma, \vec{\gamma}_i), \vec{\delta}_i);\
          \sem{t}_n(\gamma, (\vec{\gamma}, \vec{v}), \delta, \vec{\delta}\,')
    \end{align*}
    \caption{Componentwise denotational semantics of $\Lthree$ at world
    count $n$ (selected rules); $\gamma, \delta$ are the exogenous
    environment and labels, $\vec{\gamma}, \vec{\delta}$ their endogenous
    $n$-vector counterparts, $\prod_{i<n}$ the independent product
    of kernels. Point-free form: \Cref{fig:L3densemPointfree}.}
    \label{fig:L3densem}
\end{figure}

% \begin{example}
% The twinned car model of \Cref{fig:rung3carmodel}
% denotes, at $n = 2$,
% \[
% \begin{aligned}
% \sem{\mathsf{carModel}_3}_2(v^{(0)}, v^{(1)}) ={}&
% f \leftarrow \mathrm{Bernoulli}(0.8);\
% b \leftarrow \mathrm{Bernoulli}(0.9);\\
% &\eta\bigl(\opapplyIntv(v^{(0)}, f) \wedge b,\
% \opapplyIntv(v^{(1)}, f) \wedge b\bigr),
% \end{aligned}
% \]
% one shared tank and battery feeding both worlds' outcomes,
% e.g.\ applying $(\Nothing, \Just{\true})$ and conditioning the first
% component to be $\false$ recovers the $\tfrac{9}{14}$ of
% \cref{section:intro}.
% \end{example} 

\subsubsection{Semantic Twinning and Full Abstraction}
Twinning projects the family at a world count, as expected:
$\twin_n(\sem{t}) \eqdef \sem{t}_n$. We can now show our denotation corresponds to $\Lthree$. 

\begin{proposition}[Twinned Semantics Correctness]
    \label[prop]{prop:twinningcorrectness}
    For any $n \in \naturals$ and any term
    $\ttypingthree{\Gammaexo}{\Gammaendo}{\Deltaexo}{\Deltaendo}{t}{A}$,
    $\twin_{n} (\sem{t}) \eqdef \sem{t}_n = \sem{\twin_n\{t\}}$.
\end{proposition}
% \begin{proof}
% By induction over terms $t$. \todo{fact check}
% \end{proof}

\begin{theorem}[$\Lthree$ Full Abstraction]
    \label{thm:L3adequacyfullabs}
    For any terms
    $\ttypingthree{\Gammaexo}{\Gammaendo}{\Deltaexo}{\Deltaendo}{t, t'}{A}$,
    $\semthree{t} = \semthree{t'} \implies t \equiv_3 t'$,
    and the converse holds if $\catc$ is concrete. % satisfies \cref{L1modelproperty2}.
\end{theorem}

\section{Higher Order Causal Probabilistic Programming}\label{section:higherorder}
The first order languages $\Lone$-$\Lthree$ cleanly enable causal modelling up to rung 3, but have two major shortcomings as programming languages. Firstly, model-writing and inference happen in different languages and cannot be composed or interleaved. Secondly, we have worked only with the simplest case of straightline first order programs, and a restricted class of interventions called \emph{perfect interventions} in the literature. In practice we would like a more expressive, higher-order modelling language and support for a richer class of interventional queries, which, formulated as program transformations, would involve replacing entire subterms of a program \cite{witty2019synthesis}. It is unclear how to generalise complicated program transformations to a more expressive modelling language. 

\looseness=-1 In contrast to program transformations, the denotational approach of the previous section generalises well. This section shows how to obtain an expressive higher order language $\LHO$ by \emph{internalizing} the semantic abstractions we developed -- world-indexing, the applicative functor $\Endo$ -- in a suitable functional programming language. In our implementation \cite{ARTIFACT_wang_2026_23207221} we do this in Haskell, while for the sake of this analysis we build $\LHO$ from scratch, with a direct translation to the semantics in $\catp$ in mind. In $\LHO$, twinning and $\opdo$-interventions are internalised as simple functions, and elaborate interventions are enabled essentially for free using higher-order intervention types (\cref{subsection:higherorderintv}). Finally, we show $\Lthree$ compiles into $\LHO$ in a semantic-preserving way (\cref{thm:L3LHOsemanticpreservation}). 

Throughout, we interpret $\LHO$ in the world-indexed category $\catp = [\Bij, \catc]$, where $\catc$ is a cartesian closed $\Lone$-model -- so $\Set$ for the discrete case, $\Qbs$ for the continuous case. As $\Bij$ is a groupoid, $\catp$ is itself cartesian closed with function spaces given pointwise by $(A \to B)(n) \eqdef A(n) \to B(n)$. 

\subsection{$\LHO$: A Higher Order Causal Probabilistic Programming Language} \label{subsection:LHO}

\begin{figure}\centering
{\footnotesize$\displaystyle\begin{array}{@{}l@{\;}r@{\;}l@{}}
\text{Types} & A,B &::= 1 \mid \reals \mid A\times B \mid A+B \mid A\to B
\mid P(A) \mid \sIntvMonad{\Delta}{A} \mid W \mid \sTwinned_n(A)\\
\text{Intv. types} & \tau &::= 1 \mid \tau\times\tau' \mid \Maybe{A}
\mid \sliftedEndo(\tau) \mid A\to\sIntvMonad{\Delta}{A}\\
\text{Grades} & \Delta &::= \cdot \mid \Delta,\tau\\
\text{Terms} & e &::= x \mid c \mid (e,e') \mid \pi_j(e) \mid \lambda x.e \mid e\,e'
\mid \inl(e)\mid\inr(e)\\
& &\quad \mid \mathbf{case} \ e \ \mathbf{of} \ \{\inl(x) \mapsto e'; \inr(x) \mapsto e''\}\\
& &\quad \mid \returnParam{\sTwinned_n}{e}\mid \doletexprParam{\sTwinned_n}{x}{e}{e'}\mid \coerce{\sTwinned_n}{\sigma}{e}\\
& &\quad \mid \returnParam{\sIntvMonadSymb}{e}\mid \doletexprParam{\sIntvMonadSymb}{x}{e}{e'}\mid \coerce{\sIntvMonadSymb}{\rho}{e}\\
\text{Values} & v & ::= c \mid \lambda x. e \mid \inl(v) \mid \inr(v) \mid (v, v')\\
\text{Regrading for $\sIntvMonadSymb$} & \rho &\in \mathsf{Morphisms}(\gradecat{\catp})\\
\text{Regrading for $\sTwinned$} & \sigma &\in \mathsf{Morphisms}(\Bij) 
\end{array}$}
\caption{Syntax of $\LHO$.}\label{fig:LHOsyntax}
\end{figure}
\begin{figure}\centering
{\footnotesize
\[
\begin{array}{@{}c@{\qquad}c@{}}
    \begin{prooftree}
        \hypo{\typingHO{\Gamma}{e}{A}}
        \infer1{\typingHO{\Gamma}{\returnParam{\sTwinned_n}{e}}{\sTwinned_n(A)}}
    \end{prooftree}
    & \begin{prooftree}
        \hypo{\typingHO{\Gamma}{e}{A}}
        \infer1{\typingHO{\Gamma}{\returnParam{\sIntvMonadSymb}{e}}{\sIntvMonad{[]}{A}}}
    \end{prooftree}
    \\[2.6ex]
    \begin{prooftree}
        \hypo{\typingHO{\Gamma}{e}{\sTwinned_n(A)}}
        \hypo{\typingHO{\Gamma, x: A}{e'}{\sTwinned_n(B)}}
        \infer2{\typingHO{\Gamma}{\doletexprParam{\sTwinned_n}{x}{e}{e'}}{\sTwinned_n(B)}}
    \end{prooftree}
    & \begin{prooftree}
        \hypo{\typingHO{\Gamma}{e}{\sIntvMonad{\Delta}{A}}}
        \hypo{\typingHO{\Gamma, x: A}{e'}{\sIntvMonad{\Delta'}{B}}}
        \infer2{\typingHO{\Gamma}{\doletexprParam{\sIntvMonadSymb}{x}{e}{e'}}{\sIntvMonad{\Delta, \Delta'}{B}}}
    \end{prooftree}
    \\[2.6ex]
    \begin{prooftree}
        \hypo{\typingHO{\Gamma}{e}{\sTwinned_n(A)}}
        \hypo{\sigma \in \Bij(n, n)}
        \infer2{\typingHO{\Gamma}{\coerce{\sTwinned_n}{\sigma}{e}}{\sTwinned_n(A)}}
    \end{prooftree}
    & \begin{prooftree}
        \hypo{\typingHO{\Gamma}{e}{\sIntvMonad{\Delta}{A}}}
        \hypo{\rho \in \gradecat{\catp}(\sem{\Delta'},\sem{\Delta})}
        \infer2{\typingHO{\Gamma}{\coerce{\sIntvMonadSymb}{\rho}{e}}{\sIntvMonad{\Delta'}{A}}}
    \end{prooftree}
\end{array}
\]
}
\caption{Typing rules of $\LHO$ (selected).}
\label{fig:LHOtyping}
\end{figure}

\begin{figure}
  \centering
  {\footnotesize
  \begin{tabular}{@{}llll@{}}
    \toprule
    Rung & Constant & Type & Explanation \\
    \midrule
    1
    & $f \in \Functions((A_i)_i, A)$ & $\prod_i A_i \to \sIntvMonad{[]}{A}$ & Function Symbols\\
    % & $d \in \Distributions(A_1 \dots A_k, A)$ & $\prod_i A_i \to P(A)$\\
    & $\opsample_A$ & $P(A) \to \sIntvMonad{[]}{A}$ & Sampling \\
    & $\opscore$ & $\reals \to \sIntvMonad{[]}{1}$ & Soft Conditioning\\
    & $\opcondition$ & $\booleans \to \sIntvMonad{[]}{1}$ & Hard Conditioning\\
    \midrule
    2
    & $\opdefault_\tau$ & $\tau{\downarrow}$ & Default Intervention\\
    & $\intvLabel_\tau$ & $\sIntvMonad{[\tau]}{\tau{\downarrow}}$ & New Intervention Label\\
    & $\opdo_i$ & $(\tau_i{\downarrow}) \to \sIntvMonad{\Delta, \tau_i, \Delta'}{A} \to \sIntvMonad{\Delta, \Delta'}{A}$ & Intervene on $i$th label\\
    % & $\coerce{\sIntvMonadSymb}{\rho}{-}$ & $\sIntvMonad{\Delta}{A} \to \sIntvMonad{\Delta'}{A}$, \ $\rho \in \gradecat(\sem{\Delta'}, \sem{\Delta})$\\
    \midrule
    3
    & $w^n_k$ \ ($k \in [0..n{-}1]$) & $\sTwinned_n(W)$ & Index of $k$th world \\
    & $(=_W)$ & $W \times W \to \booleans$ & Equality on Worlds\\
    & $\vpure$ & $X \to \sEndo(X)$ & Lift exo.~value to endo.~value \\
    & $\vapp$ & $\sEndo(A \to B) \to \sEndo(A) \to \sEndo(B)$ & Apply function world-wise \\
    % & $\zip$; $\unzip$ & $\sEndo(A) \times \sEndo(B) \cong \sEndo(A \times B)$ \ (also for $\sTwinned_n$)\\
    & $\perWorld$ & $\sEndo(\sIntvMonad{\Delta}{X}) \to \sIntvMonad{\sliftedEndo(\Delta)}{\sEndo(X)}$ & Run once per world; dupl.~ labels \\
    & $\opnewEndo_X$ & $X^n \to \sTwinned_n(\sEndo(X))$ & Create $\sEndo$ vector from tuple \\
    \bottomrule
  \end{tabular}}
  \caption{Typed constants of $\LHO$, by rung}
  \label{fig:causalprelude}
\end{figure}

\subsubsection{Syntax and Type System} The syntax and typing rules of $\LHO$ are given in \Cref{fig:LHOsyntax,fig:LHOtyping}. The core of $\LHO$ is a standard simply typed $\lambda$-calculus (STLC) extended with coproducts, a real number type $\reals$, and a space of distributions $P(A)$, interpreted using the $\Prob$ monad. Each type $A$ is interpreted as an object $\sem{A} \in \catp$, and each term $\typingHO{\Gamma}{e}{A}$ as a morphism $\sem{e}: \sem{\Gamma} \to \sem{A}$. As is standard, booleans and Maybe types are encoded using coproducts $\booleans \eqdef 1 + 1, \Maybe{A} \eqdef A + 1$. 

We extend the STLC core with four ingredients: for rung 2, intervention types $\tau$ (as in $\Ltwo$, \cref{subsubsection:LHOextIntvTypes}) and a graded monad $\sIntvMonad{\Delta}{X}$ of intervenable computations (the internal version of the $\IntvConstrName(\catp)$ construction, \cref{subsubsection:LHOextIntvMonad}). For rung 3, we introduce an abstract world-index type $W$ (\cref{subsubsection:LHOextWorld}). The internal version of the $\Endo$ functor is simply given by the function type $\sEndo(X) \eqdef (W \to X)$. The final ingredient, which is required when executing interventional and counterfactual queries, is a construction which allows us to instantiate the semantics at a specific world count $n$ and enumerate the world indices $0,\ldots,(n-1)$. We express this using a constructor $\sTwinned_n$, indexed by natural numbers, and constants $w_0^n, \ldots, w_{n-1}^n : \sTwinned_n(W)$. We think of a computation $\sTwinned_n(X)$ as one that is \emph{world-monomorphic}, i.e. explicitly instantiated at world-count $n$ (\cref{subsubsection:LHOextTwinned}). The typed interface of the extensions is summarised in \Cref{fig:causalprelude}. 

\subsubsection{The World-Index Type and Endogenous Values} \label{subsubsection:LHOextWorld} Using the abstract type $W$ of worlds, we define the endogenous value type as the world-indexed vector type $\sEndo(X) \eqdef W \to X$. For any term of world-type $w : W$ and endogenous value $x : \sEndo(X)$, projecting at world $w$ simply corresponds to application $x \ w: X$. Following \cref{section:densem} and the tradition of functional array programming \cite{gibbons2016naperian}, we use $\sEndo(X)$ as an applicative \cite{mcbride2008applicative}, with the following interface:
\begin{itemize}
    \item $\vpure: X \to \sEndo(X)$, defined as $\lambda x. \lambda w. x$, i.e.~copying the same value $x$ to each world;
    \item $\vapp: \sEndo(X \to Y) \to \sEndo(X) \to \sEndo(Y)$, defined as applying the $X\to Y$ functions independently for each world in $\sEndo$: $f \vapp x = \lambda w. f(w)(x(w))$. 
\end{itemize}

\subsubsection{An Indexed Monad $\sTwinned_n(X)$ for Twinning/Monomorphisation} \label{subsubsection:LHOextTwinned} As we have already seen in \cref{section:densem}, a program in $\catp$ is by construction polymorphic over the world count. However, as per \cref{remark:interventionsOnP}, we need to fix a world-count before being able to carry out meaningful per-world interventions. In $\LHO$ we do so by working in a monad $\sTwinned_n(X)$ which fixes the world count to be $n$. The defining property of $\sTwinned_n$ is that the world-index type $W$ behaves in it like the finite type $\ul{n}$. In other words, a computation $\sTwinned_n(X)$ is a world-monomorphic computation with a world count fixed to $n$. Concretely, for each world count $n$, $\sTwinned_n$ comes with a family of maps $w_k^n: \sTwinned_n(W)$, which for each $k \in n$ gives access to the $k$th world index, that the programmer can subsequently use to index into endogenous values. Finally, the world indices can be bijectively reindexed using $\coerce{\sTwinned_n}{\sigma}{-}$, for each  $\sigma \in \Bij(n, n)$. 

Semantically, $\sTwinned$ is interpreted by the reader monad $\Twinned_n(X) \eqdef (\ulyo(n) \to X)$, where $\ulyo(n)(m) \eqdef \underline{\Bij(n,m)} = \coprod_{\Bij(n, m)}1$ is the $\catc$-valued analogue of a representable presheaf on $\Bij$ (more below). In fact, $\Twinned$ is  an \emph{indexed monad} in the sense of \cite{fujii20192categoricalstudygradedindexed}: in addition to each $\Twinned_n$ being a monad, the assignment $n \mapsto \Twinned_n$ is functorial in $n \in \Bij$. This functorial action allows us to interpret the reindexing operation $\coerce{\sTwinned_n}{\sigma}{-}$. The $\Twinned_n$ monad has the property that $\catp(X, \Twinned_n(Y)) \cong \catc(X(n), Y(n))$: for any $\catp$-morphism $f: X \to Y$, lifting it into a Kleisli map of $\Twinned_n$ using the monad unit $\eta^{\Twinned_n}_Y \circ f: X \to \Twinned_n(Y)$ is equivalent to the \cref{section:densem} definition of twinning, i.e. monomorphising by taking the $n$th component, $f_n \in \catc(X(n), Y(n))$. The proof of the property, given in \Cref{appendix:worldindexed}, is an enriched Yoneda-style argument. Finally, we may now interpret each $w_k^n$ as the image of the $k$th injection map $\inj_k \in \catc(1, \ul{n}) = \catc(1(n), W(n))$ under the isomorphism $\catc(1(n), W(n)) \cong \catp(1, \Twinned_n(W))$.

\begin{remark}[Connection to enrichment]
The internalisation of finite sets $A \mapsto \underline A$ gives $\Bij$ the structure of a $\catc$-enriched category $\ulBij$. When $\catc$ is concrete, $\ul{(-)}$ becomes full and faithful and $\ulBij$ gives a $\catc$-enrichment of $\Bij$. See \Cref{appendix:worldindexed} for more detail.
\end{remark}

\subsubsection{Intervention Types} \label{subsubsection:LHOextIntvTypes} As in $\Ltwo$
(\cref{subsec:rung2}), an intervention type $\tau$ carries an underlying
type $\tau{\downarrow}$ and a do-nothing default
$\opdefault(\tau) \in \Values(\tau\downarrow)$, and denotes an object
$\sem{\tau} \in \gradecat{\catp}$. There are two additions, both discussed at length in \cref{subsection:higherorderintv}: 
\begin{itemize}
    \item Endogenous intervention types $\sliftedEndo(\tau)$, which correspond to one $\tau$-typed intervention label per world. We define $\sliftedEndo(\tau)\downarrow = \sEndo(\tau\downarrow)$ and
    $\opdefault({\sliftedEndo(\tau)}) = \lambda w.\ \opdefault(\tau)$, matching
    $\sem{\sliftedEndo(\tau)} = \liftedEndo\sem{\tau}$.
    \item Higher-order intervention types $A \to \sIntvMonad{\Delta}{A}$,
    with default $\lambda x.\coerce{\sIntvMonadSymb}{!_\Delta}{\returnParam{\sIntvMonadSymb}{x}}$, where $!_\Delta: \Delta \to []$ weakens the grade.
\end{itemize}
We make the choice to present the grade as a \emph{syntactic list} of intervention types, interpreted semantically using $\otimes$. Given a syntactic grade $\Delta = [\tau_i]_i$, we define its endogenous lifting as $\sliftedEndo(\Delta) \eqdef [\sliftedEndo(\tau_i)]_i$. This choice is subtle for semantic reasons: $\sem{\sliftedEndo(\Delta)}$ and $\liftedEndo(\sem{\Delta})$ are now only isomorphic and not equal. We do not go into further detail. 

\subsubsection{A Graded Monad $\sIntvMonad{\Delta}{X}$ for Intervenable Computations} \label{subsubsection:LHOextIntvMonad} 
Finally we reformulate the graded intervenable computations in \cref{section:densem} as a graded monad $\sIntvMonad{\Delta}{X}$. A term of type $\sIntvMonad{\Delta}{X}$ is an unnormalised probabilistic computation of type $X$ that is additionally intervenable on the intervention labels in the grade $\Delta$. Semantically we interpret $\sIntvMonadSymb$ with $\IntvMonadSymb : \gradecat{\catp}^{\op} \times \catp \to \catp$:
\[
  \IntvMonad{\Delta}{X} \eqdef \Pi(\Delta) \to \Meas(X),
\]
where $\Pi(\Delta)$ is the space of intervention environments for the labels
in $\Delta$ (\cref{section:densem}). We note $\IntvMonad{1}{X} \cong \Meas(X)$: no intervention means the computation is purely probabilistic. We shall thus use the alias $M(X)$ to denote $\sIntvMonad{[]}{X}$. $\IntvMonadSymb$ is the internalised version of the graded-category $\IntvConstrName(\catp)$: modulo replacing $\Prob$ with $\Meas$, we can derive it essentially from the definition of $\IntvConstrName$, so that an $\IntvConstrName$ morphism corresponds to a graded Kleisli morphism of $\IntvMonadSymb$. Note that the internalisation was only possible because $\catp$ now has function spaces.
\[
\IntvConstrName(\catp)_{\Delta}(X, Y) = \catp(X \times \Pi(\Delta), \Prob(Y)) \cong \catp(X, \Pi(\Delta) \to \Prob(Y))
\]

$\IntvMonadSymb$ is a graded strong monad; its unit and %(grade-multiplying)
bind interpret the $\mathbf{return}_{\sIntvMonadSymb}$ and $\mathbf{let}_{\sIntvMonadSymb}$ rules of
\Cref{fig:LHOtyping}, while reindexing along
$\rho \in \gradecat{\catp}(\sem{\Delta'},\sem{\Delta})$ interprets the coercion
$\coerce{\sIntvMonadSymb}{\rho}{-}$:
\[
  \eta_A \eqdef \lambda a.\ \lambda *.\ \eta^{\Meas}_A(a),
  \qquad
  a \bind f \eqdef \lambda (\delta,\delta').\
    a(\delta) \bind^{\Meas} \lambda v.\ f(v)(\delta').
\]
% \paragraph{Rung-1 core.} $\opsample_A$, $\opscore$,
% $\opcondition$ and the function symbols $f \in \Functions((A_i)_i, A)$ denote
% exactly their \cref{section:densem} counterparts.

Next, the rung 2 operations.
The $\catp$ morphism for creating an intervention label is defined as $\intvLabel_{\tau} \eqdef \lambda u.\ \eta^{\Meas}_{\Pi\sem{\tau}}(u)$; it is the exact same as the interpretation of labels $\ell$ in \cref{section:densem}. However, remarkably, $\opdo$ can now be internalised into a morphism in $\catp$ (hence an $\LHO$ function) of type $\Pi(\tau) \to \IntvMonad{\Delta \otimes \tau \otimes \Delta'}{X} \to \IntvMonad{\Delta \otimes \Delta'}{X}$, defined by $\opdo \eqdef \lambda a.\ \lambda t.\ \lambda(\delta,\delta').\ t(\delta, a, \delta')$; at the type level, an intervention consumes an intervention label; at the term level, it simply performs a partial application. This contrasts with \cref{section:densem}, where $\opdo$ was a map defined outside of the semantic domain $\catp$. 

% Consequently, compared to the first order languages, $\LHO$ can actually reason about composition of $\opdo$ interventions. 

% Remarkably, the graded monad formulation lets us we internalise $\opdo$-interventions as an $\LHO$ function. 

% Two constants manipulate the grade, and they are dual: $\intvLabel_\tau$
% \emph{introduces} a label, $\opdo$ \emph{discharges} one. A label is a
% placeholder that returns whatever intervention value the environment supplies
% for it, $\intvLabel_{\tau} \eqdef \lambda u.\ \eta^{\Meas}_{\Pi\sem{\tau}}(u)$,
% introducing the single label $[\tau]$; and $\opdo$ is ordinary partial
% application --- so intervention values may depend on the ambient context ---
% $\opdo \eqdef \lambda a.\ \lambda t.\ \lambda(\delta,\delta').\
%   t(\delta, a, \delta')$, consuming that label from the grade.

Finally, the rung 3 operations. The weak distributive law of \cref{section:interaction-with-rung-1}
can be lifted as $\perWorld$, distributing $\Endo$ over $\IntvMonadSymb$: it runs
a computation once per world, duplicating its label into one copy per world (hence the grade $\sliftedEndo(\Delta)$). Semantically $\perWorld_X: \Endo(\IntvMonad{\Delta}{X}) \to \IntvMonad{\liftedEndo(\Delta)}{\Endo(X)}$ is defined as $\perWorld_X \eqdef \lambda f.\ \lambda i.\ \opdistribute_X\bigl(f \vapp i\bigr)$; it can be readily used to interpret the corresponding $\LHO$ function modulo the subtlety discussed in \cref{subsubsection:LHOextIntvTypes}.

\subsubsection{The Car Example, Revisited} 

\Cref{fig:carmodelLHOimpl}
implements the endogenous-battery car model of
\Cref{fig:L3counterexample} and its counterfactual query. The model has type $\mathsf{model}: \sIntvMonad{[\sEndo(\Maybe{\booleans})]}{\sEndo(\booleans)}$. Desugaring the constructors $\sIntvMonad{}{-}$ and $\sEndo$, its type simplifies to $(W \to \Maybe{\booleans}) \to \Meas (W \to \booleans)$. Its semantics in $\catp$ is thus a polymorphic function $\prod_n (\Maybe{\booleans})^n \to \Meas (\booleans^n)$.

The code returns an endogenous boolean value, \texttt{carStarts}, with an endogenous maybe-valued intervention label on \texttt{fuel}. Lines 4 to 8 set up the fuel value: line 4 samples the fuel exogenously; line 6 creates the intervention label for what \cref{subsection:higherorderintv} will call a \emph{lifted perfect intervention}, i.e. an endogenous perfect intervention; and line 8 applies the intervention element-wise on the endogenous lifting of \texttt{fuel}. Line 10 samples battery endogenously: $\opsample(\dbernoulli \ 0.9)$ gives an unnormalised distribution $\sIntvMonad{[]}{\booleans}$, which $\vpure$ lifts into a world-indexed vector of distributions $\sEndo(\sIntvMonad{[]}{\booleans})$, then $\perWorld$ samples each of these distributions in turn, independently. On the right we have the inference code: the type $\sTwinned_2(-)$ says that we are doing a 2-world twinning. Lines 4-5 obtain the world indices, and then lines 7 to 14 do an intervention on the counterfactual \texttt{fuel}, condition the factual \texttt{carStarts} to be false, and return the counterfactual \texttt{carStarts}.

% The model code
% mirrors $\Lthree$ with prelude combinators: exogenous sampling is plain
% $\opsample$, the endogenous battery is sampled once per world with
% $\perWorld$, and the fuel label is a lifted-perfect (per-world) one,
% consumed by the corresponding $\opapplyIntv$ idiom of
% \Cref{fig:intvkinds}. The
% query fixes two worlds by working under $\sTwinned_2$ -- world $0$
% factual, world $1$ counterfactual -- names them with $w^2_0, w^2_1$,
% intervenes $\opdo_0(\opdefault, \Just{\true})$ (do nothing factually,
% force fuel counterfactually), conditions the factual outcome to be
% $\false$, and returns the counterfactual outcome.
% \todo{rewrite this part.}

\begin{figure}
    \centering
\begin{minipage}[t]{0.49\textwidth}
\begin{codelisting}{haskell}{true}
model : $\sIntvMonad{[\sEndo(\Maybe{\booleans})]}{\sEndo(\booleans)}$
model = let$_{\sIntvMonadSymb}$
    -- Fuel: exogenous sample
    fuel <- sample (bernoulli 0.8)
    -- Label for (endogenous) perfect interventions
    fuel_label <- intvLabel$_{\sEndo(\Maybe{\booleans})}$
    -- inlined: $\commentcolor{\opapplyIntv_{\text{lifted perfect}}}$
    fuel_intv = $\lambda$w. case fuel_label w of {Nothing -> fuel, Just(fuel') -> fuel'}
    -- Endogenous Battery: independently sample once per world
    battery <- perWorld (pure (
                sample (bernoulli 0.9)))
    -- Car Starts
    carStarts = (&&) <$\$ $> fuel_intv <*> battery
    return carStarts
\end{codelisting}
    \subcaption{Car Model with endogenous battery in $\LHO$}
    \label{fig:carmodelcodeLHO}
\end{minipage}\hfill
\begin{minipage}[t]{0.49\textwidth}
\begin{codelisting}{haskell}{true}
inference : $\sTwinned_2(M(\booleans))$
inference = let$_{\sTwinned_2}$
    -- Obtain world indices
    w0 <- $w_0^2$
    w1 <- $w_1^2$
    -- Intervene and Condition the model
    intv <- newEndo (default, Just(True))
    return (let$_{\sIntvMonadSymb}$
        vs <- $\opdo_0$ (intv) model
        -- Condition factual carStarts
        condition (vs w0 == False)
        -- Return counterfactual carStarts
        return (vs w1)
    )
\end{codelisting}
    \subcaption{Inference code}
    \label{fig:inferenceLHOcarmodel}
\end{minipage}
    \caption{The Car Model and Causal Query in $\LHO$. We use Haskell-style aliases \texttt{let x = e in ...} for \texttt{let x <- return e in ...} and \texttt{f <\$> e} for \texttt{pure f <*> e}.}
    \label{fig:carmodelLHOimpl}
\end{figure}

\subsection{Semantic-Preserving Compilation from $\Lthree$}
The fact that the $\Lthree$ car example translates to $\LHO$ is not a coincidence: there is a semantic-preserving compilation $\LthreeHOcompile{-}$ from $\Lthree$ to $\LHO$. On types and intervention types it is the identity. An $\Lthree$ expression $\etypingthree{\Gammaexo, [x_i: A_i]_i}{\Deltaendo}{e}{A}$ naturally compiles to an $\LHO$ term $\typingHO{\Gammaexo, [x_i: A_i]_i}{\LthreeHOcompile{e}}{\sIntvMonad{\Deltaendo}{A}}$ by reading off the denotational semantics. Finally, on terms the compilation is given by an auxiliary $\LthreeHOcompile{-}'$ (\Cref{fig:auxcompilation}), where for any $\etypingthree{\Gammaexo, [x_i: A_i]_i}{\Deltaendo}{e}{A}$, we define the lift $\overline{(\!|e|\!)}$ to ensure the endogenous variables $[x_i:A_i]_i$ get endogenous types.
$$\typingHO{\Gammaexo, [x_i: \sEndo(A_i)]_i}{\overline{\LthreeHOcompile{e}} = \vpure (\lambda x_1, ... x_n. \LthreeHOcompile{e}) \vapp x_1 ... \vapp x_n}{\sEndo(\sIntvMonad{\Deltaendo}{A})}$$
Then, $\LthreeHOcompile{t} \eqdef \coerce{\sIntvMonadSymb}{\rho}{\LthreeHOcompile{t}'}$, where $\rho$ reorders the resulting context (where labels are in the order they appear in the program) to separate the exogenous labels from the endogenous ones.
\begin{figure}
    \small
\begin{align*}
    \LthreeHOcompile{\xletbind{x}{e}{t}}' &= \doletexpr{x}{\LthreeHOcompile{e}}{\LthreeHOcompile{t}'}\\[-0.5ex]
    \LthreeHOcompile{\nletbind{x}{e}{t}}' &= \doletexpr{x}{\perWorld(\overline{\LthreeHOcompile{e}})}{\LthreeHOcompile{t}'} \\[-0.5ex]
    \LthreeHOcompile{\return{e}}' &= \doletexpr{x}{\perWorld(\overline{\LthreeHOcompile{e}})}{\return{x}}
\end{align*}
\caption{Auxiliary compilation procedure from $\Lthree$ to $\LHO$}
\label{fig:auxcompilation}
\end{figure}

% which does not distinguish exogenous from endogenous dependencies, to
% one that does, by applicative lifting over $\Endo$: if $e$ depends on
% exogenous variables $\Gammaexo$ and endogenous variables $[x_i : A_i]_i$,
% its lift abstracts over the endogenous ones and reapplies them
% world-wise,
% \[
% \begin{prooftree}
%     \hypo{\etypingthree{\Gammaexo, [x_i: A_i]_i}{\Deltaendo}{e}{A}}
%     \infer1{\typingHO{\Gammaexo, [x_i: A_i]_i}{\LthreeHOcompile{e}}{\sIntvMonad{\Deltaendo}{A}}}
%     \infer1{\typingHO{\Gammaexo, [x_i: \Endo(A_i)]_i}{\overline{\LthreeHOcompile{e}} = \vpure (\lambda x_1, ... x_n. \LthreeHOcompile{e}) \vapp x_1 ... \vapp x_n}{\Endo(\sIntvMonad{\Deltaendo}{A})}}
% \end{prooftree}
% \]
% so as to ensure the endogenous variables $[x_i: A_i]_i$ are lifted to endogenous type. % , while the exogenous ones in $\Gammaexo$ are shared. %, which, together with $\perWorld$, is the syntactic counterpart of the semantic lifting $\liftEndo$ of \cref{appendix:worldindexed}.

\begin{theorem}[Semantic Preservation]
    \label{thm:L3LHOsemanticpreservation}
    For any $\ttypingthree{\Gammaexo}{[x_i: A_i]_i}{\Deltaexo}{\Deltaendo}{t}{A}$, $\semthree{t}$ and $\semho{\LthreeHOcompile{t}}$     
    coincide up to isomorphisms $\sem{\sliftedEndo(\Deltaendo)} \cong \liftedEndo(\sem{\Deltaendo})$ and $\sem{[x_i: \sEndo(A_i)]_i} \cong \Endo(\sem{[x_i: A_i]_i})$, and the submonad inclusion $\Prob \hookrightarrow \Meas$.
\end{theorem}

\noindent Note that this theorem is a denotational preservation result. We do not define a contextual equivalence for $\LHO$, and so make no claim relating $\equiv_3$ to indistinguishability under all $\LHO$ contexts.
\subsection{Higher Order Interventions} \label{subsection:higherorderintv}
\looseness=-1 Recall from \cref{subsec:rung2} that a label carries an underlying type $\tau\downarrow$ and a static do-nothing \emph{default}, and that \emph{how} a label is consumed is left to the programmer. In $\LHO$ the same pattern, applied to the new higher-order and endogenous intervention types, encodes a wide range of intervention idioms from the causal literature essentially for free. \Cref{fig:intvkinds} lists them, each as a triple of intervention type, default, and consumer.
The \emph{single-world} kinds (top table) require no world structure:
perfect interventions are those of $\Lthree$ \cite{pearl2009causality};
stochastic~\cite{didelez2006_stoch_mech_intv, munoz2012_stochastic_intv,
dawid2002_stoch_intv, jacobs2019causal}, additive
shift, dependent~\cite{haneuse2013_dependent_intv,
Young2014-mx_dependent_intv} and mechanism~\cite{didelez2006_stoch_mech_intv,pearl2009causality} interventions
replace a value by, respectively, a distribution, a shifted value, a
function of itself, and a new structural equation. % \todo{fact check citations and cite more sources of these interventions.}
The \emph{world-dependent} kinds (bottom table) act on endogenous values
$\Endo(X)$ and come in two flavours. \emph{Lifted} interventions
$\sliftedEndo(\tau)$ run a single-world intervention independently in each
world. \emph{Cross-world}
interventions have no single-world analogue: they use the world indices
$W$ to let one world's intervention refer to \emph{other} worlds. The
\emph{mediation-analysis} intervention $\sliftedEndo(\Maybe{W})$
\cite{pearl2014interpretation} replaces a value with the value it takes at another world (see the \hyperref[paragraph:mediation-analysis]{case study} below). Finally \emph{cross-world \& dependent} interventions $\sEndo(X) \to \sIntvMonad{\Delta}{\sEndo(X)}$ replace the whole
world-vector by a possibly stochastic, conditioned, and intervenable function of it. %this generality is exploited by works like \cite{levis2024stochasticinterventionssensitivityanalysis}. 

\begin{figure}
\textbf{Single World Interventions}
    \[
\renewcommand{\arraystretch}{1.35}
\footnotesize
\begin{array}{l@{\ \ }l@{\ \ }l@{\ \ }l}
\textbf{kind} & \tau\!\downarrow & \opdefault(\tau) & L: \tau \downarrow, x: X \vdash \opapplyIntv(L, x) = \textcolor{orange}{?} : \textcolor{blue}{?} \\
\hline
\text{perfect} & \Maybe{X} & \Nothing & \textcolor{orange}{\mathbf{case}\ L\ \{\Nothing\!\mapsto\! x;\ \Just{v}\!\mapsto\! v\}} : \textcolor{blue}{X}\\
\text{stochastic} & \Maybe{P(X)} & \Nothing & \textcolor{orange}{\opsample (\opapplyIntv_{\mathrm{perfect}}(L, \mathbf{dirac}(x)))} : \textcolor{blue}{\sIntvMonad{[]}{X}}\\
\text{shift (additive)} & \Maybe{\reals} & \Nothing
& \textcolor{orange}{\mathbf{case}\ L\ \{\Nothing\!\mapsto\! x;\ \Just{\delta}\!\mapsto
\! x+\delta\}} : \textcolor{blue}{\reals}\\
\text{dependent} & X \to \sIntvMonad{\Delta}{X} & \lambda x.\,\returnSymb\,x & \textcolor{orange}{L\,x} : \textcolor{blue}{\sIntvMonad{\Delta}{X}}\\
\text{mechanism} & \Maybe{(\textstyle\prod_i A_i) \to P(X)} & \Nothing & \textcolor{orange}{\opsample(\mathbf{case}\ L\ \{\Nothing\!\mapsto\! \mathbf{dirac}(x);} \\[-1ex] & & & \ \ \ \  \textcolor{orange}{\Just{g}\!\mapsto\! g(\mathbf{parents})\})} : \textcolor{blue}{\sIntvMonad{[]}{X}}
\end{array}
\]
\textbf{World-Dependent Interventions}
    \[
\renewcommand{\arraystretch}{1.35}
\footnotesize
\begin{array}{l@{\ \ }l@{\ \ }l@{\ \ }l}
    \textbf{kind} & \tau\!\downarrow & \opdefault(\tau) & L: \tau \downarrow, v: \sEndo(X) \vdash \opapplyIntv(L, v) = \textcolor{orange}{?} : \textcolor{blue}{?} \\
\hline
\text{lifted perfect} & \sEndo(\Maybe{X}) & \vpure(\Nothing) & \textcolor{orange}{\vpure (\lambda \ell x. \opapplyIntv_{\mathrm{perfect}}(\ell, x))} \\[-1ex] &&& \ \ \ \ \  \textcolor{orange}{\vapp L \vapp v} : \textcolor{blue}{\sEndo(X)}\\
\text{mediation analysis} & \sEndo(\Maybe{W}) & \vpure(\Nothing) & \textcolor{orange}{
\lambda w. \mathbf{case } \ (L \ w) \ \mathbf{ of } \ \{\Nothing \mapsto v \ w, } \\[-1ex] &&& \ \ \ \ \ \textcolor{orange}{\Just{w'} \mapsto v \ w'\}} : \textcolor{blue}{\sEndo(X)}\\
\text{cross world} & \sEndo(X) \to & \lambda v.\,\returnSymb\,v & \textcolor{orange}{L\,v} : \textcolor{blue}{\sIntvMonad{\Delta}{\sEndo(X)}}
\\[-1ex] \text{  \& dependent} & \ \ \ \ \sIntvMonad{\Delta}{\sEndo(X)}
\end{array}
\]
    \caption{Intervention kinds as instances of the intervention type
    grammar. For the shift intervention: $x: \reals$. For the mechanism intervention $\mathbf{parents}$ is an informal
    placeholder for the tuple of parent values in scope. For dependent and cross-world interventions the $\returnSymb$ is implicitly weakened by the regrading $!_\Delta: \Delta \to []$.}
    \label{fig:intvkinds}
\end{figure}

\begin{remark}[Regrading converts between intervention kinds] \label[remark]{remark:regradingconvertintvtypes}
Some intervention idioms are special cases of other ones; for instance, a shift intervention is a dependent intervention. This fact is witnessed by a $\gradecat{\catp}$ morphism, $\rho: \sem{\Maybe{\reals}} \to \sem{\reals \to \sIntvMonad{\Delta}{\reals}}$, which allows us to induce a regrading $\coerce{\sIntvMonadSymb}{\rho}{-}$ that restricts a computation with a dependent intervention label to one admitting only shift interventions. This pattern applies generally, and is similar to subeffecting \cite{orchard2020unifying}. 
\end{remark}

\paragraph{Case Study: Mediation Analysis.}\label{paragraph:mediation-analysis}
To showcase $\LHO$'s expressiveness beyond $\Lthree$, we reproduce, end to end, Pearl's
encouragement-design example~\cite{pearl2014interpretation}
(\Cref{fig:mediationanalysis}). A treatment $T$ (an enhanced training
programme) raises the chance of passing an exam ($Y$) both directly and
indirectly, by encouraging homework ($M$). The model
(\Cref{fig:mediationModelCode}) instantiates the inverse-CDF SCM with
conditional probabilities \texttt{yGivenTM :\ $\booleans$ -> $\booleans$
-> $\reals$} and \texttt{mGivenT :\ $\booleans$ -> $\reals$} given by
\[
\begin{array}{c|cc}
P(Y{=}1\mid T,M) & M{=}0 & M{=}1\\\hline
T{=}0 & 0.20 & 0.30\\
T{=}1 & 0.40 & 0.80
\end{array}
\qquad
\begin{array}{c|c}
 & P(M{=}1\mid T)\\\hline
T{=}0 & 0.40\\
T{=}1 & 0.75
\end{array}
\]
The estimand (\Cref{fig:mediationNDECode}) is the \emph{natural direct
effect} $\mathsf{NDE}=\mathbb{E}[Y_{1,M_0}-Y_0]$: the effect of moving
$T$ from $0$ to $1$ while freezing the mediator at $M_0$, its value under
$T = 0$, so that none of the training's benefit flows through homework. This is a counterfactual (rung 3) query, which is not expressible by intervening on $T$ or $M$ alone. 
The three exogenous sources of randomness $u_t, u_m, u_y$ are sampled once each, and the per-world values of treatment, mediator and outcome are built with the
$\sEndo$-applicative; the model then exposes two possibilities for intervention: supplying an alternative value for the treatment $t$, or supplying an alternative \emph{world} $w$ at which the mediator is evaluated. Using this higher-order feature of first-class worlds we can now express the counterfactual query in the inference code. The first intervention sets the treatment $T$ to False in the world $w_0$ and True in the second (lifted perfect intervention in \Cref{fig:intvkinds}). The second intervention leaves the mediator $M$ at its default (undisturbed) value in $w_0$; in $w_1$, it accesses the value from the world $w_0$ instead, copying its value, i.e. keeping the mediator at its natural level (mediation analysis intervention in \Cref{fig:intvkinds}). The rest of the program returns the difference
of the outcomes read at the two worlds. Evaluating this recovers Pearl's
value $\mathsf{NDE}=0.32$ (similar programs give
$\mathsf{NIE}=0.035$, $\mathsf{TE}=0.46$). The interpretation is that the training's benefit is almost all direct.

\begin{figure}
    \centering
\begin{minipage}[t]{0.49\textwidth}
\begin{codelisting}{haskell}{true}
model : $\sIntvMonad{[\sliftedEndo(\Maybe{\booleans}), \sliftedEndo(\Maybe{W})]}{\sEndo(\booleans)}$
model = let$_{\sIntvMonadSymb}$
    -- Treatment
    u_t : $\booleans$ <- sample (bernoulli 0.5)
    t : $\sEndo(\booleans)$ = pure (u_t)
    t_label : $\sEndo(\Maybe{\booleans})$ <- intvLabel
    -- t_label may supply an alternative value
    t_intv : $\sEndo(\booleans)$ = $\lambda$w. case t_label w of {Nothing -> t w, Just(t') -> t'}
    -- Mediator
    u_m : $\reals$ <- sample (uniform 0 1)
    m : $\sEndo(\booleans)$ = pure ($\lambda$ t. u_m < mGivenT t) <*> t_intv
    m_label : $\sEndo(\Maybe{W})$ <- intvLabel
    -- m_label may supply an alternative world!
    m_intv : $\sEndo(\booleans)$ = $\lambda$w. case m_label w of {Nothing -> m w, Just(w') -> m w'}
    -- Outcome
    u_y : $\reals$ <- sample (uniform 0 1)
    y : $\sEndo(\booleans)$ = pure ($\lambda$ t m. u_y < yGivenTM t m) <*> t_intv <*> m_intv
    return y
\end{codelisting}
    % m_intv : $\sEndo(\booleans)$ = $\opapplyIntv_{\text{mediation analysis}}$(m_label, m)
    \subcaption{Mediation Analysis Model}
    \label{fig:mediationModelCode}
\end{minipage}\hfill
\begin{minipage}[t]{0.49\textwidth}
\begin{codelisting}{haskell}{true}
nde : $\sIntvMonad{[\sliftedEndo(\Maybe{\booleans}), \sliftedEndo(\Maybe{W})]}{\sEndo(\booleans)}$ -> $\sTwinned_2(M(\reals))$
nde model = let$_{\sTwinned_2}$
    w0 : $W$ <- $w_0^2$
    w1 : $W$ <- $w_1^2$
    -- world 0 has t set to false, 1 has t set to true
    tIntv <- newEndo(Just(False), Just(True))
    -- set m value in world 1 to that of world 0 (the value "had t been false")
    mIntv <- newEndo(default, Just(w0))
    intervenedModel : $\sIntvMonad{[]}{\sEndo(\booleans)}$ = (
        model $\triangleright$ $\opdo_0$(tIntv) $\triangleright$ $\opdo_0$(mIntv))
    -- now deal with outcomes
    in return (let$_{\sIntvMonadSymb}$
        ys : $\sEndo(\booleans)$ <- intervenedModel
        yRef : $\reals$ = bToR (ys w0)
        yAlt : $\reals$ = bToR (ys w1)
        return (yAlt - yRef))
\end{codelisting}
    \subcaption{Code computing the Natural Direct Effect}
    \label{fig:mediationNDECode}
\end{minipage}
    \caption{Mediation Analysis Code, where the syntactic sugar is as in \Cref{fig:carmodelLHOimpl}, extended with \texttt{x $\triangleright$ f}
    denoting \texttt{f} applied to \texttt{x} and \texttt{bToR} converting booleans to reals.}
    \label{fig:mediationanalysis}
\end{figure}

\subsection{Final Remarks and Implementation}\label{subsection:discussion-and-implementation}
% Our general language has more than the richer interventions of
% \cref{subsection:higherorderintv}.
\paragraph{Branching.} Because the semantic domain is distributive,
$\LHO$ has genuine coproducts and a $\mathbf{case}$ eliminator (with
$\booleans=1+1$ and $\Maybe{A}=A+1$), and models whose \emph{structure} is data-dependent (a mechanism chosen by the value of another variable) become expressible.

\paragraph{Causal Estimands as Functions of Models.} Since a model is an
ordinary value, a causal quantity becomes a \emph{function of a model}.
The natural direct effect of \Cref{fig:mediationNDECode} is a single
term
$\mathsf{NDE} \;:\; \sIntvMonad{[\sEndo(\Maybe{\booleans}),\, \sEndo(\Maybe{W})]}{\sEndo(\booleans)}
\;\to\; \sTwinned_2(M(\reals))$
that twins two worlds, applies the cross-world intervention, and returns
a difference, applicable to \emph{any} model exposing
a treatment and a mediator point. In a polymorphic host, such terms form the basis of reusable combinators.
% Indirect, total and path-specific
% effects are written similarly; 

\paragraph{Implementation.} The constructions of this section transcribe
into a definitional Haskell library: intervention types are instances of
a $\mathsf{Default}$-style class, the grade of $\sIntvMonadSymb$ is
carried explicitly, $\sEndo$ is a reader monad, and world polymorphism is
encoded using Haskell polymorphism over a class of finite enumerable world-index types, with twinning as type application. Our library is expressive: we have implemented all the intervention types in \Cref{fig:intvkinds}. We have also tested that all the example $\LHO$ programs can be implemented and give the expected numerical answers; they are under \texttt{lho-impl/app} in our artifact \cite{ARTIFACT_wang_2026_23207221}. Currently, our implementation can only handle relatively small examples: it is unoptimised and bottlenecked by its host PPL, MonadBayes \cite{monadbayes1,monadbayes2,monadbayes3}. Scaling to realistic workloads requires using an alternative host language (such as Python) supporting efficient vectorised inference, and may involve trading off type-level guarantees. We leave this to future work. 

\section{Summary and Related Work}\label{section:related}

We have developed a semantic foundation to causal models using a hierarchy of first order probabilistic programs: an operational description where causal operations are program transformations (\cref{section:hierarchylanguages}) and program equivalences are defined contextually (\cref{subsection:ctxequiv}), and a denotational description where interventions are modelled using grading and twinning using vector types and polymorphism (\cref{section:densem}). These descriptions are equivalent (\cref{thm:L3adequacyfullabs}) and generalise Bongers et al.'s hierarchy~\cite{Bongers_2021} of causal equivalences on SCMs (\cref{thm:scmcompilationcorrectness,thm:hierarchyBongers}). The denotation leads to a natural and expressive higher order language $\LHO$, which supports causal inference via functional primitives on typed abstractions, enabling a rich class of interventions (\Cref{fig:intvkinds}).

% \subsection{Causal Models and Bayesian Causal Inference}\label{subsection:relatedbayesian}
\paragraph{Scope} Two formalisms dominate causal inference: Pearl's structural causal models~\cite{pearl2009causality,Pearl2018_book_of_why} and the Neyman-Rubin potential-outcomes framework~\cite{rubin1974}. We work with the former; their correspondence is well studied (e.g.~\cite{ibeling2023comparing}). Within the SCM tradition, ours is a \emph{Bayesian} approach to causal inference~\cite{witty2019synthesis,witty2023bayesian}: unknown quantities, such as parameters of causal mechanisms, are given priors and inferred. As such, questions of causal \emph{identifiability} and \emph{discovery}~\cite{pearl2009causality,JMLR:v9:shpitser08a} are side-stepped.

\paragraph{Causal Languages and Libraries}\label{subsection:relatedlanguages}
Many practical tools like DoWhy (part of the PyWhy ecosystem~\cite{pywhy}) are libraries for manipulating SCMs as graphs and thus have limited expressiveness. DoWhy's GCM module nonetheless reaches rung~3, computing sample-level counterfactuals on fitted mechanisms~\cite{blobaum2024dowhygcm}. Among causal PPLs proper, several stop at rung~2. Brul\'e's Whittemore~\cite{brule2018whittemore}, an early embedded causal DSL, covers rung-2 identification and estimation. Pyro provides a $\opdo$ effect handler~\cite{bingham2018pyro}, the design that ChiRho generalises; PyMC's $\opdo$ performs graph surgery on the computation graph~\cite{abrilpla2023pymc,pymcdo}. Witty et al.~\cite{witty2019synthesis} treat an intervention as a source transformation that replaces subterms, powerful (shift, variance-scaling, mechanism replacement) but non-compositional. In contrast, our languages only expose simple typed holes, which generalise to the same powerful classes of interventions for free at higher-order (\cref{subsection:higherorderintv}). Rung-3 queries can sometimes be re-encoded on such systems by hand by an identifiability argument~\cite{shpitser2012counterfactualstested}.

% Among functional probabilistic languages, 
Four systems support rung 3 natively~\cite{tavares2021language,chirho,perov2020multiverse,kiesel2023whatif}. \emph{OmegaC}~\cite{tavares2021language} obtains rung 2 through a non-standard lazy evaluation strategy: a let-binding evaluates the bound expression $e$ to a closure $\langle \Gamma, e \rangle$ and $\opdo(x \mapsto e')$ retroactively modifies that closure $\langle \Gamma[x \mapsto e'], e\rangle$, reminiscent of dynamic binding. Rung 3 is enabled by making each program by construction an SCM-like deterministic function of an explicit exogenous noise $\omega$. OmegaC is limited in expressiveness (sampling and building random variables are separate), and only has an operational semantics. We conjecture our formalism can model OmegaC's core denotationally. \emph{MultiVerse}~\cite{perov2020multiverse} realises Pearl's abduction--action--prediction recipe as an importance-sampling engine, without a formal semantics. \emph{ChiRho}~\cite{chirho,tutorialchirho}, built from effect handlers and tensor broadcasting, is both the system closest to ours, and our initial motivation. Its recent distillation into typed functional abstractions~\cite{lafi-wang} bears clear similarities to $\LHO$: intervention \emph{points} tracked in a reader monad (our \emph{labels} leave open how an intervention is consumed), vectorisation used in an applicative way for twinning. Two differences are key. First, our rungs 2 and 3 are decoupled: interventions never create worlds; twinning alone does. Under ChiRho's multi-world handler, by contrast, each intervention doubles the number of worlds. Second, $\LHO$ fixes the number of worlds at twinning time and whether a variable is vectorised ($X$ or $\Endo(X)$) determines whether it is exogenous or endogenous. In contrast, ChiRho vectorises its values by default ($\MVal$ in the typed distillation~\cite{lafi-wang}) and encodes an implicit sharing inference using tensor broadcasting: a random draw is shared wherever broadcasting permits, while sample sites downstream of an intervention will draw fresh noise per world. ChiRho's $\MVal$ thus allows finer control over sharing than $\LHO$, but its relation to Pearl's twinning semantics is less clear. Finally, \emph{probabilistic logic programming} also reaches rung 3: Kiesel et al.~\cite{kiesel2023whatif} answer counterfactual queries on ProbLog programs by a transformation proved correct against Pearl's semantics.
% a $\MVal$ pairs a list of named branching points with one value per assignment of branches, and an applicative structure broadcasts unbranched values across worlds -- so  In contrast, 

\paragraph{Semantics and Equivalences of Causal Models}\label{subsection:relatedequivalences}
Notions of equivalence for causal models come in two families. \emph{Graph} equivalences (e.g.\ Markov equivalence~\cite{verma1990equivalence,pearl2009causality}) underpin causal discovery (implemented by e.g.~\cite{causalinferencejl}), whose algorithms recover a graph only up to its Markov equivalence class~\cite{spirtes2000causation,peters_janzing_schoelkopf_2017_book}, which we do not treat; even here programming-language theory now contributes, with d-separation characterised as a noninterference-style separation property~\cite{zhang2026semanticseparation}. Our contextual equivalences (\cref{section:scms}) live at the level of \emph{models}, in the tradition of observational equivalence for probabilistic programs (e.g.~\cite{barthe2009pRHL,hsu2017probabilisticcouplingsprobabilisticreasoning}). Closest is Bongers et al.~\cite{Bongers_2021}, the principal account reaching rung 3: for the representable acyclic SCMs our compilation covers, \cref{subsection:relationtoscms} shows their observational, interventional and counterfactual equivalences are subsumed by our rung-1, rung-2 and \emph{two-world} rung-3 equivalences, %(coinciding exactly under a mild condition on the semantic model)
while full $\equiv_3$ quantifies over all $n$-world twinnings; their cyclic models lie beyond our languages. Several more notions sit at rung 2. Pearl's causal Bayesian networks have the form of a family of interventional distributions compatible with one graph~\cite{pearl2009causality}. \emph{Causal
spaces}~\cite{park2024measuretheoreticaxiomatisationcausality,buchholz2024products} axiomatise it measure-theoretically; their data is essentially a morphism $\prod_i(A_i+1)\to\Prob(\prod_i A_i)$, equivalently a $[\Maybe{A_i}]_i$-graded morphism in our rung-2 graded category. \emph{Causal abstraction} \cite{rubenstein2017consistency,beckers2019abstracting,lorenztull2026abstraction} studies coarsening maps between causal models that must commute with interventions, loosely uni-directional versions of interventional equivalence. Finally, \emph{normalisation boxes} (local normalisation in a Markov category) generalise interventions~\cite{lorenz2023causalmodelsstringdiagrams, jacobsszelesstein2025inference} and yield rung-2 equational principles for causal Bayesian networks~\cite{jacobsszelesstein2025inference,agrawal2026equational}.

\paragraph{Logical and Diagrammatic Accounts of Causality}\label{subsection:relatedfoundations}
A few lines of work offer logical and categorical foundations for causal models. The closest is Ibeling and Icard's logical characterisation of Pearl's causal hierarchy~\cite{ibeling2020hierarchy}: three probabilistic logics of strictly increasing expressivity capture rung-1 to rung-3 \emph{queries}, with semantics defined directly on SCMs via Pearl's operations. Our hierarchy $\Lone$-$\Lthree$ is the programming-language analogue of theirs: they organise \emph{queries} where we organise \emph{models}. 
% Additionally, since a logic induces a model equivalence by indistinguishability under all sentences, we
% expect a precise correspondence with our first-order picture but leave it to future work.
Icard also proposed probabilistic Turing machines as the probabilistic program analogue of SCMs~\cite{icard2017programs,ibeling2019openuniverse}. A second approach presents causal models categorically using string diagrams and functorial semantics into Markov categories. Then, intervention can naturally be presented as a string-diagram surgery~\cite{jacobs2019causal}. 
This view naturally motivates several notions: \emph{normalisation boxes} are how Bayesian inference gets handled~\cite{jacobsszelesstein2025inference,lorenz2023causalmodelsstringdiagrams}; \emph{causal abstraction} can be presented as a particular class of natural transformations between causal models~\cite{lorenztull2026abstraction, englberger2025causalabstractionscategoricallyunified}.

% \todo{Conclusion still to be written. Natural future-work material from above: a denotational model of
% OmegaC's core, normalisation boxes vs our equational theory, the precise Ibeling--Icard correspondence,
% causal abstraction as a definable program transformation.}

\begin{acks}
This work was funded in part by a Clarendon and St Peter's College Foundation Scholarship, ERC Grant BLAST, AFOSR under award number FA9550-21-1-0038, grants from
ARIA Safeguarded AI, and a Royal Society University Research Fellowship. For the purpose of open access, the authors have applied a Creative Commons Attribution (CC BY) licence to any Author Accepted Manuscript version arising from this submission.

We thank the anonymous referees and many people for helpful discussions and useful suggestions, including Alex Lew, Hugo Paquet, Sander Beckers, Mario Rom\'an, Elena Di Lavore, M\'ark Sz\'eles, Jack Liell-Cock, Seo Jin Park, the reviewers and participants of LAFI 2026, the attendees of the PLunch seminar in Oxford, and the Logic \& Semantics Seminar in Cambridge. We also thank Euan Ong, Xianda Sun, Poorva Garg and Cambridge Yang, who were involved in the initial phase of this project, for helpful conversations.  Finally, we are grateful to the organisers and hosts of NII Shonan Meeting 203, where this work began.
\end{acks}

\section*{Disclosure of Use of AI in Research}
AI was used as a tool during research. In particular, LLM-based tools were used for assistance for the Haskell implementation. The same tools were used for assistance in prototyping ideas and reviewing hand-written proofs. We have reviewed all the proofs and code and accept final responsibility on all aspects of the paper.

\section*{Data Availability Statement}

The paper comes with an artifact \cite{ARTIFACT_wang_2026_23207221}. It is a definitional implementation of $\LHO$ as a Haskell library, built on top of MonadBayes \cite{monadbayes1}. The variations between $\LHO$ and the implementation are detailed in \cref{subsection:discussion-and-implementation}. The library also ships with several examples, including the examples in the paper. The library is intended to be a prototype and has not been optimised.

\bibliographystyle{ACM-Reference-Format}
\bibliography{refs}

\newpage
\appendix
% \begin{center}
%   \textbf{Supplementary Material}
% \end{center}
% The supplementary material to the paper \emph{From structural causal models to higher order causal probabilistic programming} consists of two separate items:
% \begin{itemize}
%   \item An appendix to the paper, developed in this document, containing technical details, deferred definitions or discussions, and several proofs/proof sketches of our results.
%   \item A definitional implementation of $\LHO$, as mentioned in \cref{subsection:discussion-and-implementation}, in the folder. The implementation is in Haskell and contains several implemented examples.
% \end{itemize}

\section{Definitions and Proofs: Contextual Equivalences and SCMs}
\label[appendix]{appendix:scms}
\subsection{Proofs about Equivalences}
\begin{proof}[Proof of \cref{prop:congruence}]
    By induction over the context, where for $\Ltwo$ the property of closure under taking sub-interventions is crucial for the proof to go through. 
\end{proof}

\subsection{Structural Causal Models: Formal Definitions}
Just as interventions can be defined on (Causal) Bayesian Networks as graph surgery, we can intervene on endogenous SCM variables by changing the equations:
\begin{definition}[Interventions of SCMs]
    Let $\mathcal{M}$ be an SCM $\mathcal{M} = \langle \mathbf{U}, \mathbf{V}, \vec{X}, \vec{Y}, \vec{f}, \mathbb{P}_{\vec{X}} \rangle$. Let $I \subseteq \mathbf{V}$ be a set of endogenous variables, and let $\vec{y}: 1 \to \prod_{i \in I}Y_i$ be an $I$-indexed value. We define $\scmIntervene{I}{\vec{y}}(\mathcal{M})$ as the SCM $\langle \mathbf{U}, \mathbf{V}, \vec{X}, \vec{Y}, \vec{\tilde{f}}, \mathbb{P}_{\vec{X}} \rangle$ 
    where $\vec{\tilde{f}}$ is given by \[
    \vec{\tilde{f}}_{v} = \begin{cases}
        (\emptyset, \emptyset, \pi_v \circ \vec{y}) & v \in I\\
        \vec{f}_v & v \notin I
    \end{cases}
    \]
\end{definition}
Pearl calls such interventions \emph{perfect interventions}, where we are replacing an equation with a fixed value. We now define $n$-world twinning on SCMs, more commonly known as the parallel worlds construction \cite{JMLR:v9:shpitser08a,shpitser2012counterfactualstested}:
\begin{definition}[$n$-world twinning]
    Let $\mathcal{M}$ be an SCM $\mathcal{M} = \langle \mathbf{U}, \mathbf{V}, \vec{X}, \vec{Y}, \vec{f}, \mathbb{P}_{\vec{X}} \rangle$. Define $\scmTwin{n}(\mathcal{M})$ as the SCM $\langle \mathbf{U}, \mathbf{V}', \vec{X}, \vec{Y}', \vec{f}', \mathbb{P}_{\vec{X}} \rangle$ where $\mathbf{V}' \eqdef n \times \mathbf{V}$ (where $n = \{0...n-1\}$); $\vec{Y}'$ is defined as $Y'_{(k, v)} = Y_v$; and $\vec{f}'$ is given by $\vec{f}'_{(k,v)} \eqdef (U_v,\ \{k\}\times V_v,\ f_v)$. 
\end{definition} 
Intuitively, the $n$-world twin of an SCM duplicates the endogenous part (the actual causal mechanisms) and shares the exogenous part (the `underlying circumstances'). 

\subsection{Proofs about SCM Compilation}
\begin{proof}[Proof of \cref{thm:scmcompilationcorrectness}]

Consider an SCM $\SCM = \langle \mathbf{U}, \mathbf{V}, \vec{X},
\vec{Y}, \vec{f}, \mathbb{P}_{\vec{X}} \rangle$, we can write explicitly as a list of equations as follows, where we will denote by $y_v$ the variable corresponding to $v \in \mathbf{V}$, and $x_u$ the variable corresponding to $u \in \mathbf{U}$. 
\[
\begin{array}{l}
    \left\{y_v = f_v(\vec{x}_{U_v}, \vec{y}_{V_v})\right\}_{v \in \mathbf{V}}
\end{array}
\]
Consider an $n$-ary twinning and an intervention $(I, \vec{z})$ over the twinned model with endogenous variables $n \times \mathbf{V}$. The resulting SCM will be exactly given by $$\scmIntervene{I}{\vec{z}}(\scmTwin{n}(\SCM)) = \langle \mathbf{U}, n \times \mathbf{V}, \vec{X}, \vec{Y}', \tilde{\vec{f}'}, \mathbb{P}_{\vec{X}} \rangle$$ where the equations $\tilde{\vec{f}'}$ at the $k$th copy of the endogenous variable $v \in \mathbf{V}$ are given as follows:
\[
\begin{array}{l}
    y_v^{(k)} = \begin{cases}
        \vec{z}_{(k, v)} & (k, v) \in I\\
        f_v(\vec{x}_{U_v}, \vec{y}_{V_v}^{(k)}) & (k, v) \notin I 
    \end{cases}
\end{array}
\]
On the other hand we know its compilation in $\Lthree$ is given by the following program:
\[
\begin{array}{l}
    \xletbind{x}{\mathbb{P}_{\vec{X}}}\\
    \mathbf{let} \ \mathbf{exo} \ (x_u = \pi_u(x))_{u \in \mathbf{U}} \ \mathbf{in}\\
    \mathbf{let} \ \mathbf{endo} \ (y_v = \opapplyIntv(\ell_v, f_v(\vec{x}_{U_v}, \vec{y}_{V_v})))_{v \in \mathbf{V}} \ \mathbf{in}\\
    \return{(y_v)_{v \in \mathbf{V}}}
\end{array}
\]
Under $n$-world twinning and intervention $\compileSCM{(I, \vec{z})} = \{\ell_v^{(k)} \mapsto \Just{\vec{z}_{(k, v)}}\}_{(k, v) \in I}$ we get the following $\Lone$ program:
\[
\begin{array}{l}
    \letbind{x}{\mathbb{P}_{\vec{X}}}\\
    \mathbf{let} \ (x_u = \pi_u(x))_{u \in \mathbf{U}} \ \mathbf{in}\\
    \mathbf{let} \ (y_v^{(k)} = \opapplyIntv(\iota_v^{(k)}, f_v(\vec{x}_{U_v}, \vec{y}_{V_v}^{(k)})))_{(k, v) \in n \times \mathbf{V}} \ \mathbf{in}\\
    \return{(y_v^{(k)})_{(k, v) \in n \times \mathbf{V}}}
\end{array}
\]
where \[
\iota_v^{(k)} = \begin{cases}
    \Just{\vec{z}_{(k, v)}} & (k, v) \in I\\
    \Nothing & \text{otherwise.}
\end{cases}
\]
Our program is thus denotationally equivalent to 
\[
\begin{array}{l}
    \letbind{x}{\mathbb{P}_{\vec{X}}}\\
    \mathbf{let} \ (x_u = \pi_u(x))_{u \in \mathbf{U}} \ \mathbf{in}\\
    \mathbf{let} \ (y_v^{(k)} = \vec{z}_{(k, v)})_{(k, v) \in I} \ \mathbf{in}\\
    \mathbf{let} \ (y_v^{(k)} = f_v(\vec{x}_{U_v}, \vec{y}_{V_v}^{(k)}))_{(k, v) \notin I} \ \mathbf{in}\\
    \return{(y_v^{(k)})_{(k, v) \in n \times \mathbf{V}}}
\end{array}
\]
in $\Lone$. It should be clear by inspection that the distribution thus induced by the twinned and intervened $\Lthree$ program is exactly the same as that induced by $\SCM$ under the same twinning and intervention.
\end{proof}

Before proving \cref{thm:hierarchyBongers} we now take a detour and characterise the consequence of \cref{L1modelproperty1}. 

\begin{lemma}
    \label[lemma]{lemma:property1consequence}
    Let $\catc$ satisfy \cref{L1modelproperty1} and consider an SCM $\SCM$ where each endogenous domain $Y_v$ is representable, for $v \in \mathbf{V}$. Then any intervention over $\SCM$ is representable. 
\end{lemma}
\begin{proof}
    Let $(I, \vec{y})$ be an intervention, meaning $I \subseteq V$ and $\vec{y} \in \catc(1, \prod_{i \in I} Y_i)$, $\vec{y}_i \in \catc(1, Y_i)$, for every $i$. Because $Y_i$ is representable by assumption, it is an $\Lthree$ type. By \cref{L1modelproperty1}, there must be a value $v_i \in \Values(Y_i)$ such that $\sem{v_i} = \vec{y}_i$. Thus, $(I, \vec{y})$ is representable. 
\end{proof}

\begin{proof}[Proof of \cref{thm:hierarchyBongers}]
    The \textsf{obs} equivalence follows from \cref{thm:scmcompilationcorrectness} with unary twinning and the empty intervention. The \textsf{intv} equivalence can be shown as follows:
    % \begin{align*}
    %     \LHS & \iff \forall \text{intervention }(I, \vec{y}). \semSCM{\scmIntervene{I}{\vec{y}}(\scmTwin{1}(\mathcal{M}))} = \semSCM{\scmIntervene{I}{\vec{y}}(\scmTwin{1}(\mathcal{M}'))} 
    %     \\ & \overset{\text{\ref{lemma:property1consequence}}}{\iff} \forall \text{representable }(I, \vec{y}). \semSCM{\scmIntervene{I}{\vec{y}}(\scmTwin{1}(\mathcal{M}))} = \semSCM{\scmIntervene{I}{\vec{y}}(\scmTwin{1}(\mathcal{M}'))} 
    %     \\ & \overset{\text{\ref{thm:scmcompilationcorrectness}}}{\iff} \forall (I, \vec{y}). \opdo(\{\ell_i \mapsto \Just{\vec{y}_i}\}_i)(\twin_1(\compileSCM{\mathcal{M}})) \equiv_1 \opdo(\{\ell_i \mapsto \Just{\vec{y}_i}\}_i)(\twin_1(\compileSCM{\mathcal{M}'})) 
    %     \\ & \overset{\text{\ref{lemma:property1consequence}}}{\iff} \forall q \in \Intervention([\ell_i: \Maybe{Y_i}]_i). \opdo(q)(\twin_1(\compileSCM{\mathcal{M}})) \equiv_1 \opdo(q)(\twin_1(\compileSCM{\mathcal{M}'}))
    %     \\ & \overset{\text{def}}{\iff} \RHS
    % \end{align*}
    \begin{align*}
  \LHS & \iff \forall \text{intervention }(I, \vec{y}).\
     \semSCM{\scmIntervene{I}{\vec{y}}(\scmTwin{1}(\mathcal{M}))}
   = \semSCM{\scmIntervene{I}{\vec{y}}(\scmTwin{1}(\mathcal{M}'))} \\
  & \implies \forall \text{representable }(I, \vec{y}).\
     \semSCM{\scmIntervene{I}{\vec{y}}(\scmTwin{1}(\mathcal{M}))}
   = \semSCM{\scmIntervene{I}{\vec{y}}(\scmTwin{1}(\mathcal{M}'))}
     \tag{$\ast$} \\
  & \overset{\text{\ref{thm:scmcompilationcorrectness}}}{\iff}
     \begin{multlined}
    \forall \text{representable }(I, \vec{y}).\\
     \opdo(\{\ell_i \mapsto \Just{\vec{y}_i}\}_{i \in I})\{\twin_1\{\compileSCM{\mathcal{M}}\}\} \equiv_1
     \opdo(\{\ell_i \mapsto \Just{\vec{y}_i}\}_{i \in I})\{\twin_1\{\compileSCM{\mathcal{M}'}\}\} 
     \end{multlined}
     \\
  & \iff \forall q \in \Intervention([\ell_i: \Maybe{Y_i}]_{i\in \mathbf{V}}).\
     \opdo(q)\{\twin_1\{\compileSCM{\mathcal{M}}\}\} \equiv_1
     \opdo(q)\{\twin_1\{\compileSCM{\mathcal{M}'}\}\} \\
  & \overset{\text{def}}{\iff} \RHS
\end{align*}
The first step holds because $\scmTwin{1}(\mathcal{M})$ and $\mathcal{M}$ are the
same model up to renaming. Step $(\ast)$ is an equivalence when $\catc$ satisfies
\cref{L1modelproperty1}, by \cref{lemma:property1consequence}. The fourth step holds because any syntactic intervention $q \in \Intervention([\ell_i: \Maybe{Y_i}]_{i \in \mathbf{V}})$ corresponds to a (representable) intervention. Indeed, a $q \in \Intervention([\ell_i: \Maybe{Y_i}]_{i \in \mathbf{V}})$ is a partial assignment of $\Maybe{Y_i}$ values, which have to be either $\Nothing$ or $\Just{u_i}$ where $u_i$ is a value of type $Y_i$, so we can explicitly construct the corresponding representable intervention as $(I, \vec{y})$ where $I = \{i \in \mathbf{V} \mid \ell_i \in \dom(q) \wedge q(\ell_i) \neq \Nothing\}$ and $\vec{y}_i = \sem{u_i}$. 

Finally, the equivalences \textsf{2-world} and \textsf{par-worlds} can be shown analogously, using $\twin_2$ or $\twin_n$ instead of $\twin_1$. 
\end{proof}

% =====================================================================
% Appendices for the denotational development (§4-§5).
% Splice: in main.tex, after \appendix, add \input{appendix_densem.tex}.
% Content is copied from densem.tex / higher_order.tex with minimal
% modification; original \todo's are preserved.
% Since the first draft: def:InC and the compilation material moved to
% the main text (§4.1, §5.3), and the InC subsection here was trimmed
% to the monoidal product + coherence discharge accordingly.
% Labels defined here: appendix:graded, defn:locallygradedSMC,
%   subsubsection:catintvtypes, fig:L2densemPointfree,
%   appendix:worldindexed, fig:L3densemPointfree.
% =====================================================================

\section{The Graded Interventional Construction}\label{appendix:graded}

This appendix spells out the categorical packaging deferred from the
interventional semantics
(\cref{subsection:interventionalDenSemConstruction}): the grade category
of intervention types, the locally graded category
$\IntvConstrName(\catc)$, the point-free presentation of the $\Ltwo$
semantics, and the graded-monad structure used in
\cref{section:higherorder}.

\subsection{Locally Graded Symmetric Monoidal Categories}

The grading discipline is motivated in
\cref{subsection:interventionalDenSemConstruction}; the key semantic
consequence of probability being a commutative effect is the
\emph{dataflow property}: two independent bindings must denote the same
computation up to a reordering of their labels,
\[
\sem{\letbind{x}{e_1}{\letbind{y}{e_2}{t}}} \;=\; \sigma^*\,\sem{\letbind{y}{e_2}{\letbind{x}{e_1}{t}}} \qquad (x \notin \mathrm{fv}(e_2),\ y \notin \mathrm{fv}(e_1)),
\]
where $\sigma: \Delta_1 \otimes \Delta_2 \xrightarrow{\sim} \Delta_2 \otimes \Delta_1$ is the symmetry exchanging the two blocks of labels and $\sigma^*$ the induced regrading. Grades that compose, equipped with a symmetry that reorders them, are exactly the data of a \emph{locally graded symmetric monoidal category}; following the $\mathbf{ImP}$ construction of \cite{liell2025compositional} (where grading is likewise connected to probability~\cite{fritz2019probability,lew2019trace}), this is the formalism we adopt.
\begin{definition}[Locally Graded (Symmetric Monoidal) Category]
    \label{defn:locallygradedSMC}
    Let $\gradecatsymb$ be a symmetric monoidal category. Let $\catd_I$ be a symmetric monoidal category. A local $\gradecatsymb$-grading on $\catd_I$ consists of the following extra data: for each pair of objects $A, B \in \Ob(\catd)$ and $\gamma \in \gradecatsymb$, a collection of morphisms $\catd_\gamma(A, B)$ agreeing with $\catd_I$ when $\gamma=I$; a family of maps $\circ: \catd_{\gamma'}(B, C) \times \catd_\gamma(A, B) \to \catd_{\gamma \otimes \gamma'}(A, C)$ (`composition'); for each $\sigma: \gamma' \to \gamma$ an action $\sigma^*: \catd_\gamma(A, B) \to \catd_{\gamma'}(A, B)$ for all $A, B$ (`regrading'); and a family of maps $\otimes: \catd_\gamma(A, B) \times \catd_{\gamma'}(C, D) \to \catd_{\gamma\otimes \gamma'}(A \otimes C, B \otimes D)$ (`monoidal product'). This data satisfies suitable equations (see e.g. \cite{Wood1976IndicalMF}): $(-)^*$ coheres with associativity and unit laws of $\gradecatsymb$; composition is natural, associative up to associativity of $\gradecatsymb$, and unital with respect to identity up to unit laws of $\gradecatsymb$; monoidal product is associative and unital up to associativity and unitality of $\gradecatsymb$, and the interchange law holds up to grade symmetry.
\end{definition}

\subsection{The Category of Intervention Types $\gradecat{\catc}$}
\label{subsubsection:catintvtypes}
The objects of $\gradecat{\catc}$ are types-with-defaults $(A, v)$, where $A \in \catc$ and $v : 1\to A$: this is precisely the semantic reading of an intervention type from \cref{subsec:rung2}; for every object $(A, v) \in \gradecat{\catc}$, we will be able to give:
\begin{itemize}
    \item Its `underlying type' using the forgetful functor $\Pi: \gradecat{\catc} \to \Kl{\Prob}$, mapping $(A, v)$ to the carrier $A$.
    \item Its `default value' by defining, for every intervention type $\tau \in \gradecat{\catc}$, a morphism $\opdefault_{\tau}: 1 \to \Pi(\tau)$ in $\catc$.
\end{itemize}
We define morphisms $(A, v) \to (B, u)$ as stochastic kernels $f: A \to  \Prob (B)$ in $\catc$ that preserve the default $f \circ v = \eta_{B} \circ u$. As regradings, a morphism $f \in \gradecat{\catc}(\Delta, \Delta')$ stochastically transforms a computation with intervention labels specified by $\Delta'$ to a computation with intervention labels specified by $\Delta$. In this context, default preservation simply enforces that the transformation cannot silently perform an intervention: the `do nothing' semantics of the regraded computation stays equal to that of the original computation.
\begin{remark}
The definition of morphisms is in fact a design choice, because the only regradings that $\Ltwo$ requires are permutations of the intervention context. We could have considered a subcategory of $\gradecat{\catc}$ as currently defined, and we leave the question of the most appropriate grade category to future work.
\end{remark}
Finally, $\gradecat{\catc}$ has symmetric monoidal structure $(\otimes, I)$ induced by the cartesian product on $\catc$: $(A, v) \otimes (B, u) = (A \times B, \langle v, u \rangle)$, $I = (1, !_1)$.
All these structures allow us to inductively define $\sem{\tau}$:
\begin{align*}
    \sem{1} = (1, !_1), && \sem{\Maybe{A}} = (\Maybe{\sem{A}}, \Nothing), && \sem{\tau \times \tau'} = \sem{\tau} \otimes \sem{\tau'}.
\end{align*}
\begin{lemma}
    The following holds: $\Pi(\sem{\tau}) = \sem{\tau \downarrow}$.
\end{lemma}
\begin{proof}
    By induction.
\end{proof}
As is standard, intervention contexts $\Delta = [\ell_i: \tau_i]_i$ are interpreted as $\sem{\Delta} = \bigotimes_i \sem{\tau_i}$.

\subsection{The Graded Category $\IntvConstrName(\catc)$}
\Cref{def:InC} gives the objects, graded morphisms, composition and
regrading of $\IntvConstrName(\catc)$; it remains to give the graded
monoidal product and check the coherence laws. The monoidal product of
$f \in \IntvConstrName(\catc)_\Delta(X, X')$ and $g \in
\IntvConstrName(\catc)_{\Delta'}(Y, Y')$ is the following composition in
$\Kl{\Prob}$:
\[
(X \times Y) \times (\Pi(\Delta \otimes \Delta')) \cong (X \times \Pi(\Delta)) \times (Y \times \Pi(\Delta')) \xrightarrow{f \times g} X' \times Y'.
\]
The coherence laws of \cref{defn:locallygradedSMC} hold by the same
calculations as for $\mathbf{ImP}$~\cite{liell2025compositional}, of
which this is an instance with a different grade category.

An intervention label $\ell: \tau$ is interpreted as the computation $\intvLabel_\ell: \IntvConstrName(\catc)_{\tau}(1, \Pi(\tau))$:
\[
\intvLabel_\ell: 1 \times \Pi(\tau) \cong \Pi(\tau) \xrightarrow{\eta_{\Pi(\tau)}} \Prob (\Pi(\tau))
\]
and the do transformation is the natural transformation
\begin{align*}
    \opdo_{\Delta, \Gamma, X}&: \catc(1, \Pi(\Delta)) \times \IntvConstrName(\catc)_{\Delta}(\Gamma, X) \to \Kl{\Prob}(\Gamma, X)
    \\
    \opdo_{\Delta, \Gamma, X}& (q: 1 \to \Pi(\Delta), f: \Gamma \times \Pi(\Delta) \to \Prob(X)) = \\
    & \Gamma \cong \Gamma \times 1 \xrightarrow{\id_\Gamma \times q}
    \Gamma \times \Pi(\Delta) \xrightarrow{f} \Prob(X)
\end{align*}

\subsection{Point-Free Semantics of $\Ltwo$}
We interpret types $A$, contexts $\Gamma$, and values $v$ exactly as in
$\Lone$'s denotational semantics, and each intervention type $\tau$ and
intervention context $\Delta$ as $\sem{\tau}, \sem{\Delta} \in \gradecat{\catc}$
as above. Each expression $\etypingtwo{\Gamma}{\Delta}{e}{A}$ and term
$\ttypingtwo{\Gamma}{\Delta}{t}{A}$ is interpreted as a graded morphism
$\sem{e},\sem{t} \in \IntvConstrName(\catc)_{\sem{\Delta}}(\sem{\Gamma},
\sem{A})$; each intervention label $\etypingtwo{\Gamma}{\ell:
\tau}{\ell}{\tau\downarrow}$ by $\intvLabel_\ell$. The point-free rules are in
\Cref{fig:L2densemPointfree}, where $!_X \in
\IntvConstrName_1(X, 1)$ and $\mathsf{copy}_X \in \IntvConstrName_1(X, X
\times X)$ come from $\Kl{\Prob}$. 

\begin{figure}
    \centering
    \begin{align*}
        \sem{\ell} &\eqdef \intvLabel_\ell \circ !_{\sem{\Gamma}} &&\in \IntvConstrName_{\sem{\tau}}(\sem{\Gamma}, \sem{\tau \downarrow})\\
        \sem{\Gamma \mid \Delta \vdash_2^e e} &\eqdef \sigma^* \sem{\Gamma \mid \sigma(\Delta) \vdash_2^e e} &&\in \IntvConstrName_{\sem{\Delta}}(\sem{\Gamma}, \sem{A})\\
        \sem{x} &\eqdef \pi_{x} &&\in \IntvConstrName_{1}(\sem{\Gamma} \times \sem{A} \times \sem{\Gamma'}, \sem{A})\\
        \sem{\return{e}} &\eqdef \sem{e} &&\in \IntvConstrName_{\sem{\Delta}}(\sem{\Gamma}, \sem{A}) \\
        \sem{\letbind{x}{e}{t}} &\eqdef \sem{t} \circ (\id \otimes \sem{e}) \circ \mathsf{copy}_{\sem{\Gamma}} &&\in \IntvConstrName_{\sem{\Delta} \otimes \sem{\Delta'}}(\sem{\Gamma}, \sem{B})
    \end{align*}
    \caption{Point-free denotational semantics of $\Ltwo$ (selected
    rules), omitting coherence isomorphisms on the grade.}
    \label{fig:L2densemPointfree}
\end{figure}

\subsection{Do Correctness and Full Abstraction}
\begin{proof}[Proof of \cref{prop:docorrectness}]
    The property amounts to a semantic substitution lemma, and is easily proven by induction. 
\end{proof}
\begin{proof}[Proof of \cref{thm:L2adequacyfullabs}]
The forward direction:
\begin{align*}
    \sem{t} = \sem{t'} &\implies \forall q \in \Intervention(\Delta).\
    \opdo(\sem{q}, \sem{t}) = \opdo(\sem{q}, \sem{t'})
    \\ &\iff \forall q \in \Intervention(\Delta).\
    \sem{\opdo(q)\{t\}} = \sem{\opdo(q)\{t'\}} & \text{(\cref{prop:docorrectness})}
    \\ & \iff t \equiv_2 t' & \text{(definition)}
\end{align*}
When $\catc$ satisfies \cref{L1modelproperty2}, the converse of the first
implication also holds.
\end{proof}

\subsection{Graded Monads}
Strong graded monads (e.g. \cite{katsumata2014_graded_strong_monad,fujii2016towards,orchard2020unifying}) are a higher order interface for graded computations. On cartesian closed categories, they can be formally defined as follows:
\begin{definition}[Graded Strong Monad (\cite{liell2025compositional})]
    Let $\gradecat{\catc}$ be a monoidal category. A \emph{graded strong monad} on a cartesian closed category $\catc$ is a functor $T_{(-)}(X): \gradecat{\catc}^{\op} \to \catc$ for each $X$, along with a family of maps $\mathbf{return}_X: X \to T_I(X)$ and a family of maps $\bind: T_{\gamma}(X) \to (X \to T_{\gamma'}(Y)) \to T_{\gamma \otimes \gamma'}(Y)$ natural in $\gamma, \gamma'$, such that the following equations hold internally to $\catc$:
    \[
    f : X \to T_{\gamma}Y, x: X \vdash (\return{x}) \bind f = T_{\lambda}(Y)(f(x)) : T_{I \otimes \gamma} (Y)
    \]
    \[
    x : T_{\gamma}(X) \vdash x \bind \mathbf{return} = T_{\rho}(X)(x) : T_{\gamma \otimes I}(X)
    \]
    \begin{multline*}
    x: T_{\gamma}(X), f: X \to T_{\gamma'}(Y), g: Y \to T_{\gamma''}(Z) \vdash (x \bind f) \bind g = T_{\alpha}(Z)\left( x \bind (\lambda y. f y \bind g) \right) \\ : T_{(\gamma \otimes \gamma') \otimes \gamma''}(Z)
    \end{multline*}
    where $\lambda, \rho, \alpha$ are respectively the left, right unitors and the associator for $\gradecat{\catc}$.
\end{definition}
The rung 2 category is in fact graded symmetric monoidal, which is the semantic version of the dataflow property. The corresponding notion for graded monads is commutativity (similarly to \cite[props 3.2, 3.3]{liell2025compositional}):
\begin{definition}[Graded Commutative Monad]
    Let $\gradecat{\catc}$ be symmetric monoidal. A $\gradecat{\catc}$-graded commutative monad $T$ is a $\gradecat{\catc}$-graded strong monad satisfying the following internal equation:
    \begin{multline*}
    x: T_\gamma(X), y: T_{\gamma'}(Y) \vdash\\ x \bind \lambda v_x. y \bind \lambda v_y. \returnSymb(v_x, v_y) = T_{\sigma}(y \bind \lambda v_y. x\bind \lambda v_x. \returnSymb(v_x, v_y)) : T_{\gamma \otimes \gamma'}(X \times Y)
    \end{multline*}
    where $\sigma: \gamma \otimes \gamma' \to \gamma' \otimes \gamma$ is the symmetry in $\gradecat{\catc}$, and coherence isomorphisms are omitted.
\end{definition}
In particular, the functor $\IntvMonadSymb\,\Delta\,Y = \Pi(\Delta) \to \Meas(Y)$ is a graded
commutative monad. This is proved
exactly as in \cite{liell2025compositional}: the strong graded monad laws
are immediate calculations, and graded commutativity follows from the
commutativity of $\Meas$.

\section{The World-Indexed Construction}\label{appendix:worldindexed}

This appendix collects the constructions and proofs of the world-indexed
setting (\cref{subsection:counterfactualConstrDenSem}).

\subsection{$\catp$ Is an $\Lone$-Model}
\begin{proof}[Proof of \cref{lemma:PL3isL1model}]
$\catp$ clearly has finite products and coproducts, with products distributing over coproducts, inherited from $\catc$, because its limits and colimits are defined pointwise. All types of $\Lone$ are interpreted as constant functors $\Bij \to \catc$ as they don't depend on worlds; e.g. the interpretation of the reals $\sem{\reals}_\catp$ maps any $n \in \mathbb N$ to the object $\sem{\reals}_\catc$. The monads $\Prob$ and $\Meas$ lift to $\catp$ pointwise; we define
\[
\Prob_{\catp}(X) \eqdef \Prob_{\catc} \circ X
\]
and similarly for $\Meas$. $\Meas$ is still commutative, and $\Prob$ commutative affine. Moreover, in $\catp$, $\Prob$ will still be a submonad % \todo{fact check, and if not true then maybe not require this to be the case} 
of $\Meas$, witnessed by lifting $\opsample$:
\begin{align*}
    (\opsample_{\catp})_{X} &: \Prob_{\catp}(X) \to \Meas_{\catp}(X)\\
    (\opsample_{\catp})_{X} &= (\opsample_{\catc})_{X(-)}
\end{align*}
We can similarly lift the map $\opscore$:
\begin{align*}
    (\opscore_{\catp}) &: \semthree{\reals} \to \Meas_{\catp}(1)
    \\ (\opscore_{\catp})_n &= \opscore_{\catc}
\end{align*}
Finally, all function symbols are lifted pointwise as natural transformations $(\sem{f}_{\catp})_n = \sem{f}_\catc$.

However $\catp$ is not concrete, because it fails \cref{L1modelproperty1}. Since $\Bij$ has no
morphisms between distinct world counts and $\Lone$-type interpretations
are constant presheaves (with identity actions, so naturality is
vacuous), a global point $1 \to \sem{A}$ is an \emph{arbitrary}
$\naturals$-indexed family of $\catc$-points $1 \to \sem{A}$. There are
therefore many more points than values (e.g. the family that is
$\sem{1.0}$ at $n = 1$ and $\sem{2.0}$ elsewhere), so
$\sem{\cdot} : \Values(A) \to \catp(1, \sem{A})$ is not surjective.

That said, \cref{L1modelproperty2} does hold if it holds in $\catc$: all types are interpreted as constant presheaves, and for morphisms out of constant presheaves, agreement on the (constant) value points gives $f_n \circ \sem{v} = f'_n \circ \sem{v}$ in $\catc$ for each $n$, whence $f_n = f'_n$ by $\catc$'s \cref{L1modelproperty2}.
% \todo{The original also asserted failure of \cref{L1modelproperty2}; for
% morphisms out of constant presheaves, agreement on the (constant) value
% points gives $f_n \circ \sem{v} = f'_n \circ \sem{v}$ in $\catc$ for each
% $n$, whence $f_n = f'_n$ by $\catc$'s \cref{L1modelproperty2} --- i.e.\
% Property~2 appears to be inherited. Check, and update
% \cref{lemma:PL3isL1model} accordingly; genuine failure of value
% separation occurs at non-constant objects such as $\Endo(X)$, cf.\
% \cref{remark:interventionsOnP}.}
\end{proof}

% \subsection{Exponentials in $\catp$}
% For cartesian closed $\catc$, the exponential of $F, G \in \catp$ is
% \begin{align*}
%     (F \to G)(n) &\eqdef F(n) \to G(n)\\
%     (F \to G)(\sigma: n \to n) &\eqdef (F(\sigma^{-1}) \to G(\sigma))
% \end{align*}
% The proof follows immediately from the end definition of natural
% transformations. Note that this construction only works because $\Bij$ is
% a groupoid, i.e.\ every morphism is invertible.

\subsection{The Lifted Endogenous Functor}
Firstly, $\Endo$ as a functor lifts to an endofunctor $\Endo'$ on $\Kl{\Prob}$ because of the weak distributive law $\opdistribute_X: \Endo(\Prob(X)) \to \Prob(\Endo(X))$, which, in particular, is a functor-monad distributive law. Indeed we can define, for any $f: A \to \Prob(B)$, the action of the lifted functor as 
\[
\Endo(A) \xrightarrow{\Endo(f)} \Endo(\Prob(B)) \xrightarrow{\opdistribute_B} \Prob(\Endo(B))
\]
With this fact, $\Endo$ admits a natural lifting $\liftedEndo: \gradecat{\catp} \to \gradecat{\catp}$ through the forgetful functor $\Pi: \gradecat{\catp} \to \Kl{\Prob}$, defined as
\[
\liftedEndo(A, v) \eqdef (\Endo(A), \vpure_A \circ v)
\]
on objects, and $\liftedEndo(f) \eqdef \Endo'(f)$ on morphisms. This functor satisfies $\Pi \circ \liftedEndo = \Endo \circ \Pi$. Concretely, a semantic intervention label of type $\liftedEndo(A)$ corresponds to an \emph{endogenous} label, for it decomposes into one label per world. Combined with $\opdistribute$, $\liftedEndo$ allows us to lift a map $f \in \IntvConstrName(\catp)_{\Delta}(\Gamma, A)$ into $\liftEndo(f) \in \IntvConstrName(\catp)_{\liftedEndo\Delta}(\Endo(\Gamma), \Endo(A))$ by taking the composition
\[
\Endo(\Gamma) \times \Endo(\Pi(\Delta)) \xrightarrow{\mathsf{zip}} \Endo(\Gamma \times \Pi(\Delta)) \xrightarrow{\Endo(f)}\Endo(\Prob(A)) \xrightarrow{\opdistribute_A}\Prob(\Endo(A))
\]
which maps $f$ over the endogenous (hence world-dependent) input.

\subsection{Point-Free Semantics of $\Lthree$}
Types $A$ in $\Lthree$ are interpreted as constant presheaves
$\sem{A} \in \catp$; variable contexts as products, intervention
contexts as $\gradecat{\catp}$-tensors. Expressions
$\etypingthree{\Gamma}{\Delta}{e}{A}$ are interpreted as
\[
\sem{e} \in \IntvConstrName(\catp)_{\sem{\Delta}}(\sem{\Gamma}, \sem{A})
\]
where, because all type interpretations are constant presheaves, the
$n$th component is a morphism in $\catc(\sem{\Gamma}(n) \times
\Pi(\sem{\Delta}(n)), \Prob\sem{A}(n))$ isomorphic to
$\IntvConstrName(\catc)_{\sem{\Delta}}(\sem{\Gamma}, \sem{A})$,
independent of the world count; we set $(\semthree{e})_n = \semtwo{e}$.
A term $\ttypingthree{\Gammaexo}{\Gammaendo}{\Deltaexo}{\Deltaendo}{t}{A}$
is interpreted as a natural transformation
\[
\sem{t} \in \IntvConstrName(\catp)_{\sem{\Deltaexo} \otimes \liftedEndo(\sem{\Deltaendo})}(\sem{\Gammaexo} \times \Endo(\sem{\Gammaendo}), \Endo(\sem{A}))
\]
whose component at $n$ worlds has type
\begin{align*}
    \sem{t}_n &\in \catc\bigl(\semthree{\Gammaexo}(n) \times (\semthree{\Gammaendo}(n))^n \times \Pi(\semthree{\Deltaexo}(n)) \times (\Pi (\semthree{\Deltaendo}(n)))^n,\\
    &\qquad\quad \Prob_\catc((\semthree{A}(n))^n)\bigr)\\
    &\cong \IntvConstrName(\catc)_{\semtwo{\Deltaexo} \otimes \semtwo{\Deltaendo}^n} (\semtwo{\Gammaexo} \times \semtwo{\Gammaendo}^n, \semtwo{A}^n)
\end{align*}
which is the $\Ltwo$ semantic domain of the $n$-world twinning of $t$.
The point-free clauses are in \Cref{fig:L3densemPointfree}; note how
exogenous let bindings only run the bound expression $e$ once, whereas
return and endogenous let bindings lift $e$ to the endogenous level,
running it as many times as there are worlds while sharing the exogenous
variables.
\begin{figure}
    \centering
    \begin{align*}
        \sem{\return{e}} &\eqdef \liftEndo(\sem{e}) \circ \zip \circ (\vpure_{\sem{\Gammaexo}} \otimes \id_{\Endo(\sem{\Gammaendo})}) \\ & \in \IntvConstrName(\catp)_{\liftedEndo(\sem{\Deltaendo})} (\sem{\Gammaexo} \times \Endo(\sem{\Gammaendo}), \Endo(\sem{A}))\\
        \sem{\xletbind{x}{e}{t}} &\eqdef \sem{t} \circ (\id_{\sem{\Gammaexo}} \otimes \sem{e} \otimes \id_{\Endo(\sem{\Gammaendo})})  \circ (\mathsf{copy}_{\sem{\Gammaexo}} \otimes \id_{\Endo(\sem{\Gammaendo})}) \\
        &\in \IntvConstrName(\catp)_{\sem{\Deltaexo} \otimes \sem{\Deltaexo'} \otimes \liftedEndo(\sem{\Deltaendo'})}(\sem{\Gammaexo} \times \Endo(\sem{\Gammaendo}), \Endo\sem{B})\\
        \sem{\nletbind{x}{e}{t}} &\eqdef \begin{multlined}
            \bigl((\sigma_{\sem{\Deltaexo'},\,\liftedEndo\sem{\Deltaendo}} \otimes \id) \circ (\id_{\sem{\Deltaexo'}}\otimes \unzip_{\sem{\Deltaendo}, \sem{\Deltaendo'}})\bigr)^* [\sem{t} \circ \\ (\id_{\sem{\Gammaexo}} \otimes \zip) \circ (\id_{\sem{\Gammaexo} \otimes \Endo(\sem{\Gammaendo})} \otimes \sem{\return{e}}) \circ \mathsf{copy}_{\sem{\Gammaexo} \times \Endo \sem{\Gammaendo}}]
        \end{multlined}\\
        & \in \IntvConstrName(\catp)_{\sem{\Deltaexo'} \otimes \liftedEndo(\sem{\Deltaendo} \otimes \sem{\Deltaendo'})}(\sem{\Gammaexo} \times \Endo(\sem{\Gammaendo}), \Endo\sem{B})
    \end{align*}
    \caption{Point-free denotational semantics of $\Lthree$ for selected
    rules, where we omit coherence isomorphisms. Composition happens in the graded category $\IntvConstrName(\catp)$}
    \label{fig:L3densemPointfree}
\end{figure}

Semantic twinning takes the $n$th component of the corresponding natural
transformation:
\begin{align*}
    \twin_{n, (\Delta, v), A, B} &: \IntvConstrName(\catp)_{(\Delta, v)}(A, B) \to \IntvConstrName(\catc)_{(\Delta n, v_n)}(A(n), B(n))
    \\
    \twin_{n, (\Delta, v), A, B} & (\alpha) = \alpha_n
\end{align*}

\subsection{Twinning Correctness and Full Abstraction}
\begin{proof}[Proof of \cref{prop:twinningcorrectness}]
By structural induction over the structure of $\Lthree$ term typing derivations. 
\end{proof}

\begin{proof}[Proof of \cref{thm:L3adequacyfullabs}]
    \begin{align*}
        \semthree{t} = \semthree{t'} &\iff \forall n. (\semthree{t})_n = (\semthree{t'})_n &\text{(definition)}
        \\ &\iff \forall n. \semtwo{\twin_n\{t\}} = \semtwo{\twin_n\{t'\}} &\text{(\cref{prop:twinningcorrectness})}
        \\ &\implies \forall n. \twin_n\{t\} \equiv_2 \twin_n\{t'\} &\text{(\cref{thm:L2adequacyfullabs})}
        \\ &\iff t \equiv_3 t' &\text{(definition)}
    \end{align*}
    And the converse of step 3 holds if $\catc$ satisfies \cref{L1modelproperty2}.
\end{proof}

\subsection{Internalising Worlds and Twinning: The Semantic View}
In this section $\catc$ is an $\Lone$-model that need not be cartesian closed. 

% \newpage

\paragraph{Internalising Finite Sets in $\catc$, and $\catc$-Enrichment of $\Bij$}
\label{paragraph:internalising-FinSet} Recall from \cref{subsubsection:l1densem} that in $\catc$, we can internalise any finite set $A$ as an object $\ul{A} \eqdef \coprod_A 1$. The assignment $\ul{(-)}$ gives a functor $\FinSet \to \catc$ which is 
\begin{itemize}
    \item Cartesian: because products distribute over coproducts in $\catc$;
    \item Faithful: because the coproducts of $1$ have distinct injections. Indeed, because $\sem{\reals} \in \Ob(\catc)$ has more than one global point, $\inl, \inr: 1 \to 1 + 1$ must be distinct. It follows that the injections into all coproducts of $1$'s will be distinct.  
    \item If $\catc$ is concrete, then $\ul{(-)}$ is full as well. Firstly, we note that for any $n, m \in \FinSet$, $\catc(\ul{m}, \ul{n}) \cong \catc(1, \ul{n})^m$. Therefore, it suffices to show that the functorial action is surjective on points: every $p: 1 \to \ul{n}$ is a coproduct injection $\inj_k$. For all $n > 0$, we note that $\ul{n} = \coprod_n 1 \cong \sem{\mathrm{Maybe}^{n-1}(1)}$ and derive using \cref{L1modelproperty1} that the elements of $\catc(1, \coprod_n 1)$ are exactly the $n$ injections. For $n = 0$, we use the fact that $\catc$ is distributive and non-degenerate (because $\sem{\reals}$ has more than one global point) to derive that $\catc(1, 0) \cong \emptyset$.  
\end{itemize}
In particular, we can internalise the Hom functor of $\Bij$ as a functor $\ulBij: \Bij^\op \times \Bij \to \catc$ defined by $\ulBij(n, m) \eqdef \ul{\Bij(n, m)}$. Because $\ul{(-)}$ is cartesian, this induces a $\catc$-enriched category $\ulBij$. When $\catc$ is concrete, $\ul{(-)}$ becomes full (and faithful), and $\ulBij$ becomes a $\catc$-enrichment of $\Bij$: its underlying category is isomorphic to $\Bij$. However this need not be the case when $\catc$ is not concrete.

% \newpage

\paragraph{Worlds} \label{subsubsection:LHOworldindexobj} Define in $\catp$ the generic world object $W$ as $W(n) = \ul{n}$, $W(\sigma) = \ul{\sigma}$. For every $n$, $W(n)$ corresponds to the internalised finite type of world indices $\ul{n} \in \catc$. $W$ has the desired property of supporting equality checking by means of the evident natural transformation (defined by case analysis)
\begin{equation*}
(=)_n: W(n) \times W(n) \cong \ul{n \times n} \to \booleans
\end{equation*}
Finally, we show $W$ does indeed internalise world indices:
\begin{proposition}
    For any object $X \in \catp$, $\Endo(X)$ is an exponential object $W \to X$.
\end{proposition}
\begin{proof}
    It suffices to show $\catp(X \times W, Y) \cong \catp(X, \Endo(Y))$, which follows from the fact that the isomorphism $\catc(\coprod_{i \in n} X(n), Y(n)) \cong \catc(X(n), \prod_{i\in n}Y(n))$ holds naturally with respect to $n, X, Y$.
\end{proof}
Intuitively, this proposition says that the external world indexing of $\Endo(X)$ coincides with internal indexing by the generic world object. Note that this proposition does not require the existence of general exponential objects (thus cartesian closure) in $\catc$. 

\paragraph{Twinning} \label{subsubsection:LHOtwinningmonad} 
We can internalise twinning by the same trick. Recall from \cref{remark:interventionsOnP} that in the world-polymorphic setting, we cannot meaningfully perform causal queries. This is cleanly formulated by the following fact on the world object:
\begin{fact}
    \label[prop]{prop:noglobalpoint}
    If $\catc$ is concrete, then the object $W$ has no global point in $\catp$.
\end{fact}
\begin{proof}
    Suppose $f: 1 \to W$ and let $n \geq 2$. Because $\catc$ is concrete, by fullness and faithfulness of $\ul{(-)}$, $f_n = \inj_k$ for some $k \in n$. Choose $\sigma \in \Bij(n,n)$ with
    $\sigma(k) \neq k$. Naturality of $f$ gives $\ul{\sigma} \circ f_n = f_n$, i.e.\
    $\inj_{\sigma(k)} = \inj_k$, so $\sigma(k) = k$ by faithfulness: a contradiction.
\end{proof}
% \begin{proof}
%     % Suppose $f: 1 \to W$, and say for some $n \geq 2$, $f_n(*) = k \in [0...n-1]$. Let $\sigma$ be a permutation $n \to n$ such that $\sigma(p) = k$ for some $p \neq k$. Then, naturality of $f$ implies that $p = \sigma(f_n(*)) = f_n(*) = k$, a contradiction.
% \end{proof}
Twinning monomorphises, fixing a world count so that endogenous values can be acted on world-by-world (\cref{remark:interventionsOnP}). In \cref{subsection:counterfactualConstrDenSem} this was done
externally: informally, $\twin_n$ sends a natural transformation $f \in \catp(X, Y)$ to its component $f_n \in \catc(X(n), Y(n))$, stepping outside $\catp$ into the world-monomorphic category $\catc$. But for $\LHO$ to be a single language interpreted uniformly in $\catp$, we need $\catp$ to monomorphise internally: to express ``fix the world count to $n$'' as a construction within $\catp$, recovering the monomorphic hom
$\catc(X(n), Y(n))$ without ever stepping outside. We will show that there is an indexed monad $\Twinned: \Bij \times \catp \to \catp$, such that $\Kl{\Twinned_n}(X, Y) \cong \catc(X(n), Y(n))$. 
% every program denotes an object of $\catp$ throughout, so we are not free to leave $\catp$ to fix a world count. 

% We start by remarking that for any $n, m$, $\Bij(n, m)$ can be internalised in $\catc$ as the coproduct \[
%     \Bij(n, m) \cong \coprod_{\sigma \in \Bij(n, m)}(1) = \begin{cases}
%         n! & \text{if $n=m$}\\
%         0  & \text{otherwise.}
%     \end{cases}
% \]
% which is clearly functorial with respect to both $n$ and $m$. 
Recall that we can internalise the Hom functor of $\Bij$ as $\ulBij$. In particular, we have an internal version of the representable functor $\ul{\yo}: \Bij^{\op} \to \catp$, $\ul{\yo}(n) = \ulBij(n,-)$. The insight is that the $\ul{\yo}$ functor allows us to pick out a particular world count $n$.
\begin{proposition}[Monomorphisation]
    \label[prop]{prop:monomorphisation}
    The following natural bijection holds, natural in $n, A, B$. 
    \[
    \catp(\ul{\yo}(n) \times A, B) \cong \catc(A(n), B(n))
    \]
\end{proposition}
\begin{proof}
    In one direction we wish to define $f: \catp(\ul{\yo}(n) \times A, B) \to \catc(A(n), B(n))$ we simply pick the $n$th component of the natural transformation, applied to the identity permutation: \[
    f(\alpha) \eqdef \alpha_n \circ (\inj_{\id_n} \times A(n)).
    \]
    To define $f^{-1}: \catc(A(n), B(n)) \to \catp(\ul{\yo}(n) \times A, B)$, we note that for $n \neq m$, $\ulBij(n, m) \cong 0$. So for any $g \in \catc(A(n), B(n))$, $(f^{-1}(g))_{m}$ can be defined as the unique map $0 \to B(m)$. This crucially means that $f^{-1}(g)$ is determined by its component at $n$. It remains to define $(f^{-1}(g))_n: \ulBij(n, n) \times A(n) \to B(n)$, which can be given component-wise as:
    \begin{align*}
        (f^{-1}(g))_n: \ulBij(n, n) \times A(n) \cong \coprod_{\sigma \in \Bij(n, n)}(A(n)) \xrightarrow{[B(\sigma) \circ g \circ A(\sigma^{-1})]_{\sigma}} B(n)
    \end{align*}
    One can check that $f, f^{-1}$ are natural with respect to $n, A, B$ and are inverses of each other. 
\end{proof}
Naturally, fixing a world count to $n$ makes the $n$ worlds nameable:
\begin{corollary}
    \label{cor:worldname}
    If $\catc$ is concrete, then there are exactly $n$ morphisms in $\catp(\ul{\yo}(n), W)$ for all $n \in \mathbb N$.
\end{corollary}
\begin{proof}
    By \cref{prop:monomorphisation}, $\catp(\ul{\yo}(n), W) \cong \catc(1, W(n))$. Because $\ul{(-)}$ is full and faithful,  $\catc(1, W(n)) \cong \FinSet(1, n) \cong n$. 
\end{proof}
Now, by pulling the same trick as for worlds, we nicely package monomorphisation into an indexed monad $\Twinned$. For each $X \in \catp$, its exponential object $X^{\ul{\yo}(n)}(m)$ exists and can be defined as $\prod_{\sigma \in \Bij(n, m)} X(m)$. We define $\Twinned_n(X) = X^{\ul{\yo}(n)}$. Thus, for each $n$, $\Twinned_n$ is a strong monad on $\catp$ such that its Kleisli category encapsulates monomorphisation: $\catp(X, \Twinned_n(Y)) \cong \catc(X(n), Y(n))$. Working in the Kleisli category of this monad now gives us access to the world names as Kleisli maps (\cref{cor:worldname}); for each $i \in n$, the $i$th world's index will be given by
$$w_i^n: 1 \to \Twinned_n(W).$$ 
Twinning can now be performed by return-ing into the $\Twinned_n$ monad: for any $f: \catp(X, Y)$, its $n$-world twin $\twin_n(f)$ is simply $\mathbf{return}\circ f: \catp(X, \Twinned_n(Y))$. Because $\Twinned_n$ is a reader monad, it will have all the nice properties and distribute over other reader monads, including $\IntvMonadSymb$, which we define later. Finally, that $\Twinned$ is an indexed monad is equivalent to saying that the assignment for each $n$ lifts to a functor $\Twinned: \Bij \to \mathbf{Mnd}(\catp)$.

\subsection{Definition of $\mathsf{newEndo}$}
% For each $n \in \naturals$ we have witnesses of the isomorphisms
% \(
% s: \sTwinned_n(A \to B) \ cong A \to \sTwinned_n(B): d
% \) and
% \(
% \unzip: \sTwinned_n(A \times B) \cong \sTwinned_n(A) \times \sTwinned_n(B): \zip
% \).
Using equality check for $W$ and the syntactic sugar for $\booleans$, we define the map $\opnewEndo_X: X^n \to \sTwinned_n(\sEndo(X))$:
\begin{align*}
    \opnewEndo_X \ x &=
    \doletexpr{w_0}{w_0^n}{
    ... \doletexpr{w_{n-1}}{w_{n-1}^n}{\return{(\\ &\lambda w. \ifelse{w = w_0}{\pi_{0}(x)}{\ifelse{w = w_1}{\pi_1(x)}{ \\ &... \ \ifelse{w = w_{n-2}}{\pi_{n-2}(x)}{\pi_{n-1}(x)}}}
    &\\)}}}
\end{align*}

\section{Proofs about $\LHO$}
We write $\sEndo([x_i: A_i]_i) = [x_i: \sEndo(A_i)]_i$ and
$\sliftedEndo([\tau_i]_i) = [\sliftedEndo(\tau_i)]_i$. The lifting $\overline{\LthreeHOcompile{e}}$ is defined as follows:
\[
\begin{prooftree}
    \hypo{\etypingthree{\Gammaexo, [x_i: A_i]_i}{\Deltaendo}{e}{A}}
    \infer1{\typingHO{\Gammaexo, [x_i: A_i]_i}{\LthreeHOcompile{e}}{\sIntvMonad{\Deltaendo}{A}}}
    \infer1{\typingHO{\Gammaexo, [x_i: \sEndo(A_i)]_i}{\overline{\LthreeHOcompile{e}} = \vpure (\lambda x_1, ... x_n. \LthreeHOcompile{e}) \vapp x_1 ... \vapp x_n}{\sEndo(\sIntvMonad{\Deltaendo}{A})}}
\end{prooftree}
\]

\begin{proposition}[Compilation preserves types]
    The following implications hold:
    \[
    \etypingthree{\Gamma}{\Delta}{e}{A} \implies \typingHO{\Gamma}{ \LthreeHOcompile{e}}{\sIntvMonad{\Delta}{A}}
     \]
    \[
    \ttypingthree{\Gammaexo}{\Gammaendo}{\Deltaexo}{\Deltaendo}{t}{A} \implies \typingHO{\Gammaexo, \sEndo(\Gammaendo)}{\LthreeHOcompile{t}}{\sIntvMonad{\Deltaexo, \sliftedEndo(\Deltaendo)}{\sEndo(A)}}
    \]
\end{proposition}
\begin{proof}
    By induction over $\Lthree$ expressions $e$ and terms $t$. 
\end{proof}

\begin{proof}[Proof of \cref{thm:L3LHOsemanticpreservation}]
    The precise statement is for any $\ttypingthree{\Gammaexo}{\Gammaendo}{\Deltaexo}{\Deltaendo}{t}{A}$, the morphism $$\semthree{t} \in \IntvConstrName(\catp)_{\sem{\Deltaexo} \otimes \liftedEndo(\sem{\Deltaendo})}(\sem{\Gammaexo} \times \Endo(\sem{\Gammaendo}), \Endo(\sem{A}))$$    
    % \catp(\sem{\Gammaexo} \times \Endo(\sem{\Gammaendo}), \IntvMonad{\sem{\Deltaexo} \otimes \liftedEndo(\sem{\Deltaendo})}{\Endo(\sem{A})})$$ 
    is sent to
    $$\sem{\LthreeHOcompile{t}} \in \catp(\sem{\Gammaexo} \times \sem{\sEndo(\Gammaendo)}, \IntvMonad{\sem{\Deltaexo} \otimes {\sem{\sliftedEndo(\Deltaendo)}}}{\Endo(\sem{A})})$$
    under the embedding
    \begin{align*}
        &\IntvConstrName(\catp)_{\sem{\Deltaexo} \otimes \liftedEndo(\sem{\Deltaendo})}(\sem{\Gammaexo} \times \Endo(\sem{\Gammaendo}), \Endo(\sem{A}))\\
        &= \catp(\sem{\Gammaexo} \times \Endo\sem{\Gammaendo} \times \Pi(\sem{\Deltaexo} \otimes \liftedEndo\sem{\Deltaendo}), \Prob(\Endo(\sem{A})))\\
        & \cong \catp(\sem{\Gammaexo} \times \Endo\sem{\Gammaendo}, 
        \Pi(\sem{\Deltaexo} \otimes \liftedEndo\sem{\Deltaendo}) \to \Prob(\Endo(\sem{A}))) 
        \\ &\cong \catp(\sem{\Gammaexo} \times \sem{\sEndo(\Gammaendo)}, \Pi(\sem{\Deltaexo} \otimes {\sem{\sliftedEndo(\Deltaendo)}})\to \Prob(\Endo(\sem{A})))\\
        &\hookrightarrow \catp(\sem{\Gammaexo} \times \sem{\sEndo(\Gammaendo)}, \IntvMonad{\sem{\Deltaexo} \otimes {\sem{\sliftedEndo(\Deltaendo)}}}{\Endo(\sem{A})})
    \end{align*}
    The proof is by induction over the typing derivations of $t$. 
\end{proof}

\end{document}
\endinput
%%
%% End of file `sample-manuscript.tex'.